\documentclass[11pt,reqno]{amsart}

\usepackage{amsmath,amsthm,amssymb,mathtools}
\usepackage{enumitem}
\usepackage[numbers,square,sort&compress]{natbib}
\usepackage[colorlinks=true,linkcolor=blue,citecolor=blue,urlcolor=blue]{hyperref}
\usepackage{fullpage}
\usepackage{tikz}
\usetikzlibrary{arrows.meta}
\usepackage{placeins}
\definecolor{netblue}{RGB}{36,83,137}
\definecolor{netorange}{RGB}{166,91,0}
\definecolor{netred}{RGB}{159,48,57}

\AddToHook{cmd/normalsize/after}{%
  \setlength{\abovedisplayskip}{14pt plus 3pt minus 2pt}%
  \setlength{\belowdisplayskip}{14pt plus 3pt minus 2pt}%
  \setlength{\abovedisplayshortskip}{10pt plus 3pt minus 2pt}%
  \setlength{\belowdisplayshortskip}{12pt plus 3pt minus 2pt}%
}
\AtBeginDocument{%
  \normalsize
  \setlength{\jot}{6pt}%
}
\setlist[enumerate]{itemsep=6pt plus 1pt minus 1pt,
  topsep=8pt plus 2pt minus 2pt,parsep=0pt}

\theoremstyle{definition}
\newtheorem{introthm}{Theorem}

\newtheorem{thm}{Theorem}[section]
\newtheorem{prop}[thm]{Proposition}
\newtheorem{lem}[thm]{Lemma}
\newtheorem{cor}[thm]{Corollary}

\newtheorem{defn}[thm]{Definition}

\newtheorem{remark}[thm]{Remark}
\newtheorem{ex}[thm]{Example}

\newcommand{\arXiv}[1]{\href{https://arxiv.org/abs/#1}{\small arXiv:#1}}
\newcommand{\doi}[1]{\href{https://doi.org/#1}{{\small DOI:\detokenize{#1}}}}
\newcommand{\C}{\mathcal C}
\newcommand{\D}{\mathcal D}
\newcommand{\E}{\mathcal E}
\newcommand{\N}{\mathcal N}
\newcommand{\DHR}{\operatorname{DHR}}
\newcommand{\Rep}{\operatorname{Rep}}
\newcommand{\Sect}{\operatorname{Sect}}
\newcommand{\End}{\operatorname{End}}
\newcommand{\Hom}{\operatorname{Hom}}
\newcommand{\Irr}{\operatorname{Irr}}
\newcommand{\Hilb}{\operatorname{Hilb}}
\newcommand{\Bim}{\operatorname{Bim}}

\newcommand{\Mat}{\operatorname{Mat}}
\newcommand{\Disc}{\operatorname{Disc}}
\newcommand{\Prom}{\operatorname{Prom}}
\newcommand{\Tr}{\operatorname{Tr}}
\newcommand{\Mob}{\operatorname{M\ddot{o}b}}
\newcommand{\op}{\mathrm{op}}
\newcommand{\mpo}{\mathrm{mp}}
\newcommand{\bs}{\mathrm{bs}}
\newcommand{\boxt}{\boxtimes}

\title{The generalized Landau paradigm for quasi-local algebras}
\author{Corey Jones}
\address{Department of Mathematics, North Carolina State University,
Raleigh, NC 27695, USA}
\date{}

\begin{document}

\begin{abstract}
We give a formulation of the generalized Landau paradigm for fusion
category symmetries in $(1+1)$ dimensions in terms of representations
of the algebra of symmetric observables. We introduce \emph{condensation
representations} and say that two representations belong to the same
universality class if they are unitarily equivalent up to a factorizable
automorphism after stabilization. For a simple rational quasi-local
algebra admitting at least one condensation representation, we prove
that the condensation algebra gives a bijection between the
universality classes of condensation representations and Lagrangian
algebras in the DHR category.
Furthermore, every class contains the GNS representation of a unique gapped
ground state of a uniformly bounded finite-range interaction, which
we construct explicitly using commuting projections with positive
weights.  The main step in our proof shows that a simple rational quasi-local algebra
admits a condensation representation if and only if it is
bounded-spread isomorphic to a stabilized fusion spin chain. This
allows us to realize every fusion category symmetry of a quantum field theory which admits a condensation representation as a stabilized anyon chain symmetry, up to bounded spread isomorphism. For the real-space algebra $\mathfrak N$
of a nontrivial completely rational chiral conformal net, we show
that the folded vacuum is a condensation representation of
$\mathfrak N\otimes\mathfrak N^{\op}$, hence the latter net of algebras is bounded spread isomorphic to a stabilized fusion spin chain. Thus its universality class
contains a gapped representative, although for the square-root fold
the vacuum itself cannot be a gapped ground state for any nontrivial
dynamics satisfying an exponential Lieb--Robinson bound.
\end{abstract}

\maketitle

\tableofcontents

\section{Introduction}

The Landau paradigm organizes phases of matter and phase transitions
in terms of symmetry and its spontaneous breaking. In $(1+1)$ dimensions,
finite symmetries generated by topological defect lines are described
by \emph{fusion categories}. These symmetries constrain the possible
patterns of symmetry breaking and can give rise to anomalies that
restrict the infrared behavior of the system \cite{TWI,TWII,GaiottoKulp}.
For a fusion category symmetry $\E$, the \emph{generalized Landau
paradigm} proposes a classification of symmetric gapped phases in
terms of Lagrangian algebras in the Drinfeld center $\mathcal Z(\E)$
\cite{BhardwajBottiniPajerSchaferNameki,BhardwajEtAlGapped,BhardwajEtAlLatticeLandau}
(see \cite{PaceSchaferNamekiZhang} for a recent review). Since this is supposed to be
an infrared description, we should be able to ask the same question
of a continuum quantum field theory as we would of a lattice model,
and it is not entirely clear that ``gapped'' is the right notion.
In this paper we propose that the generalized Landau paradigm should
classify the \emph{universality classes} of certain representations
of the algebra of symmetric observables, which we call \emph{condensation
representations}. We define both notions without reference to a Hamiltonian.

To set up this story, we use the operator algebraic
approach to generalized symmetries, which applies equally well in the continuum and
on the lattice. We write $\mathfrak A$ for the quasi-local algebra of observables on a
time slice and describe the fusion category symmetry $\E$ by a \emph{symmetry inclusion}
$\mathfrak B\subseteq\mathfrak A$ (Definition~\ref{def:symmetry}), where $\mathfrak B$
is the algebra of symmetric observables. The associated locality-preserving conditional
expectation $E:\mathfrak A\to\mathfrak B$ averages over the symmetry
\cite{EJ,ChatterjeeWenShadow,ChatterjeeJiWenSymTO}.
A state $\varphi$ is \emph{symmetric} if $\varphi\circ E=\varphi$, or equivalently
if $\varphi=\omega\circ E$, where $\omega=\varphi|_{\mathfrak B}$. Thus restriction
to $\mathfrak B$ gives a bijection between symmetric states of $\mathfrak A$ and
states of $\mathfrak B$. We can therefore formulate the classification problem
entirely in terms of $\mathfrak B$. In particular, when we discuss the ground state
of a symmetric system, the dynamics we consider act on $\mathfrak B$.

In the symmetry topological field theory (SymTFT) picture
\cite{ApruzziEtAlSymTFT,JiWenCategoricalSymmetry,ChatterjeeWen,MoradiMoosavianTiwari,KongZhengGaplessEdges,ChengWilliamson,KongLanWenZhangZheng,JiWenNoninvertibleAnomalies,KongZhengQuantumLiquidsI,KongZhengQuantumLiquidsII,KongZhengQuantumLiquidsIII,ChatterjeeJiWenSymTO},
the Lagrangian algebra described in the generalized Landau picture records how bulk charges condense at a gapped boundary
\cite{KitaevKongBoundaries,JNPWLocal}\cite[Section~1.1]{KaidiOhmoriZheng}. In joint work with Evans
\cite[Section~5, Definition~5.8]{EJ}, we proposed that the
corresponding symmetry order parameter of a state $\omega$ of
$\mathfrak B$ should be its \emph{condensation algebra} $L_\pi$, i.e.\
the internal End of its GNS representation $\pi$. It records the ways
in which $\pi$ can absorb Doplicher--Haag--Roberts (DHR) charges of
$\mathfrak B$, with multiplication given by successive absorption.

Suppose now that we have two symmetric states with the same order
parameter. What should we be able to do to get from one to the
other? And if we fix the system and vary the state, which of the
Lagrangian algebras in $\mathcal Z(\E)$ can actually occur?

A \textit{condensation representation} of the symmetric subalgebra
$\mathfrak B$ is a representation satisfying weak half-line Haag duality,
splitness at infinity and completeness of condensation
(Definition~\ref{def:rec:representation}). The last condition asks that
the operators obtained by condensing charges exhaust the local dual
completion, which is the origin of the name.
Two such representations belong to the same universality class if,
after stabilization, they are unitarily equivalent up to a factorizable
automorphism (Definition~\ref{def:class:factorization}).
For a symmetry inclusion, the category $\DHR(\mathfrak B)_0$ of dualizable
DHR bimodules is braided equivalent to $\mathcal Z(\E)$.

\begin{introthm}[The generalized Landau paradigm]\label{thm:intro-landau}
Let $\mathfrak B$ be a simple rational quasi-local algebra over
$\mathbb Z$ admitting at least one condensation representation.
\begin{enumerate}[label=\textup{(\roman*)}]
\item The assignment $\pi\mapsto L_\pi$ induces a bijection between
universality classes of condensation representations of $\mathfrak B$
and Lagrangian Q-systems in $\DHR(\mathfrak B)_0$ up to unitary
algebra isomorphism.
\item Every such class contains the GNS representation of a unique
gapped ground state of a uniformly bounded finite-range interaction
on $\mathfrak B$. The interaction terms can be taken to be positive
multiples of commuting projections.
\end{enumerate}
\end{introthm}

The main step in the proof is to recognize the algebra $\mathfrak B$ from
the existence of a single condensation representation. We call $\mathfrak B$
\emph{fusion-type} if it is bounded-spread isomorphic to the stabilized fusion
spin chain $\mathfrak S_\C$ associated to some unitary fusion category $\C$.

\begin{introthm}[Lattice realization]\label{thm:intro-lattice}
Let $\mathfrak B$ be a simple rational quasi-local algebra over
$\mathbb Z$. Then $\mathfrak B$ admits a condensation representation
if and only if it is fusion-type.

In this case, given any symmetry inclusion
$\mathfrak B\subseteq\mathfrak A$ with symmetry category $\E$ and
any stabilized anyon model with equivalent symmetry category, there
is a bounded-spread isomorphism
$$
 \Phi:\mathfrak A\xrightarrow{\ \cong\ }\mathfrak A_{\mathrm{lat}},
 \qquad \Phi(\mathfrak B)=\mathfrak B_{\mathrm{lat}},
 \qquad \Phi E=E_{\mathrm{lat}}\Phi,
$$
where the subscript $\mathrm{lat}$ denotes the corresponding data
of the lattice model.
\end{introthm}

Our main example to illustrate our story (and to justify including phases beyond gapped phases) comes from rational conformal field theory. We write
$\mathfrak N$ for the real-space quasi-local algebra of a chiral conformal
net $\N$ and $\Disc$ for discretization at fixed spatial resolution.

\begin{introthm}[The folded vacuum]\label{thm:intro-folded}
Let $\N$ be a nontrivial completely rational chiral conformal net
and let $\C=\Rep_{\mathrm{fin}}(\N)$ be its modular category of
finite-statistics sectors. The folded vacuum representation of
$\mathfrak B=\Disc(\mathfrak N\otimes\mathfrak N^{\op})$ is a
condensation representation with condensation algebra the canonical
Longo--Rehren algebra in $\C\boxt\C^{\mathrm{rev}}$. In particular,
$$
 \mathfrak B\cong_{\bs}\mathfrak S_\C,
$$
and the universality class of the folded vacuum contains the GNS
representation of a unique gapped ground state of a finite-range
commuting interaction.
\end{introthm}

Theorem~\ref{thm:intro-folded} illustrates why we distinguish a state from its
universality class. For the square-root fold, the folded vacuum itself cannot be a gapped
ground state for any nontrivial dynamics satisfying an exponential Lieb--Robinson bound.

\subsection{Universality classes}

A quasi-local algebra records the von Neumann algebras of observables
in bounded intervals, the inclusions between them and the norm
closure of their union (Definition~\ref{def:quasi-local}). We work
over $\mathbb Z$, although up to bounded-spread isomorphism we
could just as well work over $\mathbb R$
(Lemma~\ref{lem:discretization-comparison}).

The basic example is $\Mat(\mathbb Z)$, obtained by placing
$B(\ell^2(\mathbb N))$ at each site and taking spatial tensor
products over finite intervals (Example~\ref{Tensor categorical nets}).
Other examples come from symmetric observables for on-site group
actions \cite[Example~2.4]{JonesDHR} and, more generally, from
tensor categories \cite[Section~2.2]{BJ}.

We allow an isomorphism to enlarge the support of an observable by
a uniformly bounded amount. More precisely, a C$^*$-isomorphism
$\alpha:\mathfrak X\to\mathfrak Y$ has
\emph{bounded spread} if, for some $r\geq0$, it satisfies
$$
 \alpha(\mathfrak X(I))\subseteq\mathfrak Y(I^{+r}),
 \qquad
 \alpha^{-1}(\mathfrak Y(I))\subseteq\mathfrak X(I^{+r})
$$
for every finite integer interval $I$, where $I^{+r}$ denotes its closed
$r$-neighborhood. We also require $\alpha$ and $\alpha^{-1}$
to be locally normal, which is automatic for local algebras that
are finite direct sums of factors with separable preduals
\cite[Theorem~6.5]{BaudierEtAlNormality}\cite[Theorem~2.3]{BJ}.
We write $\mathfrak X\cong_{\bs}\mathfrak Y$. Following
\cite[Section~1.1]{BJ}, we think of this as an infinite-volume
formulation of a \emph{locality-preserving unitary}. In the spirit
of coarse geometry \cite{RoeCoarse}, we retain the large-scale
geometry of the system while forgetting precisely where an
observable is localized at short distances.

When we compare two states of the \emph{same} system, requiring
a bounded-spread automorphism can be quite restrictive. For instance,
if we apply one to a product state on $\Mat(\mathbb Z)$, connected
correlations still vanish identically beyond some fixed distance.
We would like to allow states with very different correlations to belong
to the same universality class. On the other hand, if we cut the
system in two, we would like to be able to make the change of state
independently on the two sides, up to an inner automorphism.

More precisely, we call an automorphism $\alpha$ of $\mathfrak B$
\emph{factorizable} if for every finite interval $I=[a,b]$ we
can write
$$
 \alpha=\operatorname{Ad}(v_I)\circ\lambda_I\circ\rho_I,
$$
where $v_I$ is a unitary in $\mathfrak B$ and $\lambda_I,\rho_I$
are automorphisms fixing $\mathfrak B(\mathbb Z_{\ge a})$ and
$\mathfrak B(\mathbb Z_{\le b})$ pointwise, respectively
(cf.\ \cite[Definition~2.5]{OgataFactorization}). The interval can
be as large as we like. We impose no uniform bound on how far a
local observable can spread under $\alpha$. For example, on $\Mat(\mathbb Z)$
we can create Bell pairs at the ends of arbitrarily long disjoint
intervals by such an automorphism
(Remark~\ref{rem:class:correlations}). The key point is that factorizable automorphisms model unitaries that can change the boundary conditions "at infinity".

We say that two representations $\pi_0,\pi_1$ of $\mathfrak B$
belong to the same \emph{universality class} if, after adjoining
independent pure product vector states on $\Mat(\mathbb Z)$, they are
unitarily equivalent up to a factorizable automorphism. Thus, writing
$\sigma_0,\sigma_1$ for the ancillary product representations, we ask
that
$$
 \pi_0\otimes\sigma_0\simeq(\pi_1\otimes\sigma_1)\circ\alpha
$$
for a factorizable automorphism of $\mathfrak B\otimes\Mat(\mathbb Z)$.
For the representations we classify, we will see that this is an
equivalence relation and that we can dispense with the ancillas
altogether. The important point for us is that factorization
preserves both the class of representations we are about to define
and their symmetry order parameters.

\subsection{Condensation representations and the generalized Landau paradigm}

In DHR theory a localized charge is described by a representation
equivalent to the vacuum on the spacelike complement of its
localization region \cite{DHR1971,DHR1974}. On the lattice we can
describe localized, transportable charges without first choosing a
vacuum, using \emph{DHR bimodules} \cite[Section~3]{JonesDHR}.
A DHR bimodule $X$ over $\mathfrak B$ describes a sector of charged
operators. We can localize the charge in any sufficiently large
interval $I$, in the sense that $X$ admits a finite right projective
basis whose elements commute with all observables outside $I$.
If we now choose a vacuum representation $H$ of $\mathfrak B$, then
$X\boxt_{\mathfrak B}H$ describes the result of introducing the
charge $X$ into $H$, and relative tensor product composes these
operations. Under weak algebraic Haag duality the DHR category has
a canonical braiding encoding exchange statistics, and bounded-spread
isomorphisms preserve this braided category
\cite[Theorems~3.13 and~3.15]{JonesDHR}.
In their study of the bulk--boundary correspondence for symmetric
gapped phases in $(1+1)$ dimensions, Ma, Yue and Lan \cite{MaYueLan}
use DHR bimodules of the boundary quasi-local algebra to describe
how boundary charges act on boundary conditions.

A quasi-local algebra $\mathfrak B$ is \emph{rational} if it is stable
under tensoring with $\Mat(\mathbb Z)$, satisfies weak algebraic Haag
duality and the local split property, and admits a normal braided unitary equivalence
$\DHR(\mathfrak B)\simeq\Hilb(\mathcal U)$ for a unitary modular
tensor category $\mathcal U$ (Definition~\ref{def:rational-quasi-local}).
Here $\mathcal U$ contains the finitely many elementary charges
and their finite direct sums, while $\Hilb(\mathcal U)$ allows
separable Hilbert-space multiplicities. This definition is modeled on
completely rational conformal nets, whose finite-statistics sectors
form a unitary modular tensor category \cite{KLM}, although we make
no covariance assumptions on $\mathfrak B$. Indeed, discretizing a
nontrivial completely rational conformal net gives a rational
quasi-local algebra
(Proposition~\ref{prop:ordinary-chain} and
Appendix~\ref{app:chiral-chain}).

In this setting a symmetry inclusion $\mathfrak B\subseteq\mathfrak A$
is a finite local extension whose inclusion Q-system is Lagrangian
(Definition~\ref{def:symmetry}). Here a connected commutative
Q-system $L$ in $\mathcal U$ is Lagrangian if its categorical
dimension satisfies $d(L)^2=\operatorname{Dim}(\mathcal U)$. If
$\E$ is the fusion category of defects of the inclusion, then
$$
 \mathcal U=\DHR(\mathfrak B)_0\simeq\mathcal Z(\E)
$$
as braided categories (Proposition~\ref{prop:symmetry-reconstruction}).
In particular, the Lagrangian algebras which are supposed to
classify the phases of the system live in a category we can recover
from the symmetric observables alone.

In \cite{EJ} we called a symmetric state \emph{topological} if
its condensation algebra is Lagrangian. To see why we impose
further conditions on the representation, it suffices to consider
a system with no symmetry. If the only elementary charge is the tensor unit, the
condensation algebra of \emph{every} irreducible locally normal
representation is Lagrangian. This tells us very little about how observables on
opposite sides of a cut are represented.

We assume $\mathfrak B$ is simple and rational and consider a unital
locally normal representation $\pi$ on a nonzero separable Hilbert
space $H$. At a cut between $k$ and $k+1$ we can describe the
operators on the left in two ways, either by taking the von Neumann
algebra generated by the left half-line observables or by taking
the commutant of the right half-line observables. We write
$$
 N_k=\pi(\mathfrak B(\mathbb Z_{\le k}))'',\qquad
 M_k=\pi(\mathfrak B(\mathbb Z_{>k}))',
$$
with commutants taken in $B(H)$. We ask for three properties of
$\pi$ (Definition~\ref{def:rec:representation}).
\begin{enumerate}[label=\textup{(\roman*)}]
\item \textbf{Uniform weak half-line Haag duality.}
Locality gives $N_k\subseteq M_k$. We require in addition that
$M_k\subseteq N_{k+u}$ for a fixed integer $u\geq0$, independent of $k$.
Thus an operator commuting with everything to the right of a cut
can be obtained as a weak limit of observables on the left, after
moving the cut a uniformly bounded distance.

\item \textbf{Uniform half-line splitness.}
For a fixed integer $s\geq0$ and every cut $k$, we require a type I factor
$T_k$ with $N_k\subseteq T_k\subseteq N_{k+s}$.
Roughly speaking, we can prepare normal states independently on
two half-lines separated by a sufficiently long interval. For
quantum spin chains with finite-dimensional sites and uniformly
bounded finite-range interactions, Matsui deduced splitness from
a spectral gap above a nondegenerate ground state
\cite[Corollary~1.6]{MatsuiSplit}. We take splitness
at infinity as a hypothesis on the representation.
\end{enumerate}

To state the third condition, we consider the operators on $H$
localized between two cuts. For the interval $[a+1,b]$ these form
the von Neumann algebra
$$
 \mathfrak F_\pi([a+1,b])=M_a'\cap M_b.
$$
The norm closure of the union of these algebras is the \emph{local
dual completion} $\mathfrak F_\pi$ (cf.\ \cite[p.~218]{GLWDualNet}). Which of
its operators can we obtain by condensing charges of $\mathfrak B$?

We say that $\pi$ can \emph{absorb} a DHR charge $X$ if there is
a nonzero intertwiner $f:X\boxt_{\mathfrak B}H\to H$. In other
words, adding the charge can return us to the same representation.
These intertwiners, with multiplication given by composition of
successive absorptions, determine the internal End, or
\emph{condensation algebra}, $L_\pi$. The first two conditions imply
that $\pi$ is irreducible and $L_\pi$ is a connected commutative
Q-system, the type of algebra describing anyon condensation
\cite{KongCondensation}. Evaluating $f$ on a localized vector
$\xi\in X$ gives an operator $\eta\mapsto f(\xi\boxt\eta)$ on $H$. Together with
$\pi(\mathfrak B)$, these operators generate the image
$\varepsilon_\pi(|L_\pi|)\subseteq\mathfrak F_\pi$.

\begin{enumerate}[resume*]
\item \textbf{Completeness of condensation.}
Condensed charge operators exhaust the local dual
completion, i.e.
$$
 \varepsilon_\pi(|L_\pi|)=\mathfrak F_\pi.
$$
\end{enumerate}

We call such a $\pi$ a \emph{condensation representation}. In
particular, we can check the three conditions without specifying
any Hamiltonian. The Lagrangian property of the order parameter
now follows from the hypotheses on $\pi$
(Proposition~\ref{prop:rec:completion-symmetry}).

Theorem~\ref{thm:intro-landau}\textup{(i)} combines Theorem~\ref{thm:class:classification}
and Proposition~\ref{prop:class:stabilization}, and part~\textup{(ii)} is
Corollary~\ref{cor:class:gapped}. For a fixed symmetry inclusion
$\mathfrak B\subseteq\mathfrak A$, once we have found \emph{one}
condensation representation, every Lagrangian algebra in
$\mathcal Z(\E)$ occurs as the order parameter of a symmetric state
of this same system. Moreover, if two such states give condensation
representations with isomorphic order parameters, we can pass from
one restriction to $\mathfrak B$ to the other by a factorizable
automorphism. We keep the identification of the charges fixed
throughout the comparison.

In some cases we can verify completeness without first computing
the condensation algebra. For a simple
\emph{completely rational} quasi-local algebra
(Definition~\ref{def:completely-rational-quasi-local}) and an
irreducible locally normal representation with exact half-line
duality $N_k=M_k$, splitness at infinity suffices
(Theorem~\ref{thm:vacuum-criterion}). The additional finite-index
hypothesis on the quasi-local algebra measures how much the algebra
of observables on two disjoint intervals can grow when we allow
charge transporters between them. We use splitness to pass from
this local information to a finite local extension of the
represented observables. This criterion will be particularly
useful for conformal nets.

For a finite on-site symmetry group $G$, the order parameters in
Theorem~\ref{thm:intro-landau} have a familiar interpretation in the
classification of one-dimensional bosonic symmetry-protected
topological (SPT) phases. In this case $\E=\mathrm{Vec}_G$, and
the Lagrangian algebras in $\mathcal Z(\E)$ are parametrized by
pairs $(H,[\psi])$ up to conjugacy, where $H\leq G$ and
$[\psi]\in H^2(H,U(1))$
\cite[Proposition~4.8]{DMNO}\cite[Example~2.1]{OstrikDouble}.
Physically, $H$ is the subgroup left unbroken in a given
vacuum, and $[\psi]$ describes the SPT phase for this residual
symmetry \cite{SchuchPerezGarciaCirac,GarreRubioLootensMolnar}
\cite[Section~4.1]{BhardwajEtAlGapped}. When the full symmetry is
unbroken, $H=G$ and we recover the usual $H^2(G,U(1))$ labels
\cite{ChenGuWen,SchuchPerezGarciaCirac,OgataSplitClassification,KapustinSopenkoYang}
(see also \cite{CarvalhoDeRoeckJappens} for compact groups).
This agreement of labels does not require us to identify the
underlying equivalence relations. For instance, Kapustin, Sopenko
and Yang \cite{KapustinSopenkoYang} use $G$-equivariant locally
generated automorphisms of $\mathfrak A$, while we use factorizable
automorphisms of $\mathfrak B$.

To see how symmetry breaking is compatible with
the uniqueness assertion in Theorem~\ref{thm:intro-landau}\textup{(ii)},
recall that we define the dynamics on $\mathfrak B$. The unique ground
state $\omega$ gives a symmetric state $\omega\circ E$ on $\mathfrak A$
which need not be pure. In \cite[Theorem~5.13]{EJ} we showed that the number
of inequivalent irreducible summands in the GNS representation of
$\omega\circ E$ is the rank of the indecomposable $\E$-module
category associated to the condensation algebra of $\omega$.
For $\E=\mathrm{Vec}_G$ this rank is $[G:H]$, the number of
symmetry-related vacua. For general $\E$, the rank-one module
categories correspond to fiber functors on $\E$ and give the
categorical analogue of the SPT labels
\cite{TWI,InamuraSPT}.

\subsection{Lattice realization}

Whereas Theorem~\ref{thm:intro-landau} concerns different representations of a
\emph{fixed} algebra $\mathfrak B$, Theorem~\ref{thm:intro-lattice} tells us which
algebras $\mathfrak B$ admit such representations.

Fusion category symmetries can be realized on the lattice using
anyon models, matrix-product operators and weak Hopf algebras
\cite{FeiguinEtAl,BuicanGromov,AasenMongFendley,AasenFendleyMong,BultinckEtAl,KawahigashiMPO,LootensEtAl,LootensDelcampVerstraete,HollandsDefects}.
In the standard anyon models, the symmetric observables form
\emph{fusion spin chains} \cite{JonesDHR,JSW,EJ,BJ,KawahigashiProjectorMPO}.
Their local algebras, given by endomorphisms of tensor powers of
a generating object in the fusion category, have a long history in
subfactor theory as the relative commutants in the Jones tower
\cite{PopaCommutingSquares,EvansKawahigashi,PopaLambdaLattices,OcneanuParagroups}.

For a unitary fusion category $\C$, let $V=\bigoplus_{c\in\Irr(\C)}c$.
The fusion spin chain $\mathfrak A(\C,V)$ assigns
$\End_{\C}(V^{\otimes |J|})$ to a finite interval $J$, with
inclusions given by tensoring with identities \cite[Example~2.6]{EJ}.
We can stabilize by tensoring with $\Mat(\mathbb Z)$, or equivalently
by allowing separable Hilbert-space multiplicities in $\C$
\cite[Section~2.6]{JP}\cite[Section~2.2]{NY} and using the absorbing
object in $\Hilb(\C)$ given by
$$
 W_{\C}=\bigoplus_{c\in\Irr(\C)}\ell^2(\mathbb N)\otimes c.
$$
This gives the on-site identification
$$
 \mathfrak A(\Hilb(\C),W_{\C})
 \cong\mathfrak A(\C,V)\otimes\Mat(\mathbb Z).
$$
Thus the stabilized quasi-local algebra of Theorem~\ref{thm:intro-folded} is
$\mathfrak S_\C=\mathfrak A(\Hilb(\C),W_{\C})$. The algebra
$\mathfrak S_\C$ is rational, with modular category $\mathcal Z(\C)$
\cite[Theorem~5.2]{BJ}, and two such algebras are bounded-spread
isomorphic precisely when the underlying fusion categories are
Morita equivalent \cite[Corollary~5.8]{BJ}.

There are two symmetry inclusions involved in Theorem~\ref{thm:intro-lattice},
and it is important to distinguish them. Starting with a condensation
representation $\pi$, we adjoin the operators which absorb charges to
obtain the inclusion
$\pi(\mathfrak B)\subseteq\mathfrak F_\pi$. Its Q-system is $L_\pi$,
which need not be the Q-system of $\mathfrak B\subseteq\mathfrak A$.
If $\C$ is the symmetry category of the first inclusion, our
recognition theorem (Theorem~\ref{thm:rec:recognition}) identifies it
with the stabilized anyon model for the regular right $\C$-module
category. In particular, $\mathfrak B\cong_{\bs}\mathfrak S_\C$.
The DHR category of $\mathfrak B$ remembers \emph{all} the possible
symmetry inclusions through its Lagrangian Q-systems \cite{EJ,BJ}.
We can therefore recover the original inclusion by applying the
classification of stabilized anyon models to its own Q-system
(Proposition~\ref{prop:stable-extension-reconstruction}\textup{(ii)}).

To recognize the lattice model, we first use splitness to
interpolate type~I factors between sufficiently separated cuts, and
the relative commutants of successive factors give us the sites of
a tensor product realization of the local dual completion as
$\Mat(\mathbb Z)$. The problem is to identify the symmetric
observables inside this tensor product.

For abstract spin chains satisfying the hypotheses of \cite[Theorem~1.1]{HJJY},
the DHR category is the Drinfeld center of a fusion category associated
to a half-line. To recover the quasi-local algebra itself, we use
\emph{all} the cuts. We realize the defects of the symmetry inclusion
as solitonic correspondences on $\mathfrak F_\pi$, restrict them to
the half-line C$^*$-algebras and extend normally to $M_k$. With our
bimodule conventions this gives an action of the monoidal opposite
$\mathcal K=\C^{\mpo}$ at each cut. Transportability of the solitons
makes the inclusion correspondences $\,{}_{M_a}L^2(M_b)_{M_b}$
equivariant for these actions, and categorical averaging recovers
the interval observables as their equivariant endomorphisms.

Using finite induction, splitness and infinite local multiplicity,
we show that the correspondences associated to sufficiently long
intervals are absorbing, following \cite[Sections~4--5]{HP}.
Factoring them through the regular action then allows us to apply
the local Morita construction of \cite{BJ} to identify $\mathfrak B$
with the quasi-local algebra of a stabilized fusion spin chain up to
bounded spread.

\subsection{From lattice realization to classification}

To realize a given Lagrangian algebra $L$ in $\mathcal U$ as an
order parameter in Theorem~\ref{thm:intro-landau}, we choose the
lattice model adapted to the symmetry inclusion
$\mathfrak B\subseteq |L|$ defined by $L$. In the regular model
there is a distinguished state obtained by choosing the tensor
unit at each site and a pure product state on the ancillary sites
\cite[Example~5.19 and Construction~6.13]{JNPWLocal}. Its local dual
completion recovers precisely the regular inclusion
(Proposition~\ref{prop:rec:fusion-chain-representation}). Thus, when
we pull the state back to $\mathfrak B$, its condensation algebra is
the $L$ we started with.

There is a small subtlety in realizing this state as a unique gapped
ground state. We can penalize the orthogonal complement of the chosen
tensor-unit vector at every site, but a single nontrivial charge
need not be removable by a local observable. We can, however, move
it to any other site. If the penalty at site $j$ is
$1+1/(1+|j|)$, there is always a site of lower energy, while the
cost of an excitation remains at least one. This gives the uniqueness assertion in
Corollary~\ref{cor:class:gapped}.

For uniqueness of the universality class, suppose that $L_{\pi_0}$
and $L_{\pi_1}$ are both isomorphic to $L$. By completeness, we
obtain two representations of the same extension
$\mathfrak B\subseteq |L|$, with the identification on $\mathfrak B$
fixed. We know that $|L|$ is bounded-spread isomorphic to
$\Mat(\mathbb Z)$. Even if we can compare the two representations
of this tensor product, why should we be able to do so using only
unitaries in $\mathfrak B$?

The answer comes from weak half-line duality. On either side of a
cut, the weak closure of the symmetric observables contains \emph{all}
the observables of the tensor product sufficiently far from the cut.
Consequently, if two vectors in one half-line representation give
the same state on a long initial interval, we can carry one vector
arbitrarily close to the other by a symmetric unitary supported
far from the cut. Alternating between
the two representations, we obtain exact agreement on increasing
intervals at the cost of summably small changes in the vectors
(Lemma~\ref{lem:class:comparison}). This is the step in which we use
the freedom to change correlations at arbitrarily large distances.
The argument is related to the homogeneity theorem of
Kishimoto--Ozawa--Sakai \cite{KOSHomogeneity} and to Ogata's
classification of split states with on-site finite group symmetry
\cite{OgataSplitClassification}.

\subsection{Rational conformal nets}\label{subsec:intro-conformal}

Rational conformal field theories (CFTs) provide many examples of
fusion category symmetries \cite{KawahigashiCFTSurvey,PetkovaZuber,FFRSDuality,FuchsGaberdielRunkelSchweigert,FFRS,BhardwajTachikawa,ChangEtAl,LinShaoMonster,ChengWilliamson,LinShaoBootstrap,ShaoTASI}.
For instance, let $\N$ be a nontrivial completely rational chiral
conformal net with $\C=\Rep_{\mathrm{fin}}(\N)$. The time-slice
observables invariant under the Verlinde lines
in the associated diagonal CFT form the quasi-local algebra
$\mathfrak N\otimes\mathfrak N^{\op}$
\cite[Section~5.1]{ChangEtAl}\cite[Section~6.3]{BKL}.
In Theorem~\ref{thm:intro-folded} we obtain a condensation
representation of this algebra directly from the chiral vacuum,
without first constructing a gapped ground state.

Removing a point from the circle gives us the real-space algebra
$\mathfrak N$ of $\N$ \cite{LongoNotes,KawahigashiCFTSurvey}.
To represent both $\mathfrak N$ and its opposite on the
\emph{same} vacuum Hilbert space, we can fold the circle
\cite[Section~8]{JST}. A bounded interval of the line now corresponds
to a pair of disjoint arcs, one in each semicircle. As we extend the
interval to a half-line, the two arcs meet at one of the endpoints
of the fold. By strong additivity, the corresponding algebras
generate the vacuum algebra of a single circle interval. Thus we can
read off the two half-line conditions from Haag duality and the
ordinary split property on the circle.

The discretized chiral product is simple and completely rational
(Lemma~\ref{lem:conformal-product-sectors}), so
Theorem~\ref{thm:vacuum-criterion} supplies completeness. The
two-interval theorem of Kawahigashi, Longo and M\"uger
\cite[Theorem~33]{KLM} identifies the condensation algebra.
Theorem~\ref{thm:main} gives the lattice realization, and
Theorem~\ref{thm:intro-landau} gives the gapped representative.

On the real line, the lattice realization reads
$\mathfrak N_{\mathrm{ch}}=\mathfrak N\otimes\mathfrak N^{\op}
\cong_{\bs}\Prom(\mathfrak S_\C)$. When discussing rationality, DHR categories and
symmetry inclusions of time-slice nets, we implicitly pass to their
discretizations. It is important here that we allow some
spread, since the local algebras on the lattice are type I and
those of the CFT are type III \cite[Proposition~6.2.9]{LongoNotes}.

For the square-root fold of Section~\ref{subsec:folded-vacuum},
the folded vacuum state itself can be a gapped ground state for
dynamics satisfying an exponential Lieb--Robinson bound only if
the dynamics are trivial (Proposition~\ref{prop:folded-vacuum-gap}).
Translating a chiral observable far enough in \emph{either} direction
takes it to the same end of the folded line, in one chiral factor
or the other. A gap would force certain chiral matrix coefficients
to decay exponentially in both directions. Positivity of the chiral
translation generator then forces these coefficients to vanish.
Thus even if we are free to vary the dynamics subject to this
locality bound, we have to change the state to obtain a unique
gapped ground state in this universality class.

For a single chiral net, a related construction identifies
$\Disc(\mathfrak N)$ with $\mathfrak A(\Bim(R),H)$ for a hyperfinite
type $\mathrm{III}_1$ factor $R$ and an $R$--$R$ bimodule $H$. This
gives both stability and the braided equivalence
$\DHR(\Disc(\mathfrak N))\simeq\Rep(\N)$
(Proposition~\ref{prop:ordinary-chain}, proved in
Appendix~\ref{app:chiral-chain}).

Since fusion-type quasi-local algebras are closed under irreducible
finite local extensions
(Proposition~\ref{prop:stable-extension-reconstruction}\textup{(i)}),
every such conformal extension of $\mathfrak N_{\mathrm{ch}}$ has
a fusion-type time-slice algebra. Combining Theorem~\ref{thm:intro-folded} with
\cite[Corollary~5.8]{BJ}, we see that two chiral products are
bounded-spread isomorphic precisely when their chiral sector
categories are Morita equivalent as unitary fusion categories
(Corollary~\ref{cor:chiral-product-classification}). In particular,
stacking a chiral net with a holomorphic net leaves the coarse
class of its chiral product unchanged.

Lagrangian algebras in $\C\boxt\C^{\mathrm{rev}}$ give full
non-heterotic rational CFT extensions of
$\mathfrak N_{\mathrm{ch}}$ \cite[Section~6.3]{BKL}.
The diagonal extension has symmetry category $\C$, realized by
Verlinde defect lines \cite[Section~5.1]{ChangEtAl}.

More generally, suppose the left and right chiral algebras
$\mathfrak A_L,\mathfrak A_R$ of a full rational CFT with time-slice
algebra $\mathfrak F$ admit $\text{Diff}(S^1)$-covariant compactifications.
We call a symmetry inclusion $\mathfrak P\subseteq\mathfrak F$
\emph{rationally transparent} if there is a nontrivial completely
rational chiral net $\N$ with
$$
 \mathfrak N\subseteq\mathfrak A_L,\qquad
 \mathfrak N^{\op}\subseteq\mathfrak A_R,\qquad
 \mathfrak N_{\mathrm{ch}}(I)\subseteq\mathfrak P(I)
 \quad(I\in\text{Int}(\mathbb R)).
$$
We also require $\mathfrak F$ to be a maximal irreducible finite local
conformal extension of this chiral product, as in
Definition~\ref{def:rationally-transparent}.
The choice of rational subnet is auxiliary, and we need not take
the maximal chiral algebra. Defects transparent to a chosen rational
chiral algebra are the setting of the standard TFT construction
\cite[Sections~1 and~2.2]{FFRSDuality}.

Theorem~8.4 of \cite{JST} identifies the discretized diagonal
full CFT algebra with $\Mat(\mathbb Z)$. Theorem~\ref{thm:intro-folded}
identifies its symmetric subalgebra as well. More generally, for
a rationally transparent symmetry the intermediate inclusion
$\mathfrak N_{\mathrm{ch}}\subseteq\mathfrak P$ is a finite local
extension, so $\mathfrak P$ is again fusion-type. Thus we can apply
Theorem~\ref{thm:intro-lattice} to the original symmetry inclusion
$\mathfrak P\subseteq\mathfrak F$, realizing it on the lattice,
and Theorem~\ref{thm:intro-landau} to classify the condensation
representations of $\mathfrak P$ (see
Theorem~\ref{thm:CFT-anyon-classification}).

For instance, defects in the three-state Potts model can preserve
$\mathrm{Vir}_{4/5}$ without preserving its $W_3$ extension
\cite[Section~5.2.1]{ChangEtAl}. We can include these by taking
$\N=\mathrm{Vir}_{4/5}$. Moreover, rational transparency places
no braiding requirement on the defect category
(Definition~\ref{def:rationally-transparent}). In the non-diagonal
$SU(2)_{10}$ WZW theory of $E_6$ type, for example, current-preserving
defects generate a fusion subcategory equivalent to $\frac12 E_6$,
which admits no braiding \cite[Section~5.2.3]{ChangEtAl}.

\subsection{Organization of the paper}

We recall the quasi-local algebras and DHR bimodules we use in
Section~\ref{sec:quasi-local}, and local extensions and symmetry
inclusions in Section~\ref{sec:symmetry-inclusions}. In
Section~\ref{sec:general-recognition} we introduce condensation
representations and show how they give rise to symmetry inclusions.
We prove Theorem~\ref{thm:intro-lattice} in
Section~\ref{sec:lattice-realization}, then use it to prove
Theorem~\ref{thm:intro-landau} in
Section~\ref{sec:condensation-classification}. We conclude with
Theorem~\ref{thm:intro-folded} and its consequences for CFT symmetries
in Section~\ref{sec:recognition}. Appendix~\ref{app:condensation}
gives the details of the internal End construction and its
realization, and Appendix~\ref{app:chiral-chain} treats the
bimodule description of a single chiral net.

\subsection{Acknowledgements}
The author thanks David Penneys, Nikita Sopenko, and Ryan Thorngren for useful discussions. The author is supported by NSF grant DMS-2247202. 

\subsection{AI Statement}
In the summer of 2026, the author obtained a proof of the lattice
realization for conformal nets in Theorem~\ref{thm:intro-folded}
without AI assistance. As an experiment, the author explained this
argument to ChatGPT's Sol~5.6 and Astra~6.1, 6.2, and 6.3 models.
Over the course of many discussions, the models helped the author
identify the hypotheses under which the argument generalizes to
rational quasi-local algebras (Theorem~\ref{thm:intro-lattice}).

The author then asked Astra~6.3 to adapt Ogata's techniques
\cite[Section~4, Proposition~4.2]{OgataSplitClassification} to
classify condensation representations of fusion spin chains.
The model's principal mathematical contribution to
Section~\ref{sec:condensation-classification} was the proof of
Lemma~\ref{lem:class:comparison}, which compares two representations
of the same extension using unitaries in the algebra of symmetric
observables. The results of that section, together with
Theorem~\ref{thm:intro-lattice}, give Theorem~\ref{thm:intro-landau}.

The author also used these models to locate references, generate
figures, and draft portions of the technical arguments, most of
which the author subsequently rewrote. The models provided extensive
editorial assistance. The author takes full responsibility for the
mathematical content of this paper.

\section{Quasi-local algebras and DHR theory}
\label{sec:quasi-local}

We formulate the general theory of quasi-local algebras over $\mathbb Z$,
following \cite{JonesDHR,EJ,BJ}. Conformal nets are usually indexed by
intervals of $\mathbb R$ or $S^1$. Discretization and promotion identify
the real-line and lattice settings up to bounded-spread isomorphism,
as explained below.

Let $\text{Int}(\mathbb Z)$ denote the set of nonempty finite integer
intervals $[m,n]_{\mathbb Z}=\{m,m+1,\ldots,n\}$.
We usually suppress the subscript $\mathbb Z$. Complements are
taken in $\mathbb Z$, and
$$
 \mathbb Z_{\le k}=\{j\in\mathbb Z:j\le k\},\qquad
 \mathbb Z_{>k}=\{j\in\mathbb Z:j>k\}.
$$

We reserve $\text{Int}(\mathbb R)$ for bounded open real intervals.

\begin{defn}\label{def:quasi-local}
A \emph{quasi-local algebra over $\mathbb Z$} consists of a unital
C$^*$-algebra $\mathfrak X$ and, for every
$I\in \text{Int}(\mathbb Z)\cup\{\varnothing\}$, a unital von Neumann subalgebra
$\mathfrak X(I)\subset\mathfrak X$ with separable predual, subject to the following conditions:
\begin{enumerate}[label=\textup{(\roman*)}]
\item (Unit): $\mathfrak{X}(\varnothing)=\mathbb{C}1$.
\item (Isotony): If $I\subset J$, then
      $\mathfrak X(I)\subset\mathfrak X(J)$
      is a normal inclusion.
\item (Locality): $I\cap J=\varnothing$ implies
      $[\mathfrak X(I),\mathfrak X(J)]=0$.
\item (Density): the union of the finite-interval algebras is norm
      dense in $\mathfrak X$.
\end{enumerate}
\end{defn}

\noindent For any $S\subseteq\mathbb Z$, we write
$$
 \mathfrak X(S)
 =C^*\!\left(
   \bigcup_{\substack{J\subseteq S\\J\in \text{Int}(\mathbb Z)}}
   \mathfrak X(J)\right).
$$
For an indexing interval, this agrees with the assigned local algebra by
isotony.  For a general region we use the generated C$^*$-algebra;
von Neumann closures in a representation are indicated explicitly.
In particular,
$\mathfrak X(I^c)$ is generated by the local algebras in the two
components of the complement of $I$. For $I=[m,n]$ and an integer
$r\ge0$, we set
$$
 I^{+r}=\{j\in\mathbb Z:d(j,I)\le r\}=[m-r,n+r].
$$
We take lattice spread and duality bounds to be nonnegative integers and
we write $\operatorname{diam}([m,n])=n-m$.

A linear map between quasi-local algebras is \emph{locally normal} if it maps each local algebra
normally into some local algebra of the target
\cite[Definition~2.2]{BJ}.  Here the target interval may depend on the source
interval. For the isomorphisms we study, we require a uniform bound
on how far the support can grow.

\begin{defn}
Let $\mathfrak X$ and $\mathfrak Y$ be quasi-local algebras over
$\mathbb Z$. A \emph{bounded-spread isomorphism} is a C$^*$-algebra isomorphism
$\alpha:\mathfrak X\to\mathfrak Y$ for which there is a uniform $r\ge0$ with
$$
 \alpha(\mathfrak X(I))\subset\mathfrak Y(I^{+r}),
 \qquad
 \alpha^{-1}(\mathfrak Y(I))\subset\mathfrak X(I^{+r}),
$$
for every $I\in\text{Int}(\mathbb Z)$, and for which the two restrictions
$\alpha|_{\mathfrak X(I)}$ and $\alpha^{-1}|_{\mathfrak Y(I)}$ are normal.  We write $\mathfrak X\cong_{\bs}\mathfrak Y$.
\end{defn}

Locality in the definition of quasi-local algebras says that observables localized in disjoint intervals commute.  We will
also need a kind of converse: commutation with observables should tell
us (approximately) where an observable is localized.

\begin{defn}
A quasi-local algebra $\mathfrak X$ over $\mathbb Z$ satisfies
\emph{weak algebraic Haag duality} if there is a constant $D\ge0$ such that
\begin{equation}\label{eq:WHD}
 \mathfrak X\cap\mathfrak X(I^c)'
 \subset\mathfrak X(I^{+D})
\end{equation}
for every $I\in\text{Int}(\mathbb Z)$.  We call $D$ a
\emph{duality constant}.  If $D=0$, we say that $\mathfrak X$ satisfies
\emph{algebraic Haag duality}. 
\end{defn}

Thus, if an observable commutes with everything outside $I$, it belongs
to the algebra of the enlarged interval $I^{+D}$.  The constant $D$ is required to be independent of the interval. Allowing this enlargement in the duality hypothesis makes the
condition invariant under bounded-spread isomorphisms. Indeed, the argument of
\cite[Proposition~2.11]{JonesDHR} applies to interval-generated
complements and gives duality constant $D+2r$ after an isomorphism
of spread at most $r$.

\medskip
\noindent\textit{Comparison with continuum nets.}
A real-line net satisfies the same local-algebra axioms with
$I\in\text{Int}(\mathbb R)$. Its algebra for a general
$S\subseteq\mathbb R$ is generated by the bounded open interval
algebras contained in $S$. Bounded spread for real-line nets is
defined using open neighborhoods
$I^{+r}=\{x:d(x,I)<r\}$ for $r>0$, with $I^{+0}=I$.
We need only the following comparison with lattice nets.

\begin{figure}[!htbp]
\centering
\begin{tikzpicture}[font=\small,line width=.8pt,
  >={Stealth[length=1.8mm,width=1.3mm]}]
  \foreach \x in {1.5,5.4,6.7}
    \draw[densely dashed,black!25] (\x,-.12)--(\x,2.65);
  \foreach \y in {0,1.25,2.5}
    \draw[->,black!45] (-.3,\y)--(7.65,\y);
  \node[anchor=east] at (-.55,2.5) {real interval};
  \node[anchor=east] at (-.55,1.25) {lattice interval};
  \node[anchor=east] at (-.55,0) {assigned interval};

  \draw[netblue,line width=2pt] (.95,2.5)--(5.95,2.5);
  \foreach \x in {.95,5.95}
    \draw[netblue,fill=white] (\x,2.5) circle (.055);
  \node[above=7pt,netblue] at (3.45,2.5) {$I$};

  \draw[netblue,line width=1.2pt] (1.5,1.25)--(5.4,1.25);
  \foreach \x in {.2,6.7}
    \fill[black!55] (\x,1.25) circle (1.8pt);
  \foreach \x in {1.5,2.8,5.4}
    \fill[netblue] (\x,1.25) circle (2.5pt);
  \node[fill=white,inner xsep=5pt,inner ysep=0pt] at (4.1,1.25)
    {$\cdots$};
  \foreach \x/\lab in {.2/{m-1},1.5/{m},2.8/{m+1},5.4/{n},6.7/{n+1}}
    \node[below=7pt] at (\x,1.25) {$\lab$};
  \node[above=7pt,netblue] at (3.45,1.25)
    {$J=I\cap\mathbb Z=[m,n]$};

  \draw[netblue,line width=2pt] (1.5,0)--(6.7,0);
  \foreach \x in {1.5,6.7}
    \draw[netblue,fill=white] (\x,0) circle (.055);
  \node[below=7pt] at (1.5,0) {$m$};
  \node[below=7pt] at (6.7,0) {$n+1$};
  \node[below=30pt] at (3.45,0)
    {$\Prom(\Disc(\mathfrak X))(I)
      =\Disc(\mathfrak X)([m,n])
      =\mathfrak X((m,n+1))$};
\end{tikzpicture}
\caption{Discretization and promotion back to $\mathbb R$.
The highlighted lattice sites are those lying in $I$; the lattice
interval $[m,n]$ includes both endpoints.  Open circles mark excluded
endpoints of real intervals.  A single site $j$ is assigned
$\mathfrak X((j,j+1))$, and the interval of sites $[m,n]$ is assigned
$\mathfrak X((m,n+1))$.}
\label{fig:discretization-conventions}
\end{figure}
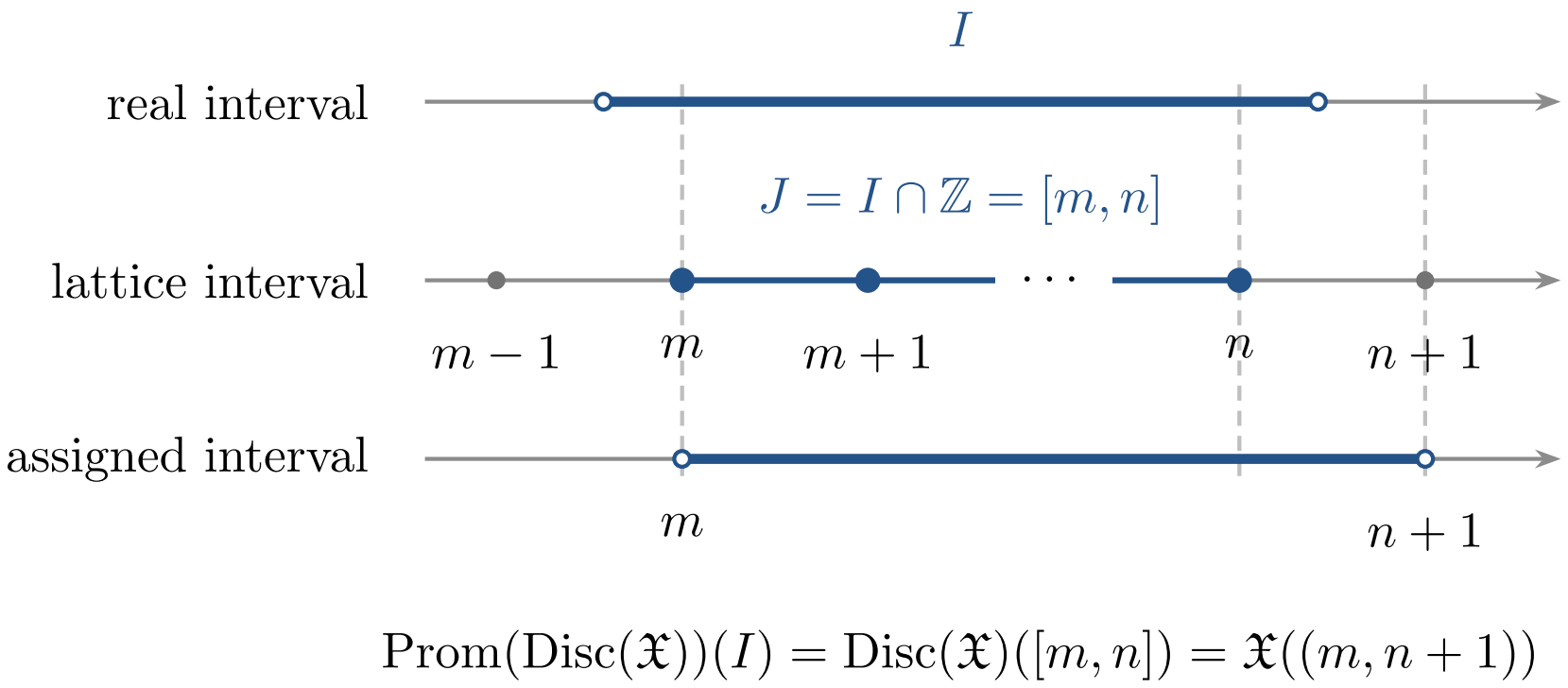

The \emph{promotion} of a lattice algebra $\mathfrak P$ has the
same underlying C$^*$-algebra and real-line local structure
\begin{equation}\label{eq:promotion}
 \Prom(\mathfrak P)(I):=\mathfrak P(I\cap\mathbb Z),
 \qquad I\in\text{Int}(\mathbb R).
\end{equation}
For a real-line net $\mathfrak X$, its \emph{discretization}
is the lattice algebra
\begin{equation}\label{eq:discretization}
 \Disc(\mathfrak X)([m,n]):=\mathfrak X((m,n+1)).
\end{equation}
The two local unions have the same norm closure, since every
bounded real interval lies in one of the intervals $(m,n+1)$.
Thus discretization retains the underlying C$^*$-algebra and
the locally normal representations and states. It changes only
the specified family of local algebras. Figure~\ref{fig:discretization-conventions}
shows how the two indexing conventions treat the endpoints.

\FloatBarrier

\begin{lem}\label{lem:discretization-comparison}
Promotion and discretization define
equivalences between the category of real-line nets with
bounded-spread isomorphisms and the category of quasi-local algebras
over $\mathbb Z$ with bounded-spread isomorphisms. The natural
isomorphisms
$$
 \mathfrak X\cong_{\bs}\Prom(\Disc(\mathfrak X)),
 \qquad
 \mathfrak P\cong_{\bs}\Disc(\Prom(\mathfrak P))
$$
are the identities on the underlying C$^*$-algebras, with spread
at most one.
\end{lem}

\begin{proof}
Let $I\subset\mathbb R$ be a bounded open interval.  If
$I^{+1}\cap\mathbb Z=[p,q]$, then $I\subset(p,q+1)$, and hence
$$
 \mathfrak X(I)\subset\mathfrak X((p,q+1))
 =\Prom(\Disc(\mathfrak X))(I^{+1}).
$$
If $I\cap\mathbb Z=[m,n]$, then
$(m,n+1)\subset I^{+1}$, so
$$
 \Prom(\Disc(\mathfrak X))(I)
 =\mathfrak X((m,n+1))\subset\mathfrak X(I^{+1}).
$$
When $I\cap\mathbb Z$ is empty, the latter inclusion is trivial.  On the lattice,
$$
 \Disc(\Prom(\mathfrak P))([m,n])
 =\mathfrak P(\{m+1,\ldots,n\}),
$$
where the right-hand side is $\mathbb C1$ when $m=n$.
Thus the identity gives the second comparison, again with spread
at most one. Both constructions leave the
underlying maps unchanged and preserve bounded spread for isomorphisms.
They therefore define functors, and the identity comparison maps
are natural.
\end{proof}

The lemma implies, in particular, that $\Disc(\mathfrak X)\cong_{\bs}\mathfrak P$ if
and only if $\mathfrak X\cong_{\bs}\Prom(\mathfrak P)$.
We use this convention
for mixed continuum--lattice comparisons, writing simply
$\mathfrak X\cong_{\bs}\mathfrak P$ when the meaning is clear.
All abstract quasi-local algebras below are indexed by
$\text{Int}(\mathbb Z)$.
For a continuum net $\mathfrak X$, expressions such as
$\DHR(\mathfrak X)$ abbreviate $\DHR(\Disc(\mathfrak X))$;
rationality, stability, and local or symmetry inclusions likewise
refer to the discretized nets. Geometric formulas with open real
intervals continue to use the original continuum net. 

\begin{remark}[Categorical notation and conventions]\label{rem:categorical-conventions}
We use W$^*$-categories and normal functors as in
\cite[Definitions~3.1--3.2]{HNP}.
Unitary fusion categories, duals, and canonical spherical structures follow
\cite[Sections~2.2 and~2.5]{HP}; for modular categories see
\cite[Section~2.2]{BKL}.  We write $\Irr(\C)$ for chosen simple
representatives, $\overline X$ for a dual, and
$d_X=d(X)=\Tr_X(1_X)$ for the dimension of an object, where $\Tr$ is the
categorical trace for the canonical unitary spherical structure.
We write $\mathcal Z(\C)$ for the Drinfeld center
\cite[Section~2.3]{DMNO} and $\boxt$ between categories for their
Deligne tensor product \cite[Section~2.1]{DMNO}.
If $\E$ is a W$^*$-tensor category, we write
$\E_0$ for its full subcategory of dualizable objects and
$\E^{\mpo}$ for the same category with the tensor product reversed.
For a braided category $\C$, we write $\C^{\mathrm{rev}}$ for the
same tensor category equipped with the braiding $c^{\mathrm{rev}}_{X,Y}=c_{Y,X}^{-1}$.
By \cite[Theorems~1 and~5]{Reutter}, every tensor equivalence between
unitary fusion categories is monoidally naturally isomorphic to a
unitary one, and the same holds for braided tensor equivalences
between unitary braided fusion categories.

For a von Neumann algebra $R$ with separable predual, $\Bim(R)$ denotes the
W$^*$-tensor category of separable Hilbert-space $R$--$R$ bimodules with
normal left and right actions, bounded bimodule maps, and Connes fusion
$\boxt_R$ \cite[Section~2.4]{HP}.  We write $L^2(R)$ and $J_R$
for its standard Hilbert space and canonical conjugation, respectively.
More generally, $\Bim(R,S)$ denotes normal $R$--$S$ correspondences.
The cut algebras in Section~\ref{sec:general-recognition} need not be factors.

For a unital C$^*$-algebra $A$, by a bimodule we mean a
C$^*$-correspondence: a right Hilbert $A$-module with a unital left
action of $A$ by adjointable operators, as in
\cite[Definition~2.12]{CHJP}.  A correspondence is \emph{right-finite}
if it admits a finite projective basis, in the convention of
\cite[Definition~3.1]{JonesDHR}.
The $A$-valued inner product is linear in its second variable,
and a projective basis $b=(b_i)_{i=1}^n$ satisfies
$y=\sum_i b_i\langle b_i,y\rangle$.
For finite families $b=(b_i)_{i=1}^n$ and $c=(c_j)_{j=1}^m$
in the same right Hilbert $A$-module, their \emph{cross-Gram matrix} is
$$
 G(b,c):=[\langle b_i,c_j\rangle]_{i,j}\in M_{n,m}(A).
$$
The \emph{Gram matrix} of $b$ is $G(b,b)$. If $b$ and $c$ are
projective bases, their Gram matrices $p=G(b,b)$ and $q=G(c,c)$
are projections, and
$$
 G(b,c)G(b,c)^*=p,\qquad G(b,c)^*G(b,c)=q.
$$
Thus the cross-Gram matrix implements the unitary change of
coordinates $qA^m\to pA^n$ between the two presentations of the module.

In particular, every right-finite $A$--$A$ correspondence $X$
has an \emph{amplimorphism} presentation
\cite[Section~3.1]{JonesDHR}. For a projective basis
$b=(b_i)_{i=1}^n$ and its Gram projection $p=G(b,b)$, the map
$$
 U_b:X\longrightarrow pA^n,\qquad
 U_b(\xi)=(\langle b_i,\xi\rangle)_{i=1}^n,
 \qquad U_b^{-1}((a_i)_i)=\sum_i b_i a_i,
$$
is a unitary of right Hilbert $A$-modules. In these coordinates,
the left action is given by its matrix coefficients:
$$
 \rho_b:A\longrightarrow pM_n(A)p,\qquad
 \rho_b(a)=[\langle b_i,a b_j\rangle]_{i,j}.
$$
This is a unital $*$-homomorphism into the corner, with
$\rho_b(1)=p$; viewed as a map into $M_n(A)$, it need not be
unital. Thus $X$ is represented by $pA^n$ with left action
$a\cdot v=\rho_b(a)v$ and the usual componentwise right action.
Changing the projective basis conjugates this presentation by
the cross-Gram matrix:
$\rho_b(a)=G(b,c)\rho_c(a)G(b,c)^*$.

\end{remark}

\begin{ex}\label{Tensor categorical nets}
Let $\E$ be a W$^*$-tensor category and let
$f:\mathbb Z\to\operatorname{Ob}(\E)$.  Assume that for every finite
interval $J=[m,n]\subseteq \mathbb{Z}$, the tensor product $f(m)\otimes f(m+1)\otimes \dots\otimes f(n)\ne 0$ and the endomorphism algebra
$$
 \mathfrak A(\E,f)(J)
 =\End_\E\bigl(f(m)\otimes f(m+1)\otimes\cdots\otimes f(n)\bigr)
$$
has separable predual. For $J=[m,n]\subseteq K=[a,b]$, the natural
normal homomorphism from $\mathfrak A(\E,f)(J)$ to
$\mathfrak A(\E,f)(K)$ tensors $x$ with the identities at the added sites,
$$
 x\longmapsto
 1_{f(a)}\otimes\cdots\otimes 1_{f(m-1)}\otimes x
 \otimes 1_{f(n+1)}\otimes\cdots\otimes 1_{f(b)}.
$$
We assume these maps are injective. Their C$^*$-inductive limit
$\mathfrak A(\E,f)$, with each local algebra identified with its
image, is the quasi-local algebra associated to $(\E,f)$
\cite[Section~2.2]{BJ}. When $f$ is constant with
value $X\in \E$, we write $\mathfrak A(\E,X)$.

Let $\Hilb$ denote separable Hilbert spaces and bounded linear maps.
For a unitary fusion category $\C$, let $\Hilb(\C)$ be the
separable Hilbert-space completion denoted
$\C\otimes_{\operatorname{Vec}}\Hilb$ in \cite[Section~2.2]{HP}; see
also the descriptions in terms of unitary ind-objects in
\cite[Section~2.6]{JP} and \cite[Section~2.2]{NY}.
By \cite[Proposition~2.4]{NY}, its objects can be written as
$\bigoplus_{x\in\Irr(\C)}H_x\otimes x$, with $H_x$ separable, and its
morphisms are uniformly bounded families of bounded linear maps between
the multiplicity spaces. A concrete fiberwise description of the tensor
product is given in \cite[Section~2.6]{JP}; after choosing bases of the
fusion spaces, its associativity constraint is expressed by the
$6j$-symbols of $\C$. The object
\begin{equation}\label{eq:absorbing-object}
 W_\C=\bigoplus_{x\in\Irr(\C)}\ell^2(\mathbb N)\otimes x
\end{equation}
is absorbing \cite[Definition~5.3 and Example~5.5]{HP}, in the sense that tensoring it on either side by any
nonzero object gives an object isomorphic to $W_{\C}$.  We call
$\mathfrak A(\Hilb(\C),W_\C)$ the \emph{stabilized fusion spin chain} of
$\C$.  In particular,
$$
 \Mat(\mathbb Z)
 :=\mathfrak A\bigl(\Hilb,\ell^2(\mathbb N)\bigr)
$$
is the stabilized spin chain. 

\end{ex}

The tensor product of quasi-local algebras is the C$^*$-inductive limit
of the local spatial tensor products
$$
 (\mathfrak X\otimes\mathfrak Y)(I)
 =\mathfrak X(I)\,\overline\otimes\,\mathfrak Y(I).
$$
We call $\mathfrak X\otimes\Mat(\mathbb Z)$ the
\emph{stabilization} of $\mathfrak X$, and call $\mathfrak X$
\emph{stable} if
$$
 \mathfrak X\cong_{\bs}\mathfrak X\otimes\Mat(\mathbb Z).
$$

\begin{defn}[{\cite[Definitions~3.1--3.3]{JonesDHR}}]
Let $\mathfrak X$ be a quasi-local algebra over $\mathbb Z$.
A \emph{DHR bimodule} is a right-finite
$\mathfrak X$-$\mathfrak X$ correspondence $Y$ for which there is
$\ell_{\mathrm{loc}}(Y)\ge0$ such that every finite integer interval $I$ with
$\operatorname{diam}(I)\ge\ell_{\mathrm{loc}}(Y)$ admits a finite projective basis
$(b_i)$ satisfying
$$
 ab_i=b_i a,\qquad a\in\mathfrak X(I^c).
$$

We denote the full category of these bimodules and all
adjointable bimodule maps by $\DHR(\mathfrak X)$.
\end{defn}

In general, we also require the localized amplimorphisms of a DHR bimodule to be locally
normal. Explicitly, for a
localized projective basis $(b_i)_{i=1}^n$, the Gram matrix and
amplimorphism of Remark~\ref{rem:categorical-conventions} are
$$
 p=(\langle b_i,b_j\rangle)_{i,j},\qquad
 \rho_b(a)=(\langle b_i,ab_j\rangle)_{i,j}.
$$
Local normality means that for every localized projective basis
$(b_i)$ and every bounded interval $J$ there is a bounded interval
$K$ containing the support of $p$ such that
$\rho_b(\mathfrak X(J))\subseteq pM_n(\mathfrak X(K))p$ and this
restriction is normal. Under weak algebraic Haag duality, the
cross-Gram matrices of localized bases lie in local matrix algebras,
so it suffices to check this requirement for one such basis.

Local normality is automatic when the local algebras are finite
direct sums of factors \cite[Theorem~6.5]{BaudierEtAlNormality}
\cite[Theorem~2.3]{BJ}. Throughout, $\DHR(\mathfrak X)$ denotes the
category with this local-normality requirement. With this convention,
the lattice DHR braiding of \cite[Section~3.3, Theorems~3.13 and~3.15]{JonesDHR}
gives the following result.

\begin{prop}\label{prop:R-DHR-braiding}
If $\mathfrak X$ satisfies weak algebraic Haag duality, then
$\DHR(\mathfrak X)$ has a canonical unitary braiding, and a
bounded-spread isomorphism induces a braided unitary equivalence of
DHR categories.
\end{prop}

\begin{lem}[Local infinite multiplicity]
\label{lem:rec:local-infinite-multiplicity}
If $\mathfrak P$ is stable, then $\mathfrak P(I)$ contains a unital
normal copy of $B(\ell^2(\mathbb N))$ for every sufficiently large interval $I$.
\end{lem}

\begin{proof}
Let $\alpha:\mathfrak P\otimes\Mat(\mathbb Z)\to\mathfrak P$
be a bounded-spread isomorphism with spread $r$. The image of the ancillary algebra at site $k$
is a unital normal copy of $B(\ell^2(\mathbb N))$ in the $r$-enlargement
of that site. Every sufficiently long interval contains one such
image.
\end{proof}

The local-normality convention gives the following version of the
W$^*$-structure argument of \cite[Lemma~2.9]{BJ}.

\begin{lem}[Locally normal sectors]
\label{rec:sector-wstar}
If $\mathfrak X$ satisfies weak algebraic Haag duality, then
$\DHR(\mathfrak X)$ is a W$^*$-tensor category whose morphism
spaces have separable preduals.
\end{lem}

\begin{proof}
The W$^*$-tensor structure is \cite[Lemma~2.9]{BJ}; our convention
that DHR amplimorphisms are locally normal supplies its normality
hypothesis. In that proof, $\End(X\oplus Y)$ is a weak*-closed
subalgebra of a finite matrix algebra over one local algebra.
It therefore has separable predual, as do the corners giving the
morphism spaces.
\end{proof}

\begin{defn}\label{def:rational-quasi-local}
A quasi-local algebra $\mathfrak X$ is \emph{rational} if it satisfies
weak algebraic Haag duality and the local split property, is stable,
and admits a normal braided
unitary equivalence
$$
 \DHR(\mathfrak X)\simeq\Hilb(\mathcal U)
$$
for a unitary modular tensor category $\mathcal U$.
We call $\mathcal U$ its \emph{modular category}.
Here the \emph{local split property} means that there is an integer
$r\geq0$ such that, for all finite intervals $I,J$ with $d(I,J)>r$,
multiplication extends to a normal $*$-isomorphism
$$
 \mathfrak X(I)\,\overline\otimes\,\mathfrak X(J)
 \xrightarrow{\simeq}\mathfrak X(I)\vee\mathfrak X(J),
 \qquad x\otimes y\longmapsto xy.
$$
The join is taken in any local algebra containing both interval
algebras. The bound is uniform in the positions and lengths of the
intervals. This property is preserved by bounded-spread isomorphisms.
\end{defn}

Local splitness is not needed as an independent hypothesis in the
recognition proof. A faithful locally normal representation satisfying
the half-line split condition of Definition~\ref{def:rec:representation}
already implies it, as explained just after that definition.

For a rational quasi-local algebra, $\mathcal U$ is the finite,
dualizable part of $\DHR(\mathfrak X)$; its Hilbert completion is
the one described in Example~\ref{Tensor categorical nets}. Our basic examples are
stabilized fusion spin chains, which are rational with
\begin{equation}\label{eq:stabilized-chain-DHR}
 \DHR\bigl(\mathfrak A(\Hilb(\E),W_\E)\bigr)
 \simeq\Hilb\bigl(\mathcal Z(\E)\bigr)
\end{equation}
for any unitary fusion category $\E$, by
\cite[Theorem~5.2]{BJ}. Their local split property follows from the
normal, faithful tensor-product maps on disjoint tensor blocks.
Discretizations of nontrivial completely rational
conformal nets give another class of examples, by
Proposition~\ref{prop:ordinary-chain}.

The criterion for condensation in Theorem~\ref{thm:vacuum-criterion}
uses a stronger notion of rationality, modeled on the two-interval
inclusion of \cite{KLM}. For finite lattice intervals we write
$I\Subset J$ if $J$ is the union of three consecutive nonempty
intervals $J_-,I,J_+$, in that order.

\begin{defn}[Complete rationality]\label{def:completely-rational-quasi-local}
A rational quasi-local algebra $\mathfrak X$ over $\mathbb Z$ is
\emph{completely rational} if it satisfies the following conditions.
\begin{enumerate}[label=\textup{(\roman*)}]
\item (Strong additivity) For adjacent disjoint finite intervals
$U,V$ we have
$$
 \mathfrak X(U\cup V)=\mathfrak X(U)\vee\mathfrak X(V).
$$
\item (Local type~I interpolation) Whenever $I\Subset J$, there is a
type~I factor $T$ with $\mathfrak X(I)\subseteq T\subseteq\mathfrak X(J)$.
\item (Finite two-interval index) For every $n\geq1$ there are
$I\Subset J$ with $|I|\geq n$ such that the inclusion
\begin{equation}\label{eq:vacuum-two-interval}
 \mathfrak X(J_-)\vee\mathfrak X(J_+)
 \ \subseteq\ \mathfrak X(J)\cap\mathfrak X(I)'
\end{equation}
has finite index.
\end{enumerate}
\end{defn}

Both algebras in \eqref{eq:vacuum-two-interval} consist of observables
in $J$ which commute with those in $I$. The algebra on the left is
generated separately on the two sides of $I$, while the one on the
right can also contain charge transporters connecting the two sides.
We require arbitrarily long separating intervals $I$, but impose no
uniform bound on the indices.

The recognition theorem applies under the weaker rationality hypothesis
of Definition~\ref{def:rational-quasi-local}. In fact,
even a stabilized fusion spin chain can fail to be strongly additive.
For instance, in $\mathrm{Vec}_{\mathbb Z/2}$ with generator
$\mathbf 1\oplus g$, where $g$ is the nontrivial simple object,
the two one-site algebras generate $\mathbb C^4$ inside the two-site
algebra $M_2(\mathbb C)\oplus M_2(\mathbb C)$ before stabilization.
Tensoring with the ancillary factors preserves this proper inclusion.

\section{Local extensions and fusion category symmetries}
\label{sec:symmetry-inclusions}

\subsection{Local extensions}

We use the Q-system description of extensions from
\cite[Section~3.1]{EJ}.

\begin{defn}\label{def:local-inclusion}
Let $\mathfrak P$ be a quasi-local algebra satisfying weak
algebraic Haag duality. A \emph{local extension} is an inclusion
$\mathfrak P\subseteq\mathfrak F$ equipped with a faithful conditional
expectation $E:\mathfrak F\to\mathfrak P$ of finite Watatani index
\cite{WatataniIndex}, such that
$$
 Q={}_{\mathfrak P}\mathfrak F_{\mathfrak P},\qquad
 \langle a,b\rangle=E(a^*b),
$$
with its inherited multiplication and unit, is a connected
commutative Q-system in $\DHR(\mathfrak P)$. We also say \emph{local
inclusion} or \emph{finite local extension}, and suppress the word
\emph{dual} in the Q-system normalization of \cite{CHJP,EJ}.
\end{defn}

The extension carries the canonical interval algebras
\begin{equation}\label{eq:canonical-extension-localization}
 \mathfrak F(I):=\mathfrak F\cap\mathfrak P(I^c)'.
\end{equation}
These are von Neumann algebras with separable predual and normal
inclusions. Their union is norm dense in $\mathfrak F$, and $E$
is locally normal. These facts follow from the finite-coordinate
argument in Lemma~\ref{lem:rec:coefficient-filtration}, which
applies to any finite-index extension whose realization
correspondence is DHR.

If $\mathfrak P$ satisfies algebraic Haag duality, this net is
strictly local and satisfies
$$
 \mathfrak P\cap\mathfrak F(I)=\mathfrak P(I),\qquad
 \mathfrak F\cap\mathfrak F(I^c)'=\mathfrak F(I)
$$
by \cite[Theorem~3.12]{EJ}. For a weak duality constant $D$, the
same argument only gives commutation at sufficiently large separation:
$$
 \begin{gathered}
 [\mathfrak F(I),\mathfrak F(J)]=0
 \quad\text{if }\operatorname{dist}(I,J)>2D,\\
 E(\mathfrak F(I))\subseteq\mathfrak P(I^{+D}).
 \end{gathered}
$$
Indeed, suppose $I$ lies to the left of $J$. We can enlarge $I$ only
to the left and $J$ only to the right until both admit localized
projective bases. Their separation is unchanged. The coefficients
of the basis expansions lie in the $D$-enlargements of these
intervals, which remain disjoint. Q-system commutativity now gives
the separated-interval calculation \cite[Theorem~3.12 and
Remark~3.13]{EJ}. Also
$\mathfrak P(I)\subseteq\mathfrak P\cap\mathfrak F(I)
\subseteq\mathfrak P(I^{+D})$, so the induced base net differs
from the original by bounded spread.

The following elementary observation restores strict locality
without changing the bounded-spread class.

\begin{lem}[Strictly local replacement]
\label{lem:strict-local-replacement}
Suppose $I\mapsto\mathfrak X(I)$ satisfies the quasi-local algebra
axioms except that commutation is only assumed when
$\operatorname{dist}(I,J)>R$, for a fixed integer $R\ge0$.
Then
$$
 \mathfrak X_{\mathrm{loc}}(I)
 :=\mathfrak X(I)\cap\mathfrak X(I^c)'
$$
defines a strictly local quasi-local algebra with the same underlying
C$^*$-algebra. The identity is a bounded-spread isomorphism with
support bounds
\begin{equation}\label{eq:strict-local-replacement}
 \mathfrak X_{\mathrm{loc}}(I)\subseteq\mathfrak X(I)
 \subseteq\mathfrak X_{\mathrm{loc}}(I^{+R}).
\end{equation}
Weak algebraic Haag duality, when present, is preserved.
\end{lem}
\begin{proof}
Isotony is immediate. If $I\cap J=\varnothing$, then
$\mathfrak X_{\mathrm{loc}}(J)$ commutes with $\mathfrak X(I)$,
hence with $\mathfrak X_{\mathrm{loc}}(I)$.
Every element of $\mathfrak X(I)$ belongs to
$\mathfrak X(I^{+R})$ and commutes with
$\mathfrak X((I^{+R})^c)$, proving
\eqref{eq:strict-local-replacement} and norm density.
For an exterior observable $y\in\mathfrak X(J)$, we choose an interval
$K$ containing $I\cup J$. The map $x\mapsto xy-yx$ from $\mathfrak X(I)$
to $\mathfrak X(K)$ is weak*-continuous by normality of the inclusion
and separate weak* continuity of multiplication. Intersecting its kernels
over all such $y$ gives $\mathfrak X_{\mathrm{loc}}(I)$. This weak*-closed
$*$-subalgebra has separable predual, since its predual is a quotient
of the predual of $\mathfrak X(I)$. All inclusions and
comparison maps are normal, being restrictions of the original
normal inclusions. Finally, the support-enlargement proof of
\cite[Proposition~2.11]{JonesDHR} applies to
\eqref{eq:strict-local-replacement} and preserves weak algebraic
Haag duality.
\end{proof}

We apply the lemma to \eqref{eq:canonical-extension-localization}
with $R=2D$. The resulting strictly local algebras still contain
$\mathfrak P(I)$: by their definition, the canonical algebras
$\mathfrak F(J)$ commute with $\mathfrak P(I)$ whenever
$I\cap J=\varnothing$. Moreover,
$$
 \mathfrak F\cap\mathfrak F_{\mathrm{loc}}(I^c)'
 \subseteq\mathfrak F\cap\mathfrak P(I^c)'
 =\mathfrak F(I)
 \subseteq\mathfrak F_{\mathrm{loc}}(I^{+2D}).
$$
Thus the strictly local replacement satisfies weak algebraic Haag
duality, and the same bound gives relative weak duality over
$\mathfrak P$. The expectation remains locally normal
and bounded spread, and local projective bases remain local after
a uniform enlargement. We retain $\mathfrak F(I)$ for the
canonical interval algebras; references to $\DHR(\mathfrak F)$
and rationality use their strictly local replacement whenever needed.
Concrete models below are compared with
\eqref{eq:canonical-extension-localization}; a bounded-spread
equivalent realization describes the same extension.

\subsection{Symmetry inclusions and reconstruction}\label{subsec:symmetry-inclusions}

We now assume $\mathfrak P$ is rational, with
$\DHR(\mathfrak P)\simeq\Hilb(\mathcal U)$ as in
Definition~\ref{def:rational-quasi-local}. A finite local extension
has $Q\in\mathcal U$.

\begin{defn}\label{def:symmetry}
A \emph{symmetry inclusion} is a finite local extension
$\mathfrak P\subseteq\mathfrak F$ of a rational quasi-local
algebra whose inclusion Q-system $Q\in\mathcal U$ is
\emph{Lagrangian}:
$$
 d(Q)^2=\operatorname{Dim}(\mathcal U),\qquad
 \operatorname{Dim}(\mathcal U)
 =\sum_{x\in\Irr(\mathcal U)}d(x)^2.
$$
The algebra $\mathfrak P$ is the \emph{symmetric observable
algebra}. The inclusion's \emph{symmetry category} is
$\E=\mathcal U_Q$, the finite right $Q$-modules with relative
tensor product defined using negative $\alpha$-induction.
\end{defn}

With the strictly local replacement understood, we use the
Hilbert-completed version of \cite[Definition~3.17]{EJ} given in
\cite[Definition~2.11 and the paragraph following it]{BJ}. The full
DHR category is $\Hilb(\mathcal U)$, and soliton reconstruction
identifies $\mathcal U_Q$ with the dualizable solitons.
Lagrangian extensions are maximal; when $\mathcal U$ is Witt
trivial, every maximal connected commutative Q-system is
Lagrangian \cite[Theorem~5.13 and Corollary~5.14]{DMNO}.

\begin{prop}[Reconstruction of the symmetry category]\label{prop:symmetry-reconstruction}
A finite local extension of a rational algebra is a symmetry
inclusion if and only if $\DHR(\mathfrak F)\simeq\Hilb$.
For such an inclusion,
$$
 \mathcal U\simeq\mathcal Z(\E).
$$
In particular, an extension of a rational algebra realized on
$\Mat(\mathbb Z)$ with its usual local structure is a symmetry
inclusion.
\end{prop}

\begin{proof}
We first check local normality in the reconstruction of
\cite[Theorem~3.15]{EJ}. By Lemma~\ref{lem:rec:local-infinite-multiplicity},
every sufficiently long base interval contains a unital copy of
$B(\ell^2(\mathbb N))$, also contained in the corresponding extension
algebra. Thus neither interval algebra has a nonzero finite type~I
summand. The matrix coefficients of a local observable in a localized
basis commute with the exterior base algebra of any interval containing
the observable and the localization interval of the basis. Weak relative Haag duality puts
them in a local matrix corner with separable predual. The resulting
$*$-homomorphism is normal by \cite[Theorem~2.3]{BJ}, first on
sufficiently long intervals and then on their subintervals.
The local-module equivalence of \cite[Theorem~3.15]{EJ} therefore gives
\begin{equation}\label{eq:local-modules-DHR}
 \DHR(\mathfrak F)\simeq\DHR(\mathfrak P)^0_Q
 \simeq\Hilb(\mathcal U_Q^0),
\end{equation}
where the superscript $0$ denotes local (dyslectic) right modules
\cite[Section~3.5]{DMNO}. Here we use the strictly local replacement
of Lemma~\ref{lem:strict-local-replacement}; the localized bases
and expectation have the same required properties after a uniform
enlargement. Now
\cite[Corollary~3.32]{DMNO} gives
$$
 \operatorname{Dim}(\mathcal U_Q^0)
 =\frac{\operatorname{Dim}(\mathcal U)}{d(Q)^2}.
$$
Thus $Q$ is Lagrangian precisely when
$\mathcal U_Q^0\simeq\operatorname{Vec}$.  The center equivalence
is \cite[Corollary~4.1]{DMNO}, with the tensor convention of
\cite[Section~2.4]{BJ}.  Triviality of
$\DHR(\Mat(\mathbb Z))$ follows from
\eqref{eq:stabilized-chain-DHR} with $\E=\operatorname{Vec}$.
\end{proof}

The equivalence $\mathcal U\simeq\mathcal Z(\E)$ identifies
DHR sectors of the symmetric observable algebra with generalized
symmetry charges, including twisted sectors
\cite[Sections~3--4]{BhardwajSchaferNamekiCharges}. Their
half-braidings record how charges cross symmetry defects.

The SymTFT framework encodes symmetry and anomaly data in a topological
field theory in one higher dimension
\cite{ApruzziEtAlSymTFT,FreedMooreTeleman,KaidiOhmoriZheng}.
Related approaches describe noninvertible anomalies and categorical
symmetries using bulk topological order
\cite{JiWenNoninvertibleAnomalies,JiWenCategoricalSymmetry,ChengWilliamson},
and use topological holography to study phase transitions and protected
gaplessness \cite{ChatterjeeWen,MoradiMoosavianTiwari}.
Categorical descriptions of topological phases, gapless edges, and
quantum liquids provide a complementary mathematical perspective
\cite{KongZhengGaplessEdges,KongLanWenZhangZheng,KongZhengQuantumLiquidsI,KongZhengQuantumLiquidsII,KongZhengQuantumLiquidsIII}.

There is another way to realize $\E$ as a category of \emph{solitonic}
$\mathfrak F$--$\mathfrak F$ correspondences
\cite[Definition~3.14 and Theorem~3.15]{EJ}.
An object $Y$ of $\DHR_-(\mathfrak F\mid\mathfrak P)$ is a
locally normal correspondence for which there is $\ell_Y\ge0$
such that every interval $I=[a,b]$ with
$\operatorname{diam}(I)\ge\ell_Y$ admits a finite right projective
basis $(q_i)$ satisfying
\begin{equation}\label{eq:solitonic-symmetry-localization}
 \begin{aligned}
 p q_i&=q_i p &&\bigl(p\in\mathfrak P(I^c)\bigr),\\
 f q_i&=q_i f &&\bigl(f\in\mathfrak F(\mathbb Z_{>b})\bigr).
 \end{aligned}
\end{equation}
These equalities compare the left and right module actions.
Morphisms are adjointable bimodule maps, and fusion is the
relative tensor product of correspondences over $\mathfrak F$.

For $(X,m_X)\in\mathcal U_Q$, we equip $X$ with the left $Q$-action
$m_Xc_{X,Q}^{-1}$. Realizing this $Q$--$Q$ bimodule gives the
soliton $Y_X$ and a unitary tensor equivalence
$$
 \E\simeq\DHR_-(\mathfrak F\mid\mathfrak P)_0,
 \qquad
 Y_{X\otimes_Q Z}\cong Y_X\otimes_{\mathfrak F}Y_Z.
$$

\begin{figure}[htbp]
\centering
\begin{tikzpicture}[font=\small,line cap=round,line join=round]
 \begin{scope}
  \node at (3,3.85) {(a) Symmetry transparency};
  \draw[->,black!55] (.1,-.85)--(.1,-.1)
    node[above] {$t$};
  \draw[->,black!55] (.1,-.85)--(.85,-.85)
    node[right] {$x$};
  \draw[netred,very thick]
    (1.5,0) .. controls (1.5,.75) and (.65,.75) .. (.65,1.5)
    .. controls (.65,2.25) and (1.5,2.25) .. (1.5,3);
  \node[above,netred] at (1.5,3) {$X$};
  \fill[netblue] (1.5,1.5) circle (2.5pt);
  \node[right=4pt,netblue] at (1.5,1.5) {$p$};
  \node at (3,1.5) {$=$};
  \draw[netred,very thick]
    (4.5,0) .. controls (4.5,.75) and (5.35,.75) .. (5.35,1.5)
    .. controls (5.35,2.25) and (4.5,2.25) .. (4.5,3);
  \node[above,netred] at (4.5,3) {$X$};
  \fill[netblue] (4.5,1.5) circle (2.5pt);
  \node[left=4pt,netblue] at (4.5,1.5) {$p$};
  \node[netblue] at (3,-.55)
    {$p\in\mathfrak P$};
 \end{scope}
 \begin{scope}[xshift=7cm]
  \node at (3.05,3.85) {(b) Defect-creating string};
  \node at (3.05,2.85) {Time slice $t=0$};
  \fill[netred!8] (2.5,.92) rectangle (3.5,1.38);
  \draw[->,black!55] (.1,1.15)--(6.15,1.15)
    node[right] {$x$};
  \draw[netred,very thick] (.15,1.15)--(3,1.15);
  \draw[netred,very thick,-{Stealth[length=2mm]}]
    (.3,1.15)--(1.1,1.15);
  \fill[netred] (3,1.15) circle (2.5pt);
  \node[above=5pt,netred] at (3,1.15) {$q_i$};
  \node[above=5pt,netred] at (1.55,1.15) {$X$};
  \node[below] at (.55,1.05) {$-\infty$};
  \node[above,align=center] at (4.9,1.65)
    {$f q_i=q_i f$\\$f\in\mathfrak F(\mathbb Z_{>b})$};
  \draw[gray,dashed] (2.5,.65)--(2.5,1.6)
    (3.5,.65)--(3.5,1.6);
  \node[below] at (2.5,.65) {$a$};
  \node[below] at (3.5,.65) {$b$};
  \draw (2.5,.1)--(2.5,-.03)--(3.5,-.03)--(3.5,.1);
  \node[below] at (3,-.03) {$I$};
  \draw[netblue,thick] (.15,-.7)--(2.5,-.7)
    (3.5,-.7)--(6.05,-.7);
  \node[below,netblue] at (3.05,-.95)
    {$p q_i=q_i p,\quad p\in\mathfrak P(I^c)$};
 \end{scope}
\end{tikzpicture}
\caption{A symmetry defect and its solitonic realization. Left: a
localized symmetric observable can pass through the topological defect
line. Right: the string is labelled by the defect $X$, and its endpoint
by a projective-basis vector $q_i\in Y_X$; the defect is brought in
from left infinity. The displayed commutation
relations compare the left and right module actions: symmetric
observables commute with $q_i$ on either side away from $I$, while
all observables to the right commute with it.}
\label{fig:defect-soliton}
\end{figure}
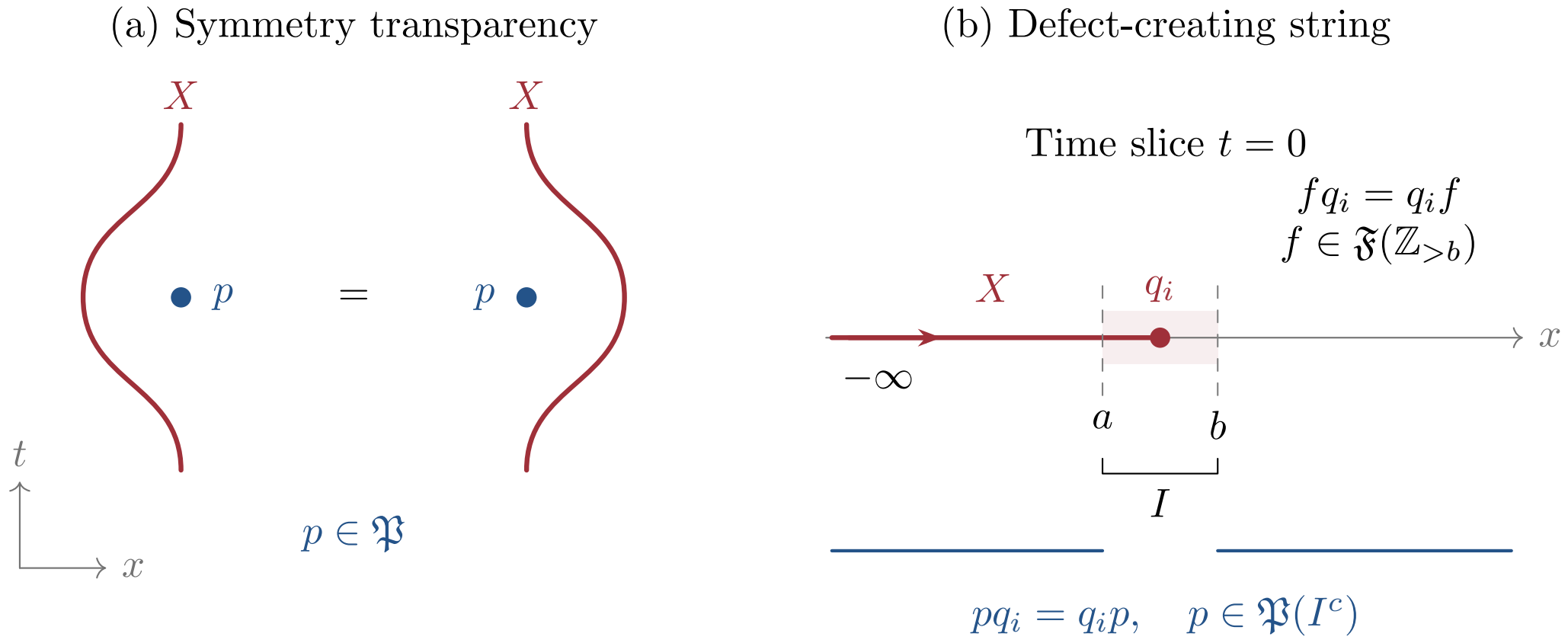

Physically, $Y$ describes a defect near $I$ with a string extending
to left infinity (Figure~\ref{fig:defect-soliton}). Symmetric observables commute with its localized
basis vectors on both sides of $I$, while all observables commute
with them to the right. Using our conventions, positive induction reverses the half-line
condition and realizes $\E^{\mpo}$
\cite[Section~3.2 and Remark~3.20]{EJ}.

The extreme $\mathfrak P$-bimodular ucp maps on $\mathfrak F$
form the finite hypergroup of normalized fusion rules of $\E$,
with common fixed-point algebra $\mathfrak P$
\cite[Theorem~3.22 and Corollary~3.23]{EJ}; see also \cite{Bischoff}. Thus these quantum channels describe the symmetries, while the
solitonic DHR bimodules describe the symmetry defects.

\begin{defn}\label{def:coarse-symmetry-equivalence}
A \emph{coarse equivalence} of symmetry inclusions is a
bounded-spread isomorphism
$$
 \alpha:\mathfrak F_1\xrightarrow{\cong}\mathfrak F_2,
 \qquad \alpha(\mathfrak P_1)=\mathfrak P_2.
$$
They are \emph{stably equivalent} if their stabilizations by
$\Mat(\mathbb Z)$ are coarsely equivalent.
\end{defn}

Connectedness makes the inclusion irreducible, so its finite-index
expectation is unique \cite[Section~3, following Definition~3.4]{EJ}.
Thus $\alpha E_1=E_2\alpha$, and this agrees with
\cite[Definition~3.7]{EJ}.  The induced braided
DHR equivalence carries one inclusion Q-system to the other,
and hence intertwines their symmetry categories and
$\alpha$-induced tensor products \cite[Remark~3.19]{EJ}.

\FloatBarrier

\subsection{Quasi-local algebras of anyon models and their stabilizations}\label{subsec:anyon-chains}

One-dimensional anyon models give concrete examples of symmetry inclusions.  We use the operator algebraic description of \cite{JSW},
with the module-category conventions of \cite[Section~2.6]{BJ}.
Let $\E$ be a unitary fusion category and $\mathcal M$ an
indecomposable finite semisimple unitary right $\E$-module category.  We set
$$
 \D:=\E^*_{\mathcal M}=\End_\E(\mathcal M),\qquad
 \mathsf U:\D\longrightarrow\End(\mathcal M),
$$
where $\mathsf U$ forgets the module-functor structure.  We choose a
\emph{strong tensor generator} $X\in\D$, meaning that every simple
object of $\D$ occurs in one common tensor power $X^{\otimes k}$,
with $k\ge1$.
The functor $\mathsf U$ gives the inclusion
\begin{equation}\label{eq:anyon-inclusion}
 \mathfrak P_X:=\mathfrak A(\D,X)
 \subset
 \mathfrak F_X:=\mathfrak A\bigl(\End(\mathcal M),\mathsf U(X)\bigr).
\end{equation}
On an $n$-site interval we apply $\mathsf U$ to
$\End_\D(X^{\otimes n})$ and use its tensorators to identify
$\mathsf U(X^{\otimes n})$ with $\mathsf U(X)^{\circ n}$.  These maps
commute with tensoring with identities, so they induce a map of the quasi-local algebras.

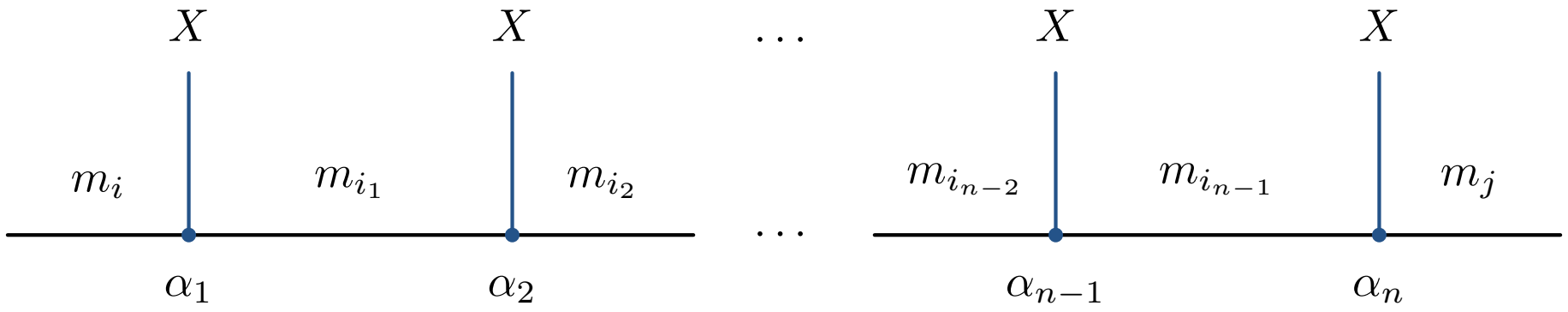
\begin{figure}[htbp]
\centering
\begin{tikzpicture}[font=\small,line width=.8pt,line cap=round]
  \draw (0,0)--node[above=4pt] {$m_i$} (1.4,0);
  \draw (1.4,0)--node[above=4pt] {$m_{i_1}$} (3.9,0);
  \draw (3.9,0)--node[above=4pt] {$m_{i_2}$} (5.3,0);
  \node at (6,0) {$\cdots$};
  \draw (6.7,0)--node[above=4pt] {$m_{i_{n-2}}$} (8.1,0);
  \draw (8.1,0)--node[above=4pt] {$m_{i_{n-1}}$} (10.6,0);
  \draw (10.6,0)--node[above=4pt] {$m_j$} (12,0);

  \foreach \x/\r in {1.4/1,3.9/2,8.1/{n-1},10.6/n} {
    \draw[netblue] (\x,0)--(\x,1.25) node[above=3pt,black] {$X$};
    \fill[netblue] (\x,0) circle (1.6pt);
    \node[below=5pt] at (\x,0) {$\alpha_{\r}$};
  }
  \node at (6,1.5) {$\cdots$};
\end{tikzpicture}
\caption{The fusion-tree basis of the local Hilbert space $H^{(n)}_{ij}$.
Each vertical leg carries the anyon $X\in\D$, and the horizontal
edges carry simple module labels in $\mathcal M$.
The vertex at site $r$ is a basis morphism
$\alpha_r:m_{i_{r-1}}\to\mathsf U(X)(m_{i_r})$,
with $i_0=i$ and $i_n=j$.
Reading the tree from left to right gives a morphism
$m_i\to\mathsf U(X)^{\circ n}(m_j)$.}
\label{fig:anyon-local-hilbert-space}
\end{figure}

Here $\mathfrak F_X$ is the quasi-local algebra of the anyon model,
and $\mathfrak P_X$ is its subalgebra of symmetric observables.
To describe its local Hilbert spaces, we choose
simple representatives $m_1,\ldots,m_q$ of $\mathcal M$ and put
$$
 H_{ij}=\Hom_{\mathcal M}\bigl(m_i,\mathsf U(X)(m_j)\bigr),\qquad
 H^{(n)}_{ij}
 =\bigoplus_{i_1,\ldots,i_{n-1}}
 H_{ii_1}\otimes H_{i_1i_2}\otimes\cdots\otimes H_{i_{n-1}j}.
$$
For $n=1$, we set $H^{(1)}_{ij}=H_{ij}$.  Then $H^{(n)}_{ij}\cong
\Hom_{\mathcal M}(m_i,\mathsf U(X)^{\circ n}(m_j))$, and
\begin{equation}\label{eq:anyon-path-algebra}
 \mathfrak F_X(J)
 \cong\bigoplus_{i,j=1}^q B(H^{(n)}_{ij}),\qquad |J|=n.
\end{equation}
A pure tensor in a summand of $H^{(n)}_{ij}$ is depicted in
Figure~\ref{fig:anyon-local-hilbert-space}.

Equivalently, a basis vector is specified by a path of length $n$
in the action graph of $X$, with a basis choice at each step.
Adjacent edges must have matching vertex labels, and local operators
preserve the two endpoints. Tensoring with identities extends
these operators to paths enlarged on either side.  When $q=1$ there is only one vertex label, so the matching
condition is automatic and we recover the quasi-local algebra of
an ordinary tensor-product spin chain.

By \cite[Examples~3.6 and~3.18]{EJ} and
\cite[Sections~2.5--2.6]{BJ}, \eqref{eq:anyon-inclusion} is an
irreducible local inclusion, with
$$
 \DHR(\mathfrak P_X)\simeq\mathcal Z(\D).
$$
Its inclusion Q-system is the Lagrangian algebra
$L_{\mathcal M}\in\mathcal Z(\D)$ associated with $\mathcal M$
as a left $\D$-module category, with symmetry category $\E$
in the finite-category convention of \cite{EJ}. This is the
unstabilized prototype of our symmetry inclusions, but the
quasi-local algebras are not stable. Indeed, a bounded-spread isomorphism from either
stabilization back to the corresponding quasi-local algebra would embed a one-site copy
of $B(\ell^2(\mathbb N))$ into a finite-dimensional enlarged interval
algebra.

Using the stabilization convention following
Example~\ref{Tensor categorical nets}, we add the same ancillas to both sides:
\begin{equation}\label{eq:stabilized-anyon-inclusion}
 \mathfrak P_X^\infty:=\mathfrak P_X\otimes\Mat(\mathbb Z)
 \subset
 \mathfrak F_X^\infty:=\mathfrak F_X\otimes\Mat(\mathbb Z).
\end{equation}
Both algebras are now stable, using a unitary
$\ell^2(\mathbb N)\otimes\ell^2(\mathbb N)
\cong\ell^2(\mathbb N)$ at every site.  If $E_X$ is the
expectation for \eqref{eq:anyon-inclusion}, its locally normal
stabilization $E_X\otimes\operatorname{id}$ has local projective
bases $(b_i\otimes1)$ whenever $(b_i)$ is a local projective
basis for $E_X$.

By \cite[Theorem~5.2 and Corollary~5.3]{BJ},
\begin{equation}\label{eq:anyon-full-DHR}
 \DHR(\mathfrak P_X^\infty)
 \simeq\Hilb\bigl(\mathcal Z(\D)\bigr),
\end{equation}
and the stabilized inclusion Q-system is $L_{\mathcal M}$.
The amplified local projective bases and weak Haag duality identify
the concrete extension net with its canonical localization up to
bounded enlargement: an element commuting with the exterior base
algebra has local coefficients in a nearby projective basis.
Here we use \cite[Lemma~4.3]{JSW} and \cite[Corollary~3.6]{BJ}. Thus
$\mathfrak P_X^\infty\subseteq\mathfrak F_X^\infty$ is a symmetry
inclusion in the sense of Definition~\ref{def:symmetry}, with symmetry
category $\E$. The Hilbert completion in \eqref{eq:anyon-full-DHR}
is the one described in Example~\ref{Tensor categorical nets}.
Moreover,
\begin{equation}\label{eq:anyon-ambient-Mat}
 \mathfrak F_X^\infty\cong_{\bs}\Mat(\mathbb Z),
\end{equation}
by \cite[Theorem~4.1]{BJ}, since $\End(\mathcal M)$ is Morita
equivalent to finite-dimensional Hilbert spaces.  We can therefore
transport the inclusion to $\Mat(\mathbb Z)$, giving the image subnet
its induced local algebras.  This realizes $\E$ as the symmetry
category of a symmetry inclusion into $\Mat(\mathbb Z)$
\cite[Theorem~3.9 and Remark~3.19]{EJ}.

The extension construction of \cite[Section~4]{JSW} and
the classification in \cite[Section~5]{BJ} tell us what happens
to a stabilized fusion spin chain under a local extension.

\begin{prop}[Local extensions and reconstruction of the anyon model]
\label{prop:stable-extension-reconstruction}
\label{lem:stable-local-extensions}
Suppose $\mathfrak X$ is bounded-spread isomorphic to a stabilized
fusion spin chain.
\begin{enumerate}[label=\textup{(\roman*)}]
\item For every local extension $\mathfrak X\subseteq\mathfrak Y$,
the algebra $\mathfrak Y$ is bounded-spread isomorphic to a stabilized fusion spin chain.
\item If $\mathfrak X\subseteq\mathfrak Y$ is a symmetry inclusion
with symmetry category $\mathcal S$, it is coarsely equivalent to
the symmetry inclusion of every stabilized anyon model with symmetry category
equivalent to $\mathcal S$. In particular,
$\mathfrak X\cong_{\bs}
\mathfrak A(\Hilb(\mathcal S),W_{\mathcal S})$.
\end{enumerate}
\end{prop}

\begin{proof}
For \textup{(i)}, we choose a unitary fusion category $\E$ and a
bounded-spread identification of $\mathfrak X$ with the quasi-local algebra $\mathfrak S_\E$. We transport the inclusion Q-system along this identification. By \cite[Theorem~5.2]{BJ}, it is a connected
commutative Q-system $K\in\mathcal Z(\E)$.
We set $V=\bigoplus_{x\in\Irr(\E)}x$.
The construction of \cite[Section~4]{JSW} realizes the
$K$-extension of $\mathfrak A(\E,V)$ as
$\mathfrak A(\E_K,\mathsf F_K(V))$, where $\E_K$ is the
indecomposable multifusion category of right $K$-modules and
$\mathsf F_K$ is the free-module tensor functor.
Realization commutes with stabilization, as in the proof of
\cite[Theorem~5.2]{BJ}, so uniqueness of Q-system realization
identifies $\mathfrak Y$ with the stabilization of
$\mathfrak A(\E_K,\mathsf F_K(V))$ over the chosen base isomorphism.
Since $\mathsf F_K(V)$ contains every simple object,
\cite[Theorem~4.1]{BJ} identifies this quasi-local algebra, up to
bounded spread, with the stabilized fusion spin chain associated to
a fusion corner of $\E_K$.

For \textup{(ii)}, $K$ is Lagrangian, so the same construction
gives the symmetry inclusion of an anyon model with symmetry category $\mathcal S$
\cite[Section~4, especially Remark~4.2]{JSW}.
By \cite[Theorem~5.6]{BJ}, all such stabilized inclusions are
coarsely equivalent. Taking the regular right $\mathcal S$-module
category gives the final assertion.

For our local-net conventions, the extension isomorphisms have
bounded spread by the relative-commutant
argument of \cite[Remark~3.10]{EJ} and the localized-basis
comparison above. They are locally normal because, for a local
projective basis $(b_i)$ and base isomorphism $\alpha$,
$$
 \Phi(a)=\sum_i\Phi(b_i)\alpha(E(b_i^*a))
$$
is a finite sum of normal coefficient maps. The same argument
applies to the inverse.
The comparison maps of \cite{BJ} are locally spatial.
\end{proof}

\section{Condensation representations}
\label{sec:general-recognition}

We label lattice cuts by integers: cut $k$ lies between sites $k$
and $k+1$. Thus the sites between cuts $a<b$ form the closed
lattice interval $[a+1,b]=\{a+1,\ldots,b\}$. Half-line algebras and
correspondences are indexed by cuts, while local algebras are
indexed by closed site intervals. In this section and
Appendix~\ref{app:condensation}, all complements are in $\mathbb Z$.
Half-line algebras are norm closures of the corresponding local
unions, and all localization bounds are uniform in interval position.

\subsection{Condensation and the local dual completion}

For a faithful locally normal representation on $H$, we set
\begin{equation}\label{eq:rec:cuts}
 N_k=\pi(\mathfrak P(\mathbb Z_{\le k}))'',\qquad
 M_k=\pi(\mathfrak P(\mathbb Z_{>k}))'.
\end{equation}
All commutants below are in $B(H)$. Thus $N_k$ is the represented
left half-line algebra, and $M_k$ is the commutant of the represented
right half-line algebra. We define the local dual completion by
\begin{equation}\label{eq:rec:dual-completion}
 \mathfrak F([a+1,b])=M_a'\cap M_b,\qquad
 \mathfrak F=
 \overline{\bigcup_{a<b}\mathfrak F([a+1,b])}^{\|\cdot\|}.
\end{equation}
We write $\mathfrak F_\pi$ when the representation needs to be specified.
This system is local: when $b\leq c$, its algebras for
$[a+1,b]$ and $[c+1,d]$ lie in $M_c$ and $M_c'$, respectively.
The exterior commutants $\pi(\mathfrak P(I^c))'$ need not agree
with $\mathfrak F(I)$ or form a local net.

The induced base has the local algebras
$$
 \widehat{\mathfrak P}(I)
 =\pi(\mathfrak P)\cap\mathfrak F(I).
$$
Proposition~\ref{prop:rec:geometric-completion} below compares
this local structure with the original one.

Now suppose $\mathfrak P$ is simple and rational, with finite
modular category $\mathcal U$. The category $\mathcal U$ acts
on locally normal representations by interior tensor product.
For an irreducible representation $\pi$ on $H$, its \emph{internal
End} has coefficient spaces
\begin{equation}\label{eq:rec:internal-end-coefficients}
 \mathcal H_\pi(X)=
 \Hom_{\mathfrak P}(X\boxt_{\mathfrak P}H,H),
 \qquad X\in\mathcal U.
\end{equation}
A coefficient $f$ describes a way to absorb the charge $X$ into
the representation. For $f\in\mathcal H_\pi(X)$ and
$g\in\mathcal H_\pi(Y)$, composition $f\circ(1_X\boxt g)$
belongs to $\mathcal H_\pi(X\boxt_{\mathfrak P}Y)$; it describes
successive absorption and gives the algebra multiplication
\cite[Section~5]{EJ}. Irreducibility gives
$\mathcal H_\pi(\mathbf1)=\pi(\mathfrak P)'=\mathbb C$.
Its coefficient spaces are finite-dimensional
\cite[Proposition~2.8]{JPRealizations}; since $\mathcal U$ is
finite, this connected W$^*$-algebra object is represented by a
connected Q-system $L_\pi\in\mathcal U$
\cite[Theorem~A]{JPCompact}, with
$$
 \Hom_{\mathcal U}(X,L_\pi)\cong\mathcal H_\pi(X).
$$
We call $L_\pi$ the \emph{condensation algebra} of $\pi$.

Its C$^*$-realization $\mathfrak C_\pi=|L_\pi|$ is a finite-index extension
of $\mathfrak P$. Evaluation realizes its coefficients as operators:
\begin{equation}\label{eq:rec:evaluation}
 \varepsilon_\pi:\mathfrak C_\pi\longrightarrow B(H),\qquad
 \varepsilon_\pi(f\otimes\xi)\eta=f(\xi\boxt\eta).
\end{equation}
This is a faithful $*$-homomorphism extending $\pi$
(Proposition~\ref{prop:rec:internal-end}). If $\xi$ is localized
in $I$, then $\xi b=b\xi$ for $b\in\mathfrak P(I^c)$, so the
evaluated operator commutes with $\pi(\mathfrak P(I^c))$.
It is therefore localized relative to the original observables.

Half-line weak Haag duality, as in condition (i) below, makes
$L_\pi$ braided commutative by \cite[Theorem~5.6]{EJ}.
The reason is geometric: coefficient operators localized in
sufficiently separated intervals commute, and the DHR braiding
exchanges the corresponding localized bases. Faithful evaluation
then gives $mc_{L_\pi,L_\pi}=m$. The realization and local
normality statements needed here are recorded in
Appendix~\ref{app:condensation}.

\begin{defn}[Condensation representation]
\label{def:rec:representation}
Let $\mathfrak P$ be simple and rational, with modular category
$\mathcal U$ as in Definition~\ref{def:rational-quasi-local}.
A unital locally normal representation $\pi$ on a nonzero
separable Hilbert space is a \emph{condensation representation}
if:
\begin{enumerate}[label=\textup{(\roman*)}]
\item (Weak half-line duality) for some integer $u\geq0$ and every $k$,
\begin{equation}\label{eq:rec:cut-interlace}
 N_k\subseteq M_k\subseteq N_{k+u};
\end{equation}
\item (Half-line split property) for some integer $s\geq0$ and every $k$, there is a type I factor
$T_k$ such that $N_k\subseteq T_k\subseteq N_{k+s}$;
\item (Condensation completeness)
\begin{equation}\label{eq:rec:field-completeness}
 \varepsilon_\pi(|L_\pi|)=\mathfrak F.
\end{equation}
\end{enumerate}
\end{defn}

Simplicity makes $\pi$ faithful. Half-line duality and splitness
imply irreducibility, as proved below, so the first two conditions
already make $L_\pi$ a well-defined Q-system. Completeness says that every
observable in the local dual completion comes from absorbed
DHR charges.

In fact, local splitness of $\mathfrak P$ follows from (ii) alone,
without assuming it as part of rationality. For finite intervals
$I,J$ with $\max I=k$ and $\min J>k+s$, locality gives
$$
 \pi(\mathfrak P(I))\subseteq N_k\subseteq T_k,
 \qquad
 \pi(\mathfrak P(J))\subseteq N_{k+s}'\subseteq T_k'.
$$
The type I decomposition for $T_k$ puts these algebras on separate
Hilbert-space tensor factors, so their multiplication map is a normal
spatial tensor-product isomorphism onto their join. Faithfulness and
local normality of $\pi$ transfer this identification to the original
local algebras. Thus the local split bound can be taken to be $s$;
neither weak half-line duality nor condensation completeness is needed
for this implication.

Under (i) and (ii), condition (iii) is equivalent to saying that
$\widehat{\mathfrak P}\subseteq\mathfrak F$ is a finite
local extension in the sense of Definition~\ref{def:local-inclusion};
its inclusion Q-system is then $L_\pi$
(Proposition~\ref{prop:rec:finite-extension}). A finite Watatani-index
expectation gives a global projective basis for the extension. DHR
localization requires that such a basis can be chosen in every sufficiently
long interval \cite[Definition~3.3]{EJ}. For a locally normal expectation
preserving the induced interval algebras, this can be checked by comparing
the local and global Watatani indices (Remark~\ref{rem:rec:block-expectation}).

\subsection{A criterion for condensation}

For completely rational quasi-local algebras, we can dispense with
the completeness hypothesis altogether if we assume exact half-line
Haag duality. In this case the split property at infinity already
forces every observable in the local dual completion to arise from
condensing DHR charges.

\begin{thm}[A criterion for condensation]\label{thm:vacuum-criterion}
Let $\mathfrak P$ be a simple, completely rational quasi-local algebra
over $\mathbb Z$, and let $\pi$ be an irreducible unital locally normal
representation on a nonzero separable Hilbert space $H$. Suppose that
$\pi$ satisfies half-line Haag duality, i.e.\ $N_k=M_k$ for every $k$.
Then $\pi$ is a condensation representation if and only if it is
split at infinity, i.e.\ there is an integer $s\geq0$ such that
$N_k\subseteq N_{k+s}$ is split for every $k$.
\end{thm}

\begin{proof}
Every condensation representation is split at infinity by
Definition~\ref{def:rec:representation}\textup{(ii)}. Conversely,
suppose that $s$ is a split distance for $\pi$. Half-line Haag
duality gives \textup{(i)} with $u=0$, so it remains to prove
completeness. We will construct a finite-index expectation onto
the represented observables and show that it admits a projective
basis localized in any sufficiently long interval.

By Definition~\ref{def:completely-rational-quasi-local}\textup{(iii)}
we can choose $I\Subset J$ with $|I|\geq s$ for which
\eqref{eq:vacuum-two-interval} has finite index. For finite intervals
$U$ we write $P(U)=\pi(\mathfrak P(U))$. By half-line duality,
$$
 F(U)=\mathfrak F_\pi(U)=\pi(\mathfrak P(U^c))',
 \qquad \widehat P(U)=\pi(\mathfrak P)\cap F(U).
$$
Simplicity and local normality allow us to compute the index of
\eqref{eq:vacuum-two-interval} in this representation. Strong
additivity and irreducibility give
$P(U)\vee\pi(\mathfrak P(U^c))''=B(H)$, so
$P(U)'\cap F(U)=\mathbb C$. In particular, $P(U)$ and $F(U)$
are factors. The intermediate algebra $\widehat P(U)$ is a von
Neumann algebra, since weak algebraic Haag duality with bound $h$
gives $\widehat P(U)=P(U^{+h})\cap F(U)$.

We use twice the following index observation, as in the proof of
\cite[Proposition~5]{KLM}. If $C\subseteq D$ is a finite-index
inclusion of factors and $R\subseteq D'$, then
$C\vee R\subseteq D\vee R$ has finite index whenever both joins
are factors. Indeed, a finite-index expectation $C'\to D'$ is
$R$-bimodular, so it restricts to
$C'\cap R'\to D'\cap R'$ with the same Pimsner--Popa bound.
Taking commutants gives the assertion \cite[Sections~2.1 and~2.3]{LR}.

\smallskip
\noindent\emph{From two finite intervals to the two half-lines.}
For our chosen pair $I\Subset J$ we put
$$
 C=P(J_-)\vee P(J_+),\qquad D=P(J)\cap P(I)',\qquad
 R=\pi(\mathfrak P(J^c))''.
$$
Here $C'\cap D=Z(P(J))=\mathbb C$ by strong additivity.
The same additivity gives $C\vee R=F(I)'$. To see that
$D\vee R=P(I)'$, we use the intermediate type~I factor for
$P(I)\subseteq P(J)$ from
Definition~\ref{def:completely-rational-quasi-local}\textup{(ii)}
to write
$H=H_1\otimes H_2$ with
$$
 P(I)=P_1\otimes 1,\qquad P(J)=B(H_1)\,\overline\otimes\,P_2,
 \qquad R=1\otimes R_2.
$$
Since $P(J)\vee R=B(H)$, we have $P_2\vee R_2=B(H_2)$, and hence
$$
 D\vee R=(P_1'\,\overline\otimes\,P_2)\vee(1\otimes R_2)
 =P_1'\,\overline\otimes\,B(H_2)=P(I)'.
$$
Applying the index observation to $C\subseteq D$ and taking
commutants shows that $P(I)\subseteq F(I)$ has finite index.

\smallskip
\noindent\emph{Enlarging the interval.}
For $U=[a+1,b]\subseteq V=[c+1,d]$ we write
$A=P([c+1,a])\vee P([b+1,d])$, omitting empty intervals.
Strong additivity gives $P(V)=P(U)\vee A$. On the exterior it gives
$F(U)'=F(V)'\vee A$, or equivalently $F(V)\cap A'=F(U)$.
When $|U|\geq s$, we also have
\begin{equation}\label{eq:vacuum-enlargement}
 F(V)=F(U)\vee A.
\end{equation}
Indeed, splitness identifies $F(U)'=N_a\vee N_b'$ with
$N_a\,\overline\otimes\,N_b'$ by multiplication. The two pieces
of $A$ act in the respective tensor factors, so
\begin{align*}
 F(U)'\cap A'
 &=\bigl(N_a\cap P([c+1,a])'\bigr)
   \,\overline\otimes\,
   \bigl(N_b'\cap P([b+1,d])'\bigr)\\
 &=N_c\,\overline\otimes\,N_d'=F(V)'.
\end{align*}
For the second equality we used half-line duality and strong
additivity, for example $N_a'\vee P([c+1,a])=N_c'$.
Taking commutants proves \eqref{eq:vacuum-enlargement}.
With $U=I$, the index observation applied to $P(I)\subseteq F(I)$
and $A\subseteq F(I)'$ now gives finite index for
$P(V)\subseteq F(V)$ whenever $V\supseteq I$.

\smallskip
\noindent\emph{Localizing a projective basis.}
For any finite interval $U$, we can choose $V$ containing both
$I$ and $U^{+h}$. The finite-index normal expectation
$F(V)\to P(V)$ maps $F(U)$ into $P(V)\cap A'$ by bimodularity,
where $A$ is the algebra generated by the two added intervals.
Since $F(V)\cap A'=F(U)$ and $\widehat P(U)\subseteq P(U^{+h})$,
we have $P(V)\cap A'=\widehat P(U)$. Thus it restricts
to a finite-index expectation
$$
 E_U:F(U)\longrightarrow\widehat P(U).
$$
This expectation is unique since
$\widehat P(U)'\cap F(U)\subseteq P(U)'\cap F(U)=\mathbb C$.
Taking a common $V$
for any two nested intervals proves compatibility, as in
\cite[Lemma~11(a)]{KLM}. We therefore obtain an expectation
$E_\pi:\mathfrak F_\pi\to\pi(\mathfrak P)$ by norm continuity.

For every sufficiently long $U$, we have $|U|\geq s$ and
$\widehat P(U)$ is properly infinite by
Lemma~\ref{lem:rec:local-infinite-multiplicity}. We choose a finite
projective basis $(q_i)$ for $E_U$ in $F(U)$
\cite[Section~2.7, equation~(2.17)]{LR}. For any $V\supseteq U$,
$x\in F(U)$ and $y\in A\subseteq\widehat P(V)$, we have
$$
 \sum_i q_i E_V(q_i^*xy)
 =\sum_i q_i E_U(q_i^*x)y=xy.
$$
Since $A$ commutes with $F(U)$, the linear span of these products
is ultraweakly dense in $F(V)$ by \eqref{eq:vacuum-enlargement}.
Normality gives the basis identity on $F(V)$, and norm continuity
gives it on $\mathfrak F_\pi$. Thus $E_\pi$ has finite Watatani
index. Since each $q_i\in F(U)$ commutes with $\pi(\mathfrak P(U^c))$,
we have obtained a global projective basis localized in $U$ for
every sufficiently long $U$. The matrix coefficients
$E_V(q_i^*\,\cdot\,q_j)$ on $P(V)$, for $V\supseteq U$, are normal
with values in $P(V^{+h})$, giving local normality of the DHR
correspondence. Irreducibility of $\pi$ gives connectedness, and
the localized bases in disjoint intervals commute by locality of
$\mathfrak F_\pi$, giving braided commutativity as in the proof of
\cite[Theorem~3.12]{EJ}. Thus $\widehat{\mathfrak P}\subseteq
\mathfrak F_\pi$ is a finite local extension, so
Proposition~\ref{prop:rec:finite-extension} gives completeness.
\end{proof}

For a fixed representation of a simple, strongly additive rational
quasi-local algebra, the proof only uses local type~I interpolation
and finite two-interval index for a single pair $I\Subset J$ with
$|I|\geq s$. Requiring arbitrarily long separating intervals in
Definition~\ref{def:completely-rational-quasi-local} makes the
hypothesis independent of the split distance of the representation.

In the translation-invariant setting there is a useful way to check
the split hypothesis of Theorem~\ref{thm:vacuum-criterion} at a
single cut. Suppose that $\pi$ is the GNS representation of a
translation-invariant state, with GNS vector $\Omega$ cyclic and
separating for $N_s$ for some positive integer $s$. If the map
\begin{equation}\label{eq:vacuum-nuclearity}
 N_0\longrightarrow H,\qquad
 x\longmapsto\Delta_{N_s,\Omega}^{1/4}x\Omega
\end{equation}
is nuclear (cf.\ \cite[Eq.~(2.3)]{BLModularLocalization}), then
$N_0\subseteq N_s$ is split \cite[Theorem~3.3]{BDLModular}.
Translating an intermediate type~I factor gives the same split
distance at every cut. For a Poincar\'e covariant theory in
$1+1$ dimensions whose time-slice half-lines generate the
corresponding wedge algebras, the Bisognano--Wichmann property
gives the required half-line duality
\cite[Proposition~A.2]{TanimotoWedge}.

\subsection{The symmetry inclusion associated to a representation}

We now return to the general setting of
Definition~\ref{def:rec:representation}, allowing weak half-line
duality and assuming only rationality of the simple quasi-local
algebra $\mathfrak P$.

\begin{prop}[Geometry of the local dual completion]
\label{prop:rec:geometric-completion}
Let $\pi$ be a condensation representation of $\mathfrak P$,
with half-line duality bound $u$. Then:
\begin{enumerate}[label=\textup{(\roman*)}]
\item The local dual completion and exterior commutants satisfy
\begin{equation}\label{eq:rec:dual-comparison}
 \mathfrak F([a+1,b])
 \subseteq\underbrace{N_a'\cap M_b}_{\displaystyle
              \pi(\mathfrak P([a+1,b]^c))'}
 \subseteq\mathfrak F([a-u+1,b]).
\end{equation}
The two systems have the same norm completion.
\item The induced base $\widehat{\mathfrak P}$, with interval algebras
$\widehat{\mathfrak P}(I)=\pi(\mathfrak P)\cap\mathfrak F(I)$,
is bounded-spread isomorphic to $\mathfrak P$.
\item The canonical extension algebras satisfy
\begin{equation}\label{eq:rec:canonical-comparison}
 \mathfrak F([a+1,b])
 \subseteq\mathfrak F\cap\widehat{\mathfrak P}([a+1,b]^c)'
 \subseteq\mathfrak F([a-u+1,b+u]).
\end{equation}

\item The half-line closures and interval commutants satisfy
\begin{equation}\label{eq:rec:completion-half-lines}
 \begin{gathered}
 \mathfrak F(\mathbb Z_{\le k})''=M_k,\qquad
 \mathfrak F(\mathbb Z_{>k})''=M_k',\\
 \mathfrak F(I^c)'=\mathfrak F(I).
 \end{gathered}
\end{equation}
\item $\mathfrak F\cong_{\bs}\Mat(\mathbb Z)$.
\end{enumerate}
\end{prop}

\begin{proof}
The proofs of (i)--(iv) use only weak half-line duality and
splitness, without condensation completeness; (i)--(iii) do not
require splitness either. We will use these comparisons when
verifying completeness in Appendix~\ref{app:condensation}.
The inclusions in \eqref{eq:rec:dual-comparison} follow from
$N_a\subseteq M_a$ and $M_{a-u}\subseteq N_a$. They prove
equality of the norm completions and
$$
 \pi(\mathfrak P([a+1,b]))
 \subseteq\widehat{\mathfrak P}([a-u+1,b]).
$$
If $h$ is an algebraic duality bound, then
$$
 \widehat{\mathfrak P}(I)
 \subseteq\pi(\mathfrak P)\cap\pi(\mathfrak P(I^c))'
 \subseteq\pi(\mathfrak P(I^{+h})).
$$
In particular the induced interval algebra is the intersection of
$\mathfrak F(I)$ with the represented von Neumann algebra
$\pi(\mathfrak P(I^{+h}))$, so is a von Neumann algebra. These
inclusions give the asserted bounded-spread comparison,
including density of its local union.

Locality gives the first containment in
\eqref{eq:rec:canonical-comparison}. The induced exterior contains
$\pi(\mathfrak P(\mathbb Z_{\le a}))$ and
$\pi(\mathfrak P(\mathbb Z_{>b+u}))$, by the preceding interval
comparison. Its commutant in $\mathfrak F$ therefore lies in
$N_a'\cap M_{b+u}\subseteq\mathfrak F([a-u+1,b+u])$.
All these interval algebras are von Neumann algebras in the same
representation, so these inclusions are normal.

For (iv), an operator $z\in\pi(\mathfrak P)'$
belongs to $M_{k-u}\subseteq N_k\subseteq T_k$, and commutes
with $T_k\subseteq\pi(\mathfrak P)''$. Since $T_k$ is a factor,
$z$ is scalar. Thus $\pi(\mathfrak P)''=B(H)$,
$\bigcap_kM_k=\mathbb C$, and $\bigvee_kM_k=B(H)$.
We set $t=u+s$ and choose an integer $L>t$. The type I factors
$G_j=T_{jL+u}$ satisfy
\begin{equation}\label{eq:rec:split-interlace}
 M_{jL}\subseteq G_j\subseteq M_{jL+t}\subseteq G_{j+1},
 \qquad \bigcap_jG_j=\mathbb C,
 \qquad \bigvee_jG_j=B(H).
\end{equation}

For the left half-line, $G_j'\cap M_k\subseteq
\mathfrak F([jL+1,k])$ for all sufficiently negative $j$.
We choose $j_0$ with $G_{j_0}\subseteq M_k$. The type I
decomposition is
$M_k=G_{j_0}\overline\otimes(G_{j_0}'\cap M_k)$.
For $j\leq j_0$,
$$
 (G_j'\cap M_k)'=G_j\vee M_k'.
$$
In this fixed spatial decomposition, normal slice maps give
$$
 \bigcap_{j\leq j_0}(G_j\vee M_k')
 =(\bigcap_{j\leq j_0}G_j)\vee M_k'=M_k'.
$$
Taking commutants gives $\bigvee_{j\le j_0}(G_j'\cap M_k)=M_k$.
Thus the left interval algebras generate $M_k$.

For the right half-line, we choose $j_0$ with $M_k\subseteq G_{j_0}$.
For $j\geq j_0$,
$G_j=G_{j_0}\overline\otimes(G_{j_0}'\cap G_j)$, and
\eqref{eq:rec:split-interlace} implies that the second factors
generate $G_{j_0}'$. In this decomposition
$$
 M_k'=(M_k'\cap G_{j_0})\overline\otimes G_{j_0}'.
$$
Consequently the algebras $M_k'\cap G_j$, which lie in right
interval algebras of $\mathfrak F$, generate $M_k'$.
The reverse half-line containments follow from isotony. Taking
the commutant of $M_a\vee M_b'$ proves the last equality in
\eqref{eq:rec:completion-half-lines}.

Finally, we set $V_j=G_j'\cap G_{j+1}$. These are type I factors,
$G_{j+1}=G_j\overline\otimes V_j$, and
\begin{equation}\label{eq:rec:tensor-factor-comparison}
 \mathfrak F([iL+t+1,jL])
 \subseteq G_i'\cap G_j
 =V_i\overline\otimes\cdots\overline\otimes V_{j-1}
 \subseteq\mathfrak F([iL+1,jL+t]).
\end{equation}
Rationality includes stability, so
Lemma~\ref{lem:rec:local-infinite-multiplicity} makes every
sufficiently long local algebra of $\mathfrak P$ infinite-dimensional.
We increase $L$ so that
$\mathfrak P([iL+t+u+1,(i+1)L])$ is infinite-dimensional for
every $i$. Its represented image lies in $V_i$ by
\eqref{eq:rec:dual-comparison}, so every $V_i$ is isomorphic to
$B(\ell^2(\mathbb N))$. The displayed containments show that the tensor-factor
net and $\mathfrak F$ have the same norm completion and
give a bounded-spread isomorphism between them. Under these
tensor-product identifications, the interval inclusions are given
by tensoring with identities on the added factors. Identifying each
site Hilbert space with the tensor product of $L$ copies of $\ell^2(\mathbb N)$
returns to the original lattice spacing.
\end{proof}

\begin{prop}[The completion and its symmetry category]
\label{prop:rec:completion-symmetry}
For a condensation representation,
$\mathfrak F\cong_{\bs}\Mat(\mathbb Z)$ and
$\widehat{\mathfrak P}\subseteq\mathfrak F$ is a symmetry
inclusion. Its inclusion Q-system is the condensation algebra
$L=L_\pi\in\mathcal U$, which is Lagrangian. With the induction
convention of Proposition~\ref{prop:symmetry-reconstruction}, put
$\E=\mathcal U_L$. Writing
$E_\pi:\mathfrak F\to\widehat{\mathfrak P}$ for the inclusion expectation,
we have
\begin{equation}\label{eq:rec:symmetry-dimension}
 \mathcal U\simeq\mathcal Z(\E),\qquad
 \operatorname{Ind}(E_\pi)=d(L)=\operatorname{Dim}(\E).
\end{equation}
\end{prop}

\begin{proof}
Completeness and Proposition~\ref{prop:rec:finite-extension}
give the finite local extension and identify its Q-system with
$L_\pi$. Proposition~\ref{prop:rec:geometric-completion} identifies
the completion with $\Mat(\mathbb Z)$. The induced base is
rational because it is bounded-spread isomorphic to
$\mathfrak P$, and the inclusion is irreducible. The case of
the trivial fusion category in \eqref{eq:stabilized-chain-DHR}
gives $\DHR(\Mat(\mathbb Z))\simeq\Hilb$.
Proposition~\ref{prop:symmetry-reconstruction} therefore gives the
Lagrangian property and \eqref{eq:rec:symmetry-dimension}.
\end{proof}

\section{Lattice realization}
\label{sec:lattice-realization}

We fix a condensation representation $\pi$ of $\mathfrak P$ and
write $\mathfrak F=\mathfrak F_\pi$ for its local dual completion.
By Proposition~\ref{prop:rec:completion-symmetry},
$\widehat{\mathfrak P}\subseteq\mathfrak F$ is a symmetry inclusion
with symmetry category $\E=\mathcal U_{L_\pi}$. To recover the
symmetric observables on the lattice we will use the action of the
solitons on the half-line algebras $M_k$ of \eqref{eq:rec:cuts}.

\subsection{Normal soliton actions at the cuts}
\label{subsec:rec:cut-actions}

Soliton reconstruction for
$\widehat{\mathfrak P}\subseteq\mathfrak F$ realizes the two
induction categories as correspondences over $\mathfrak F$ with
opposite one-sided localization conditions
\cite[Definition~3.14, Theorem~3.15, and Remark~3.20]{EJ}.
We set $\mathcal K=\E^{\mpo}$, choosing the orientation whose
localized bases commute with $\mathfrak F$ sufficiently far to
the left. For $x\in\mathcal K$, its realized correspondence has
a finite projective basis $(c_i)$ in every sufficiently long
interval $J$, satisfying
\begin{equation}\label{eq:rec:soliton-localization}
 bc_i=c_i b\quad(b\in\widehat{\mathfrak P}(J^c)),
 \qquad ac_i=c_i a\quad(a\in\mathfrak F\text{ to the left of }J).
\end{equation}
Finite semisimplicity gives a common localization bound for
representatives of all simple objects. Tensor products,
duality maps, and morphisms are those of these actual
correspondences, not chosen equivalences of sector classes.

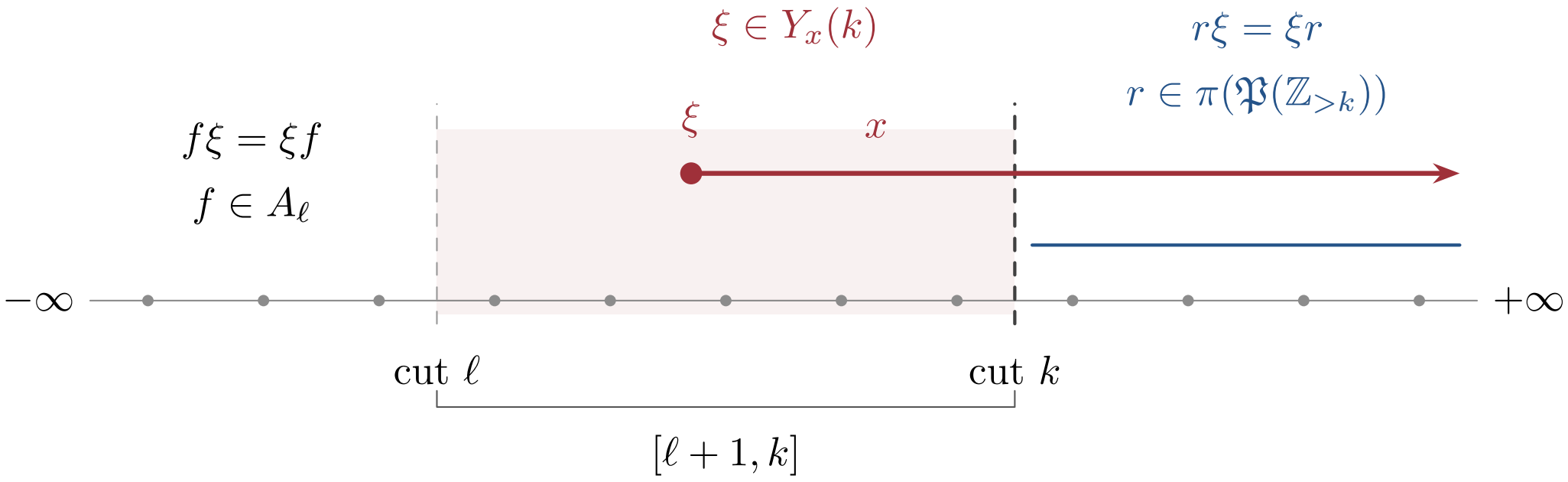
\begin{figure}[htbp]
\centering
\begin{tikzpicture}[font=\small,line cap=round,line join=round]
 \fill[netred!7] (3,-.12) rectangle (8,1.48);
 \draw[black!45,thin] (0,0)--(12,0);
 \foreach \j in {.5,1.5,...,11.5}
   \fill[black!45] (\j,0) circle (1.4pt);
 \node[left] at (0,0) {$-\infty$};
 \node[right] at (12,0) {$+\infty$};

 \draw[black!40,dashed] (3,-.2)--(3,1.7);
 \draw[black!75,dashed,thick] (8,-.2)--(8,1.7);
 \node[below=4pt] at (3,-.2) {cut $\ell$};
 \node[below=4pt] at (8,-.2) {cut $k$};

 \fill[netred] (5.2,1.1) circle (2.7pt);
 \draw[netred,very thick,-{Stealth[length=2.3mm]}]
   (5.2,1.1)--(11.85,1.1);
 \node[above=5pt,netred] at (5.2,1.1) {$\xi$};
 \node[above=5pt,netred] at (6.8,1.1) {$x$};
 \node[above,netred] at (6.1,2.05) {$\xi\in Y_x(k)$};

 \node[align=center] at (1.4,1.1)
   {$f\xi=\xi f$\\[4pt]$f\in A_\ell$};
 \node[align=center,netblue] at (10.1,2.05)
   {$r\xi=\xi r$\\[4pt]
    $r\in\pi(\mathfrak P(\mathbb Z_{>k}))$};
 \draw[netblue,thick] (8.15,.48)--(11.85,.48);

 \draw[black!65] (3,-.78)--(3,-.92)--(8,-.92)--(8,-.78);
 \node[below=3pt] at (5.5,-.92) {$[\ell+1,k]$};
\end{tikzpicture}
\caption{The dot represents a vector $\xi$ in the dense union
defining $Y_x(k)$, with a solitonic string labelled $x$ and
endpoint in $[\ell+1,k]$. All
$\mathfrak F$-observables to the left of cut $\ell$ commute with
the vector; to the right of cut $k$, commutation is required only
with the original $\mathfrak P$-observables. The string continues
through cut $k$ toward $+\infty$, where commutation with all of
$\mathfrak F$ is not imposed. As in Figure~\ref{fig:defect-soliton},
commutation compares the left and right module actions; the
orientation here is reversed.}
\label{fig:rec:half-line-soliton}
\end{figure}

We write $Y_x$ for the global soliton correspondence representing
$x\in\mathcal K$, and put
$$
 A_k=\mathfrak F(\mathbb Z_{\le k}),\qquad A_k''=M_k.
$$
We define its localized half-line module by
\begin{equation}\label{eq:rec:localized-half-line-module}
 Y_x(k)=\overline{\bigcup_{\ell<k}
 \left\{\xi\in Y_x:
 \begin{array}{ll}
 f\xi=\xi f& (f\in A_\ell),\\
 r\xi=\xi r& (r\in\pi(\mathfrak P(\mathbb Z_{>k})))
 \end{array}\right\}}^{\|\cdot\|}.
\end{equation}
Figure~\ref{fig:rec:half-line-soliton} illustrates the two
commutation conditions. With the orientation chosen here, the
solitonic string extends to right infinity and crosses the cut $k$.

For two vectors in the union in
\eqref{eq:rec:localized-half-line-module}, we can choose a common $\ell$.
Their inner product commutes with $A_\ell$ and
$\pi(\mathfrak P(\mathbb Z_{>k}))$, hence belongs to
$M_\ell'\cap M_k=\mathfrak F([\ell+1,k])$. Thus $Y_x(k)$ has
$A_k$-valued inner product. Multiplication by a local element
of $A_k$, on either side, preserves the defining conditions
after decreasing $\ell$; continuity makes $Y_x(k)$ an
$A_k$--$A_k$ correspondence.

The comparison \eqref{eq:rec:dual-comparison} puts every
localized global projective basis $(c_i)$ sufficiently far
before $k$ inside $Y_x(k)$. For such a basis, reconstruction
and the preceding inner-product calculation give
$$
 Y_x(k)=\sum_i c_i A_k.
$$
In particular this is a right-finite module defined without
choosing a basis. Global soliton morphisms restrict to these
modules, and the global tensorators restrict to unitaries
$$
 Y_x(k)\otimes_{A_k}Y_y(k)\cong Y_{x\otimes y}(k).
$$
Indeed the restricted map preserves inner products, and the
tensors of two localized global projective bases form a
global projective basis for the tensor-product soliton.
Also $Y_{\mathbf1}(k)=A_k$.

\begin{lem}[Normal extension to a cut]
\label{lem:rec:normal-cut}
The left $A_k$-action on
$$
 F_k(x)=Y_x(k)\otimes_{A_k}L^2(M_k)
$$
extends normally to $M_k$. With the standard-form right action,
these correspondences define a unitary tensor functor
$$
 F_k:\mathcal K\longrightarrow\Bim(M_k),
$$
compatible with the global soliton morphisms, tensor products,
and duality.
\end{lem}

\begin{proof}
We choose a global projective basis $(c_i)_{i=1}^d\subset Y_x(k)$
localized in an interval $J$ sufficiently far before $k$, and set
$$
 p_{ij}=\langle c_i,c_j\rangle_{\mathfrak F},\qquad
 \rho_x(a)_{ij}=\langle c_i,ac_j\rangle_{\mathfrak F}.
$$
This is an amplimorphism into
$pM_d(\mathfrak F)p$. The preceding module calculation gives
$p\in M_d(A_k)$ and $\rho_x(A_k)\subseteq pM_d(A_k)p$.

To prove normal extension, we can use the bounded-spread
isomorphism $\alpha:\mathfrak F\to\Mat(\mathbb Z)$ from
Proposition~\ref{prop:rec:completion-symmetry} to transport
both the amplimorphism and the representation. Far enough to the
left, \eqref{eq:rec:soliton-localization} gives
$$
 \rho_x(a)=p\operatorname{diag}(a).
$$
The Gram entries commute with both exterior
$\widehat{\mathfrak P}$-tails. Canonical localization
\eqref{eq:canonical-extension-localization}, and its bounded-spread
comparison with the completion net in
\eqref{eq:rec:canonical-comparison}, therefore put $p$ in one bounded
interval. For a bounded input interval, the same argument puts
the entries of $\rho_x(a)$ in a fixed enlargement of its union
with the basis interval. After transport to $\Mat(\mathbb Z)$,
each local restriction is therefore a unital $*$-homomorphism
from a type I factor with separable predual into a nonzero corner
of a local matrix algebra of the same kind. It is normal by
\cite[Theorem~2.3]{BJ}.

We write $\widetilde\pi=\pi_{\mathfrak F}\circ\alpha^{-1}$,
where $\pi_{\mathfrak F}$ is the given representation of the
completion, and
$\widetilde M_c=\widetilde\pi(\Mat(\mathbb Z_{\le c}))''$.
The spread bound, applied before taking closures, puts $M_k$
inside $\widetilde M_c$ for some $c$. We choose $l<c$ to the left
of the Gram interval and of the transported localization bound.
Local normality and the type I local block give the spatial
decomposition
$$
 \widetilde M_c=
 \widetilde\pi(\Mat(\mathbb Z_{\le l}))''\,
 \overline\otimes\,
 \widetilde\pi(\Mat([l+1,c])).
$$
Indeed the second algebra is a faithfully normally represented
type I factor, and its commutant contains the first; the local
tensor-product algebras generate the displayed half-line.
On the first factor $p\operatorname{diag}(\,\cdot\,)$ is a
normal extension, since $p$ commutes with that factor. On the
second factor the amplimorphism is normal by local normality.
These extensions commute: the commutation identities extend
from the locally dense left tail by normality. Because the
second factor is type I, their product is a normal
representation of the spatial tensor product. It agrees with
the original amplimorphism on the local union.

We restrict this extension to $M_k$. Its range lies in
$pM_d(M_k)p$ by ultraweak closure of the range already checked
on the half-line algebra. The basis identifies
$Y_x(k)$ with $pA_k^d$, so this is the required normal left
action on $F_k(x)$, uniquely determined by its restriction to
$A_k$. The restricted soliton morphisms, tensorators, and
duality maps extend to the Hilbert-space completions.
Interior tensor products become Connes fusion under these
completions; this follows directly from the bounded-vector
description of fusion \cite[Section~2.4]{HP}.
Their identities hold on the dense localized tensors and
therefore on the completions. This proves the tensor and
duality assertions.
\end{proof}

We extend the cut actions to $\Hilb(\mathcal K)$ by separable
direct sums. For actions $F_R,F_S$ on von Neumann algebras $R,S$,
an \emph{equivariant correspondence} is an $R$--$S$
correspondence $X$ with natural unitaries
$$
 e_{X,x}:X\boxt_S F_S(x)\longrightarrow F_R(x)\boxt_R X
$$
satisfying the unit condition and
$$
 e_{X,x\otimes y}
 =(1_{F_R(x)}\boxt e_{X,y})(e_{X,x}\boxt1_{F_S(y)}),
$$
with the canonical tensor identifications suppressed.
We write $\Bim_{\mathcal K}(R,S)$ for these correspondences and
the bounded bimodule maps intertwining their equivariant
structures. Connes fusion composes them in spatial order.
We abbreviate the equivariant endomorphism algebra to
$\End_{\mathcal K}(X)$ and write $\End(X)$ for all bounded
bimodule endomorphisms of the underlying correspondence.

\begin{prop}[Coherent cut correspondences]
\label{prop:rec:cut-correspondences}
For $a<b$, the standard inclusion correspondence
$$
 \Omega_{a,b}={}_{M_a}L^2(M_b)_{M_b}
$$
has an equivariant structure, natural in $x\in\mathcal K$,
\begin{equation}\label{eq:rec:cut-equivariance}
 e_{a,b}(x):
 \Omega_{a,b}\boxt_{M_b}F_b(x)
 \longrightarrow F_a(x)\boxt_{M_a}\Omega_{a,b}.
\end{equation}
The canonical fusion unitaries
$\Omega_{a,b}\boxt_{M_b}\Omega_{b,c}\cong\Omega_{a,c}$
are equivariant. Thus the inclusion correspondences form a
coherent system of equivariant correspondences between the cut
actions $F_k$.
\end{prop}

\begin{proof}
The defining tail conditions give $Y_x(a)\subseteq Y_x(b)$.
Multiplication defines an isometric $A_a$--$A_b$ correspondence map
\begin{equation}\label{eq:rec:cut-base-change}
 \mu_{a,b}^x:Y_x(a)\otimes_{A_a}A_b\longrightarrow Y_x(b),
 \qquad \xi\otimes f\longmapsto\xi f.
\end{equation}
To see that it is onto, we choose a localized global projective basis
$(c_i)\subset Y_x(a)$. For $\eta\in Y_x(b)$, reconstruction gives
$\eta=\sum_i c_i\langle c_i,\eta\rangle$, and each coefficient
belongs to $A_b$. Thus \eqref{eq:rec:cut-base-change} is a
unitary defined by multiplication, independently of this
auxiliary basis.

The unitors and associativity of Connes fusion
\cite[Section~2.4]{HP}, together with Lemma~\ref{lem:rec:normal-cut},
give unitary identifications of normal $M_a$--$M_b$ correspondences
$$
 \begin{aligned}
 \Omega_{a,b}\boxt_{M_b}F_b(x)
   &\cong {}_{M_a}\bigl(Y_x(b)\otimes_{A_b}L^2(M_b)\bigr)_{M_b},\\
 F_a(x)\boxt_{M_a}\Omega_{a,b}
   &\cong {}_{M_a}\bigl(Y_x(a)\otimes_{A_a}L^2(M_b)\bigr)_{M_b}.
 \end{aligned}
$$
The left actions extend the soliton action of $A_a$; the right
actions come from $L^2(M_b)$. Tensoring $\mu_{a,b}^x$ with
$L^2(M_b)$ gives a unitary from the second right-hand side to
the first. We define $e_{a,b}(x)$ to be its inverse under these
identifications. Equivalently, on the dense span obtained from
$\xi\in Y_x(a)$, $f\in A_b$, and $\eta\in L^2(M_b)$,
\begin{equation}\label{eq:rec:cut-half-braiding}
 e_{a,b}(x)\bigl((\xi f)\otimes_{A_b}\eta\bigr)
   =\xi\otimes_{A_a}f\eta.
\end{equation}
The two sides lie in differently balanced tensor products:
the map expresses a vector in $Y_x(b)$ using $Y_x(a)$ and
moves its $A_b$-coefficient onto $L^2(M_b)$.
It intertwines $A_a$ because multiplication does, and hence
$M_a$ by normality.
Figure~\ref{fig:rec:cut-equivariance} depicts this change of cut:
the solitonic string is unchanged, while its coefficient is
transferred between the two tensor factors.

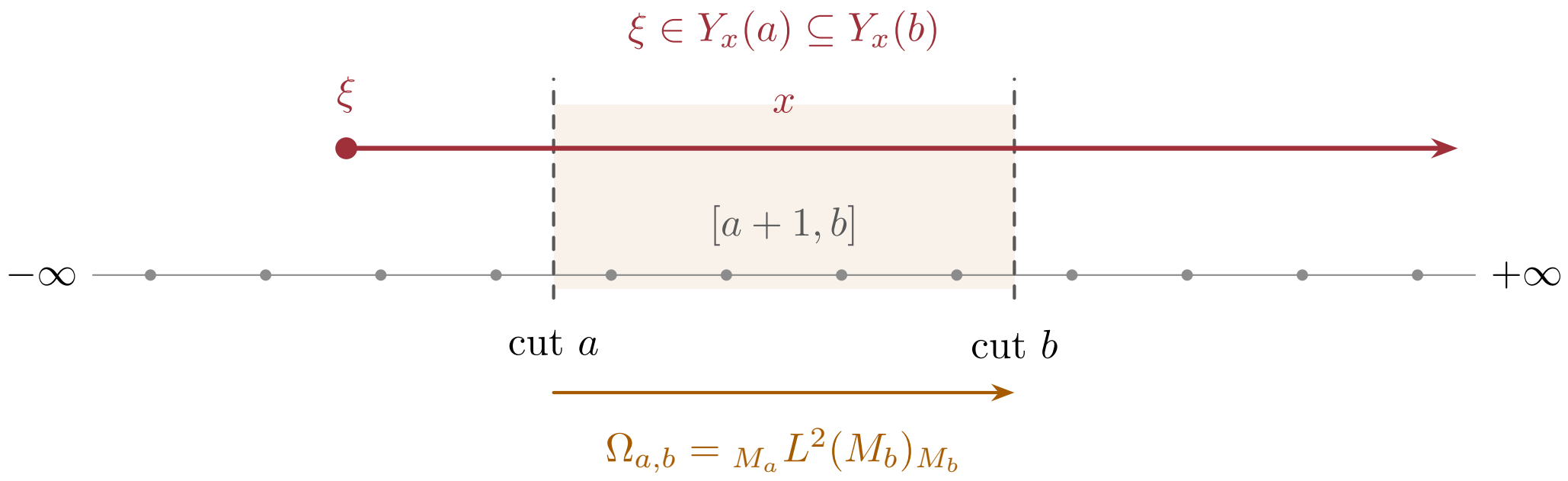
\begin{figure}[htbp]
\centering
\begin{tikzpicture}[font=\small,line cap=round,line join=round]
 \fill[netorange!8] (4,-.12) rectangle (8,1.48);
 \draw[black!45,thin] (0,0)--(12,0);
 \foreach \j in {.5,1.5,...,11.5}
   \fill[black!45] (\j,0) circle (1.4pt);
 \node[left] at (0,0) {$-\infty$};
 \node[right] at (12,0) {$+\infty$};

 \draw[black!65,dashed,thick] (4,-.2)--(4,1.7)
   (8,-.2)--(8,1.7);
 \node[below=4pt] at (4,-.2) {cut $a$};
 \node[below=4pt] at (8,-.2) {cut $b$};
 \node[black!65] at (6,.43) {$[a+1,b]$};

 \fill[netred] (2.2,1.1) circle (2.7pt);
 \draw[netred,very thick,-{Stealth[length=2.3mm]}]
   (2.2,1.1)--(11.85,1.1);
 \node[above=5pt,netred] at (2.2,1.1) {$\xi$};
 \node[above=5pt,netred] at (6,1.1) {$x$};
 \node[netred] at (6,2.12) {$\xi\in Y_x(a)\subseteq Y_x(b)$};

 \draw[netorange,thick,-{Stealth[length=2mm]}]
   (4,-1.02)--(8,-1.02);
 \node[below=5pt,netorange] at (6,-1.02)
   {$\Omega_{a,b}={}_{M_a}L^2(M_b)_{M_b}$};
\end{tikzpicture}
\[
 \underbrace{(\xi f)\otimes_{A_b}\eta}_
   {\Omega_{a,b}\boxt_{M_b}F_b(x)}
 \ \xmapsto{\quad e_{a,b}(x)\quad}\ 
 \underbrace{\xi\otimes_{A_a}(f\eta)}_
   {F_a(x)\boxt_{M_a}\Omega_{a,b}},
 \qquad f\in A_b,\quad\eta\in L^2(M_b).
\]
\caption{Equivariance of the cut correspondence. The dot represents
the soliton vector $\xi$, and the string is labelled $x$.
The vector localized before cut $a$ also belongs to $Y_x(b)$; its string
continues through both cuts. Enlarging the acting algebra gives
$Y_x(b)\cong Y_x(a)\otimes_{A_a}A_b$, and $\Omega_{a,b}$
implements the change of cut after Hilbert-space completion.
Under the identifications in the proof, $e_{a,b}(x)$ transfers
the coefficient $f$ from the soliton vector to the standard-form
factor. The two expressions therefore represent vectors in
differently balanced tensor products, rather than a spatial
displacement of the string.}
\label{fig:rec:cut-equivariance}
\end{figure}

Naturality follows from $T(\xi f)=T(\xi)f$ for every global
soliton morphism $T$. Tensor compatibility follows from the
restricted global tensorators: on the dense tensors
$\xi\otimes\zeta\otimes\eta$, with $\xi\in Y_x(a)$ and
$\zeta\in Y_y(a)$, both orders of comparison give
$(\xi\otimes_{\mathfrak F}\zeta)\otimes\eta$, followed by the
global soliton tensorator. These tensors are dense because
products of localized global projective bases generate the
tensor-product soliton. The unit condition is multiplication
$A_a\otimes_{A_a}A_b\cong A_b$.

For $a<b<c$, the two extension-of-scalars maps agree:
$$
 \mu_{a,c}^x(\xi\otimes fg)
   =\mu_{b,c}^x\bigl(\mu_{a,b}^x(\xi\otimes f)\otimes g\bigr)
   =\xi fg.
$$
After Hilbert-space completion this is compatibility with
$\Omega_{a,b}\boxt_{M_b}\Omega_{b,c}\cong\Omega_{a,c}$.
All coherence identities are inherited from multiplication and
the global soliton tensorators. Separable direct sums extend
the resulting constraints normally to $\Hilb(\mathcal K)$.
\end{proof}

For later use, if $q\in M_a'\cap M_b$, the construction gives
the intrinsic criterion
\begin{equation}\label{eq:rec:equivariance-localization}
 q\in\End_{\mathcal K}(\Omega_{a,b})
 \quad\Longleftrightarrow\quad
 q\xi=\xi q\quad
 \text{for all }x\in\mathcal K,\ \xi\in Y_x(a).
\end{equation}
Both products on the right are in the global correspondence
$Y_x$. Indeed, under \eqref{eq:rec:cut-half-braiding}, the
equivariance equation
$e_{a,b}(x)(q\boxt1)=(1\boxt q)e_{a,b}(x)$ compares
$(q\xi)\otimes\eta$ with
$\xi\otimes q\eta=(\xi q)\otimes\eta$ in
$Y_x(b)\otimes_{A_b}L^2(M_b)$. Here $q\in A_b$, so both
$q\xi$ and $\xi q$ belong to $Y_x(b)$. The representation of
$A_b$ on $L^2(M_b)$ is faithful; equality for every $\eta$
therefore implies $q\xi=\xi q$ in the module. Since $q$
commutes with $A_a$, it suffices to check this on any localized
global projective basis contained in $Y_x(a)$, for each simple $x$.

From this point we abbreviate the induced base
$\widehat{\mathfrak P}$ by $\mathfrak P$, and write $E$ for
$E_\pi$. The cut algebras and their actions remain the ones
just constructed. The original local structure is recovered
through Proposition~\ref{prop:rec:geometric-completion}.
When distinguishing the two local structures, we write
$\mathfrak P_{\mathrm{orig}}$ for the original net represented by $\pi$.

\subsection{Finite induction and the categorical average}\label{subsec:rec:induction}

To recover $\mathfrak P(I)$ inside $\mathfrak F(I)$, we need an
expectation onto the equivariant endomorphisms of the cut correspondence.
We construct it using the induction functor of Henriques--Penneys
\cite[Section~4.1]{HP}, allowing the two ends of a correspondence
to carry different von Neumann algebras. We write
$$
 \mathcal K=\E^{\mpo},\qquad
 \delta=\operatorname{Dim}(\mathcal K)=\operatorname{Ind}(E),
$$
and retain the induced interval algebras
$\mathfrak F([a+1,b])=M_a'\cap M_b$ and
$\mathfrak P(I)=\mathfrak P\cap\mathfrak F(I)$.

Let $R,S$ be von Neumann algebras with separable preduals and
normal unitary tensor actions $F_R,F_S$ of $\Hilb(\mathcal K)$.
For the diagonal action $x\mapsto F_R(x)\oplus F_S(x)$ on $R\oplus S$,
the $R$--$S$ correspondences form an off-diagonal corner of
$\Bim(R\oplus S)$. Induction preserves this corner, since it tensors
on the left by $F_R(x)$ and on the right by $F_S(\bar x)$.
The construction allows non-full actions \cite[Remark~4.3]{HP}.
For an equivariant $R$--$S$ correspondence $X$, we write its constraint as
$$
 e_{X,x}:X\boxt F_S(x)\longrightarrow F_R(x)\boxt X.
$$
We will apply this with $R=M_a$, $S=M_b$ and $X=\Omega_{a,b}$.
Correspondences are written in spatial order, and unit and tensor
identifications are suppressed.

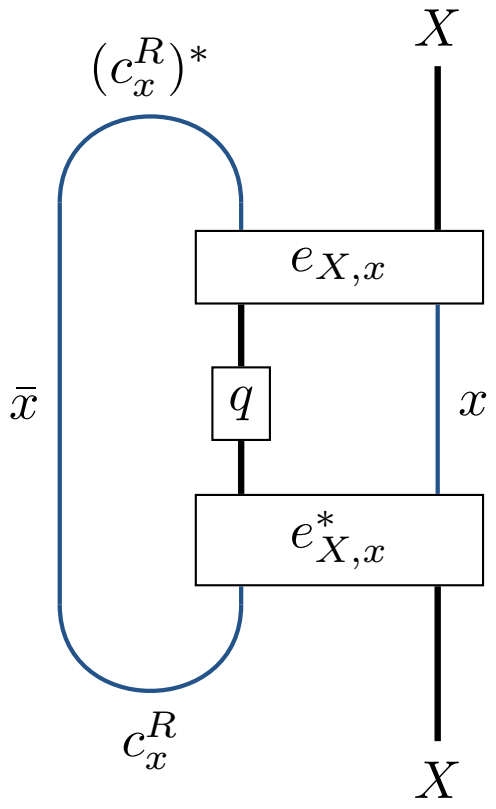
\begin{figure}[htbp]
\centering
\begin{tikzpicture}[x=1cm,y=0.95cm,
  charge/.style={draw=netblue,line width=0.8pt},
  module/.style={draw,line width=1.2pt},
  coupon/.style={draw,fill=white,minimum height=0.48cm,inner sep=3pt},
  every node/.style={font=\small}]
 \node[anchor=east] at (-1.05,2.3) {$\displaystyle\lambda_{x,X}(q)=\frac1{d_x}$};
 \node[coupon,minimum width=1.9cm] (elo) at (1.85,1.35) {$e_{X,x}^*$};
 \node[coupon] (qbox) at (1.2,2.3) {$q$};
 \node[coupon,minimum width=1.9cm] (ehi) at (1.85,3.25) {$e_{X,x}$};
 \draw[charge] (0,0.9) .. controls (0,0.1) and (1.2,0.1) .. (1.2,0.9);
 \draw[charge] (0,0.9)--(0,3.7);
 \draw[charge] (1.2,0.9)--(1.2,0 |- elo.south);
 \draw[module] (2.5,-0.05)--(2.5,0 |- elo.south);
 \draw[module] (1.2,0 |- elo.north)--(qbox.south);
 \draw[charge] (2.5,0 |- elo.north)--(2.5,0 |- ehi.south);
 \draw[module] (qbox.north)--(1.2,0 |- ehi.south);
 \draw[charge] (1.2,0 |- ehi.north)--(1.2,3.7);
 \draw[charge] (0,3.7) .. controls (0,4.5) and (1.2,4.5) .. (1.2,3.7);
 \draw[module] (2.5,0 |- ehi.north)--(2.5,4.65);
 \node[below] at (2.5,-0.05) {$X$};
 \node[above] at (2.5,4.65) {$X$};
 \node[left] at (0,2.3) {$\bar x$};
 \node[right] at (2.5,2.3) {$x$};
 \node[below] at (0.6,0.3) {$c_x^R$};
 \node[above] at (0.6,4.3) {$(c_x^R)^*$};
\end{tikzpicture}
\caption{The normalized closed strand defining
\eqref{eq:rec:strand}, an endomorphism of $X$ in $\Bim(R,S)$.
The lower half, divided by $\sqrt{d_x}$,
is an isometry $X\to F_R(\bar x)\boxt X\boxt F_S(x)$;
the upper half is its adjoint. Thus the picture is a
Stinespring compression, with $q$ acting on the middle strand.}
\label{fig:rec:strand-average}
\end{figure}

For $x\in\Irr(\mathcal K)$, we choose standard duality maps
$\operatorname{coev}_x:\mathbf1\to\bar x\otimes x$ and
$\overline{\operatorname{coev}}_x:\mathbf1\to x\otimes\bar x$
in $\mathcal K$. Their images under $F_R$ are
$$
 \begin{aligned}
 c_x^R:=F_R(\operatorname{coev}_x)&:
 L^2(R)\longrightarrow F_R(\bar x)\boxt_R F_R(x),\\
 \bar c_x^R:=F_R(\overline{\operatorname{coev}}_x)&:
 L^2(R)\longrightarrow F_R(x)\boxt_R F_R(\bar x),
 \end{aligned}
$$
with $(c_x^R)^*c_x^R=(\bar c_x^R)^*\bar c_x^R=d_x1_{L^2(R)}$,
where $d_x$ is the dimension in $\mathcal K$; we use the same notation
for the other actions. For $q\in\End(X)$, we define
\begin{equation}\label{eq:rec:strand}
 \lambda_{x,X}(q)=\frac1{d_x}
 ((c_x^R)^*\boxt1_X)
 (1_{F_R(\bar x)}\boxt e_{X,x}(q\boxt1)e_{X,x}^*)
 (c_x^R\boxt1_X).
\end{equation}
This is a normal unital completely positive map on $\End(X)$.
All diagrams in this subsection are drawn in the 2-category of
von Neumann algebras, normal correspondences and bounded bimodule
intertwiners. We read composition from bottom to top and fusion
from left to right \cite[Section~2.5]{HP}. Black strands denote
the underlying correspondences; a blue strand labelled $x$ on the
$R$ side means $F_R(x)$, and on the $S$ side it means $F_S(x)$.
Boxes labelled $e_{X,x}$ are equivariance maps, not crossings
from a braiding on $\mathcal K$.
Figure~\ref{fig:rec:strand-average} depicts \eqref{eq:rec:strand}
as an element of $\End_{\Bim(R,S)}(X)$.

Let $U$ be the forgetful functor from equivariant $R$--$S$
correspondences to $\Bim(R,S)$. The \emph{induction functor}
$\Delta$ equips the following direct sum with an equivariant
structure for $Z\in\Bim(R,S)$:
\begin{equation}\label{eq:rec:induction-functor}
 \begin{aligned}
 \Delta(Z)&=\bigoplus_{x\in\Irr(\mathcal K)}
 F_R(x)\boxt_R Z\boxt_S F_S(\bar x),\\
 \Delta(q)&=\bigoplus_x1_{F_R(x)}\boxt q\boxt1_{F_S(\bar x)}.
 \end{aligned}
\end{equation}
Here $q:Z\to Z'$ is any bounded bimodule intertwiner; we use
$\Delta(Z)$ also for its underlying correspondence.

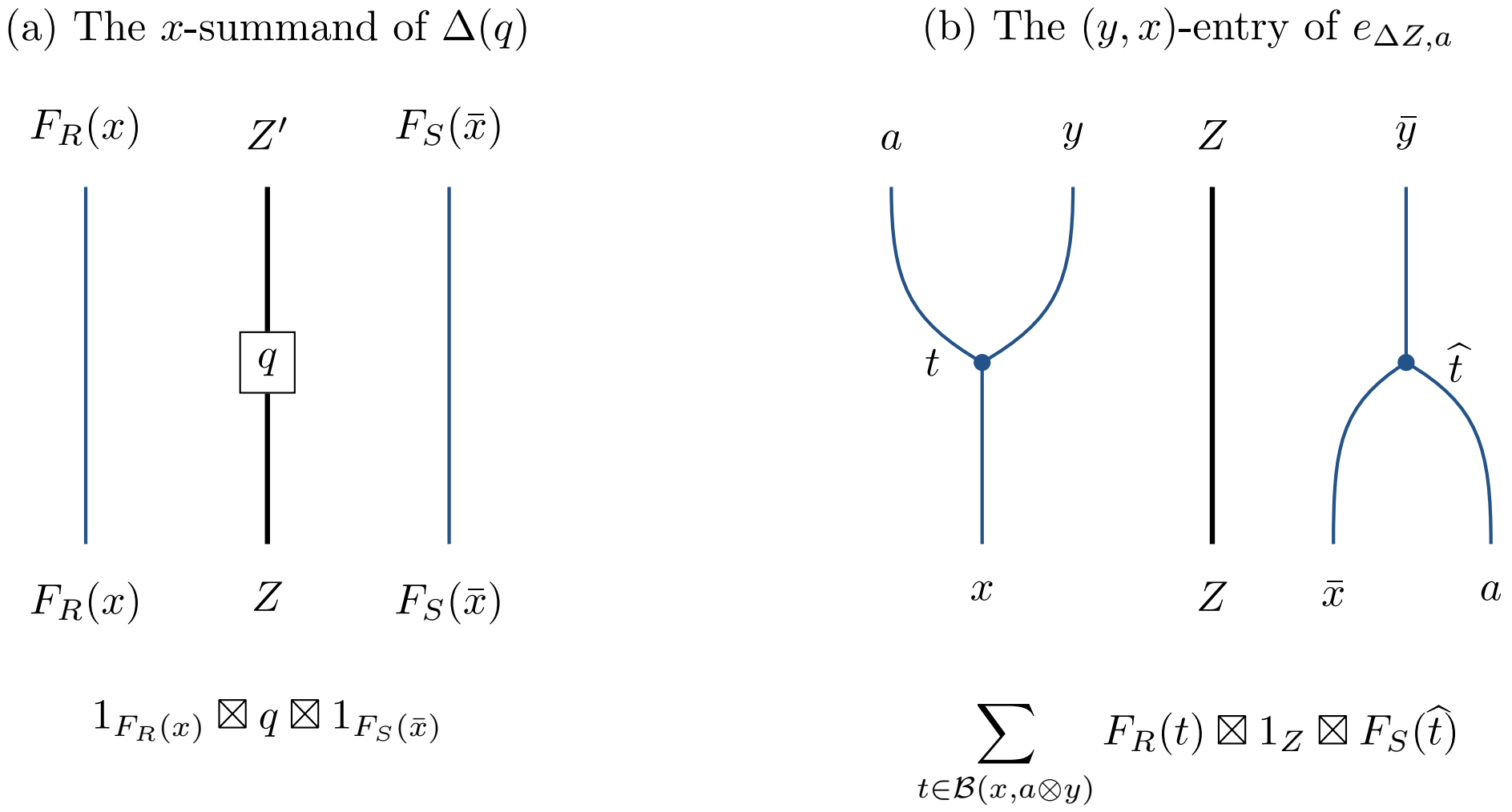
\begin{figure}[htbp]
\centering
\begin{tikzpicture}[x=1cm,y=1cm,
  charge/.style={draw=netblue,line width=0.8pt},
  module/.style={draw,line width=1.2pt},
  coupon/.style={draw,fill=white,minimum height=0.48cm,inner sep=4pt},
  every node/.style={font=\small}]
 \node at (1.5,4.65) {(a) The $x$-summand of $\Delta(q)$};
 \node[coupon] (qind) at (1.5,1.9) {$q$};
 \draw[charge] (0,0.4)--(0,3.35);
 \draw[module] (1.5,0.4)--(qind.south);
 \draw[module] (qind.north)--(1.5,3.35);
 \draw[charge] (3,0.4)--(3,3.35);
 \node[below=5pt] at (0,0.4) {$F_R(x)$};
 \node[below=5pt] at (1.5,0.4) {$Z$};
 \node[below=5pt] at (3,0.4) {$F_S(\bar x)$};
 \node[above=5pt] at (0,3.35) {$F_R(x)$};
 \node[above=5pt] at (1.5,3.35) {$Z'$};
 \node[above=5pt] at (3,3.35) {$F_S(\bar x)$};
 \node[anchor=north] at (1.5,-0.75)
  {$\displaystyle1_{F_R(x)}\boxt q\boxt1_{F_S(\bar x)}$};
 \begin{scope}[xshift=7.4cm]
  \node at (1.7,4.65) {(b) The $(y,x)$-entry of $e_{\Delta Z,a}$};
  \draw[charge] (0,0.4)--(0,1.9);
  \draw[charge] (0,1.9) .. controls (-0.6,2.25) and (-0.75,2.55) .. (-0.75,3.35);
  \draw[charge] (0,1.9) .. controls (0.6,2.25) and (0.75,2.55) .. (0.75,3.35);
  \draw[module] (1.9,0.4)--(1.9,3.35);
  \draw[charge] (2.9,0.4) .. controls (2.9,1.2) and (2.95,1.55) .. (3.5,1.9);
  \draw[charge] (4.2,0.4) .. controls (4.2,1.2) and (4.1,1.55) .. (3.5,1.9);
  \draw[charge] (3.5,1.9)--(3.5,3.35);
  \fill[netblue] (0,1.9) circle (2pt);
  \fill[netblue] (3.5,1.9) circle (2pt);
  \node[left=6pt] at (0,1.9) {$t$};
  \node[right=6pt] at (3.5,1.9) {$\widehat t$};
  \node[below=5pt] at (0,0.4) {$x$};
  \node[below=5pt] at (1.9,0.4) {$Z$};
  \node[below=5pt] at (2.9,0.4) {$\bar x$};
  \node[below=5pt] at (4.2,0.4) {$a$};
  \node[above=5pt] at (-0.75,3.35) {$a$};
  \node[above=5pt] at (0.75,3.35) {$y$};
  \node[above=5pt] at (1.9,3.35) {$Z$};
  \node[above=5pt] at (3.5,3.35) {$\bar y$};
  \node[anchor=north] at (1.7,-0.75)
   {$\displaystyle\sum_{t\in\mathcal B(x,a\otimes y)}
          F_R(t)\boxt1_Z\boxt F_S(\widehat t)$};
 \end{scope}
\end{tikzpicture}
\caption{The induction functor and its equivariant structure.
In (a), $q:Z\to Z'$ acts on the middle strand of every summand.
In (b), the paired vertices are summed over $t$: the left vertex
splits $x$ into $a\otimes y$, while its normalized mate on the
right merges $\bar x\otimes a$ into $\bar y$.
The normalization of $\widehat t$ is given in
\eqref{eq:rec:induction-mate}.}
\label{fig:rec:induction-maps}
\end{figure}

We describe the equivariant structure
$e_{\Delta Z,a}:\Delta(Z)\boxt F_S(a)\to
F_R(a)\boxt\Delta(Z)$ explicitly. For simple $a,x,y$, let
$\mathcal B(x,a\otimes y)$ be a basis of
$\Hom_{\mathcal K}(x,a\otimes y)$ consisting of orthogonal
isometries, so $t^*s=\delta_{t,s}1_x$. The normalized
Frobenius mate of $t\in\mathcal B(x,a\otimes y)$ is
\begin{equation}\label{eq:rec:induction-mate}
 \begin{aligned}
 \widehat t&:\bar x\otimes a\longrightarrow\bar y,\\
 \widehat t&=\sqrt{\frac{d_y}{d_x}}\,
 (\operatorname{coev}_x^*\otimes1_{\bar y})
 (1_{\bar x}\otimes t^*\otimes1_{\bar y})
 (1_{\bar x\otimes a}\otimes
       \overline{\operatorname{coev}}_y).
 \end{aligned}
\end{equation}
Thus $\widehat t$ is obtained by bending the $x$- and $y$-legs
of $t^*$ using the chosen duality maps. For fixed $x,a$, the
maps $\widehat t^*$, as $y,t$ vary, are orthogonal isometries
decomposing $\bar x\otimes a$. The component of the equivariant
structure from the $x$-summand to the $y$-summand is
\begin{equation}\label{eq:rec:induction-equivariance}
 (e_{\Delta Z,a})_{y,x}
 =\sum_{t\in\mathcal B(x,a\otimes y)}
        F_R(t)\boxt1_Z\boxt F_S(\widehat t).
\end{equation}
The sum is independent of the chosen bases. This is the
Henriques--Penneys half-braiding
\cite[Propositions~4.1--4.2]{HP}, written using isometric bases;
it extends to $a\in\Hilb(\mathcal K)$ by direct sums and normality.
Figure~\ref{fig:rec:induction-maps} depicts
\eqref{eq:rec:induction-functor} and \eqref{eq:rec:induction-equivariance},
using the graphical conventions following \eqref{eq:rec:strand}.

\FloatBarrier
\begin{lem}[Finite categorical induction]\label{lem:rec:induction}\label{lem:rec:tensor-identities}
The induction functor $\Delta$ is a two-sided adjoint of $U$.
The following properties hold.
\begin{enumerate}[label=\textup{(\roman*)}]
\item Let $Z\in\Bim(R,S)$, and let $\eta_Z:Z\to U\Delta(Z)$
be the unit-summand inclusion. The compression
$$
 \begin{aligned}
 \Psi_Z&:\End_{\mathcal K}(\Delta Z)
       \longrightarrow\End_{\Bim(R,S)}(Z),\\
 \Psi_Z(T)&:=\eta_Z^*U(T)\eta_Z,
 \end{aligned}
$$
is normal and faithful on positive elements.
\item Each equivariant $X$ has a natural equivariant isometry
$v_X:X\to\Delta U(X)$ whose component in the $x$-summand is
\begin{equation}\label{eq:rec:induction-isometry}
 (v_X)_x=\sqrt{d_x/\delta}\,
 (e_{X,x}\boxt1_{F_S(\bar x)})(1_X\boxt\bar c_x^S).
\end{equation}
It satisfies
\begin{equation}\label{eq:rec:induction-average}
 \eta_{UX}^*U(v_X)=\delta^{-1/2}1_{U(X)},\qquad
 v_X^*\Delta(q)v_X
 =\frac1\delta\sum_xd_x^2\lambda_{x,X}(q).
\end{equation}
The second expression is a normal conditional expectation
$\End(X)\to\End_{\mathcal K}(X)$, and $v_X^*\Delta(q)v_X\ge \delta^{-1} q$ for any $q\ge0$.
\item Let $T$ be another von Neumann algebra with separable predual
and a normal unitary tensor action $F_T$ of $\Hilb(\mathcal K)$.
For equivariant correspondences $X:R\to S$ and $Y:S\to T$,
and $q\in\End(X)$, $r\in\End(Y)$,
$$
 \begin{aligned}
 \lambda_{x,X\boxt Y}(q\boxt1_Y)
   &=\lambda_{x,X}(q)\boxt1_Y,\\
 \lambda_{x,X\boxt Y}(1_X\boxt r)
   &=1_X\boxt\lambda_{x,Y}(r).
 \end{aligned}
$$
\item For $Z\in\Bim(R,S)$ and an equivariant
$S$--$T$ correspondence $Y$, there is a natural equivariant
unitary of $R$--$T$ correspondences
$$
 \Delta_{R,S}(Z)\boxt_S Y
 \cong\Delta_{R,T}\bigl(Z\boxt_S U(Y)\bigr).
$$
The subscripts on $\Delta$ specify the coefficient algebras;
$U(Y)$ denotes the underlying correspondence.
\end{enumerate}
\end{lem}

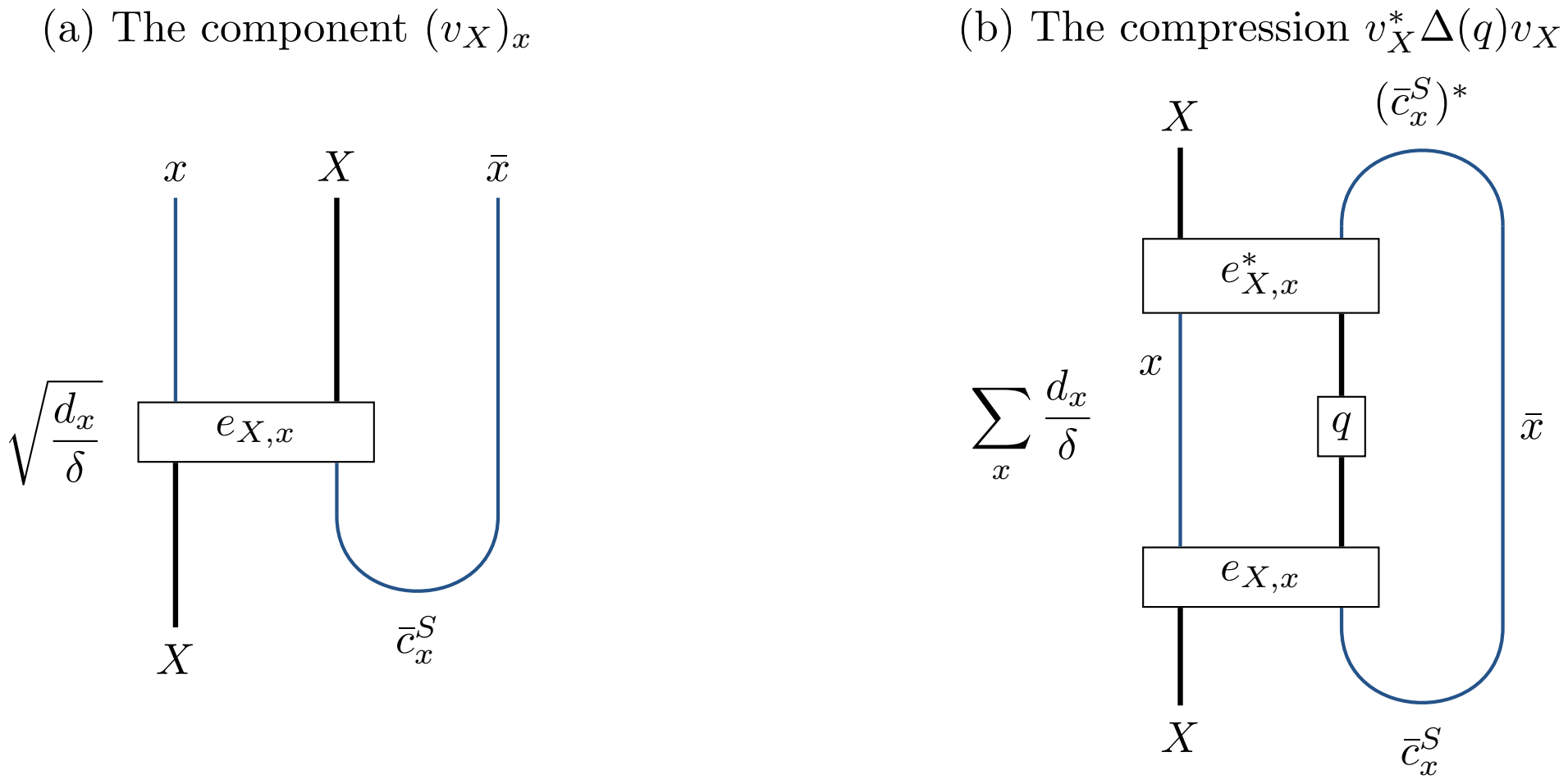
\begin{figure}[htbp]
\centering
\begin{tikzpicture}[x=1cm,y=0.9cm,
  charge/.style={draw=netblue,line width=0.8pt},
  module/.style={draw,line width=1.2pt},
  coupon/.style={draw,fill=white,minimum height=0.48cm,inner sep=3pt},
  every node/.style={font=\small}]
 \node at (0.9,6.15) {(a) The component $(v_X)_x$};
 \node[anchor=east] at (-0.45,2.55) {$\displaystyle\sqrt{\frac{d_x}{\delta}}$};
 \node[coupon,minimum width=1.9cm] (vconstraint) at (0.65,2.55) {$e_{X,x}$};
 \draw[module] (0,0.8)--(0,0 |- vconstraint.south);
 \draw[charge] (1.3,1.8) .. controls (1.3,0.9) and (2.6,0.9) .. (2.6,1.8);
 \draw[charge] (1.3,1.8)--(1.3,0 |- vconstraint.south);
 \draw[charge] (0,0 |- vconstraint.north)--(0,4.65);
 \draw[module] (1.3,0 |- vconstraint.north)--(1.3,4.65);
 \draw[charge] (2.6,1.8)--(2.6,4.65);
 \node[below] at (0,0.8) {$X$};
 \node[above] at (0,4.65) {$x$};
 \node[above] at (1.3,4.65) {$X$};
 \node[above] at (2.6,4.65) {$\bar x$};
 \node[below] at (1.95,1.05) {$\bar c_x^S$};
 \begin{scope}[xshift=8.1cm]
  \node at (0.65,6.15) {(b) The compression $v_X^*\Delta(q)v_X$};
  \node[anchor=east] at (-0.55,2.6)
   {$\displaystyle\sum_x\frac{d_x}{\delta}$};
  \node[coupon,minimum width=1.9cm] (vlo) at (0.65,1.25) {$e_{X,x}$};
  \node[coupon] (qavg) at (1.3,2.6) {$q$};
  \node[coupon,minimum width=1.9cm] (vhi) at (0.65,3.95) {$e_{X,x}^*$};
  \draw[module] (0,0.1)--(0,0 |- vlo.south);
  \draw[charge] (1.3,0.8) .. controls (1.3,-0.1) and (2.6,-0.1) .. (2.6,0.8);
  \draw[charge] (1.3,0.8)--(1.3,0 |- vlo.south);
  \draw[charge] (0,0 |- vlo.north)--(0,0 |- vhi.south);
  \draw[module] (1.3,0 |- vlo.north)--(qavg.south);
  \draw[module] (qavg.north)--(1.3,0 |- vhi.south);
  \draw[charge] (2.6,0.8)--(2.6,4.4);
  \draw[charge] (1.3,0 |- vhi.north)--(1.3,4.4);
  \draw[charge] (1.3,4.4) .. controls (1.3,5.3) and (2.6,5.3) .. (2.6,4.4);
  \draw[module] (0,0 |- vhi.north)--(0,5.1);
  \node[below] at (0,0.1) {$X$};
  \node[above] at (0,5.1) {$X$};
  \node[left] at (0,3.15) {$x$};
  \node[right] at (2.6,2.6) {$\bar x$};
  \node[below] at (1.95,0.05) {$\bar c_x^S$};
  \node[above] at (1.95,5.15) {$(\bar c_x^S)^*$};
 \end{scope}
\end{tikzpicture}
\caption{The equivariant isometry and the categorical average.
In (a), the cup creates $F_S(x)\boxt_S F_S(\bar x)$, and
$e_{X,x}$ moves the $x$-strand to the $R$ side of $X$.
In (b), composing with $\Delta(q)$ and the adjoint closes the
strands; the two square-root coefficients give $d_x/\delta$.
The proof of Lemma~\ref{lem:rec:induction} relates this compression
to the normalized closed strand of Figure~\ref{fig:rec:strand-average}.}
\label{fig:rec:induction-compression}
\end{figure}

Figure~\ref{fig:rec:induction-compression} depicts
\eqref{eq:rec:induction-isometry} and \eqref{eq:rec:induction-average},
with the conventions of Figure~\ref{fig:rec:strand-average}.

\begin{proof}
The construction and coherence are the graphical calculations of
\cite[Propositions~4.1--4.2]{HP}, with $F_R$ on the left and
$F_S$ on the right. Closing strands gives the adjunction by
restriction to the unit summand. In particular, an equivariant
map out of $\Delta Z$ is determined by this restriction. Thus
$\Psi_Z(T)=0$ for $T\geq0$ implies $U(T^{1/2})\eta_Z=0$ and hence
$T=0$, proving \textup{(i)}.

The normalized map from \cite[proof of Lemma~5.11]{HP} is
\eqref{eq:rec:induction-isometry}.
The same closed-strand calculation gives
\eqref{eq:rec:induction-average}, after relabeling $x$ by $\bar x$
to match the strand orientation in \eqref{eq:rec:strand}. Equivariance makes the compression
a conditional expectation, and its unit-summand contribution is
$\delta^{-1}q$, proving \textup{(ii)}.
The identities in \textup{(iii)} follow by moving the cup
through the module constraint using naturality and coherence.
For \textup{(iv)}, we take the direct sum of the unitaries
$$
 \begin{aligned}
 &F_R(x)\boxt_R Z\boxt_S F_S(\bar x)\boxt_S Y\\
 &\qquad\xrightarrow{\;1\boxt e_{Y,\bar x}^*\;}
 F_R(x)\boxt_R Z\boxt_S Y\boxt_T F_T(\bar x).
 \end{aligned}
$$
Naturality and tensor compatibility of $e_Y$ make this direct
sum equivariant and natural in $Z$ and $Y$.
The induced functors are normal on morphism spaces, since tensoring
is normal and the sums over simple objects are finite.
\end{proof}

\FloatBarrier
\subsection{Recovery of the inclusion expectation}

\begin{thm}[The cut average]\label{thm:rec:cut-average}
Let $E:\mathfrak F\to\mathfrak P$ be the expectation of the
symmetry inclusion from Proposition~\ref{prop:rec:completion-symmetry}.
For the cut correspondences of
Proposition~\ref{prop:rec:cut-correspondences}, we have
\begin{equation}\label{eq:rec:physical-average}
 E(q)=\frac1\delta\sum_{x\in\Irr(\mathcal K)}
                d_x^2\lambda_{x,\Omega_{a,b}}(q),
 \qquad q\in M_a'\cap M_b.
\end{equation}
Consequently
\begin{equation}\label{eq:rec:fixed-algebra}
 \End_{\mathcal K}(\Omega_{a,b})=\mathfrak P([a+1,b]),
\end{equation}
normally and compatibly with inclusions of local algebras.
In particular $E$ preserves the induced interval algebras.
\end{thm}

\begin{proof}
We set $I=[a+1,b]$, abbreviate $\Omega_I=\Omega_{a,b}$,
and write $\mathcal P_I$ for the average on the right-hand side of 
\eqref{eq:rec:physical-average}. An endomorphism of
$\Omega_{a,b}={}_{M_a}L^2(M_b)_{M_b}$ commutes with the standard
right action of $M_b$, so it is left multiplication by an element of
$M_b$. It also commutes with $M_a$. Thus
$\End(\Omega_{a,b})=M_a'\cap M_b=\mathfrak F(I)$.
Lemma~\ref{lem:rec:induction} makes $\mathcal P_I$ the faithful
normal expectation onto $\End_{\mathcal K}(\Omega_{a,b})$.
Under the fusion identifications of
Proposition~\ref{prop:rec:cut-correspondences}, enlarging $I$ tensors
an endomorphism with identities on the added intervals.
Lemma~\ref{lem:rec:induction}\textup{(iii)} shows that each strand map
commutes with tensoring on either side. Thus for $I\subseteq J$ we have
$\mathcal P_J(q)=\mathcal P_I(q)$ for every $q\in\mathfrak F(I)$,
under the inclusion into $\mathfrak F(J)$. The averages therefore extend
contractively to a spread-zero expectation
$$
 \mathcal P:\mathfrak F\longrightarrow\mathfrak D,
 \qquad
 \mathfrak D=\overline{\bigcup_I
           \End_{\mathcal K}(\Omega_I)}^{\|\cdot\|},
 \qquad \mathcal P\geq\delta^{-1}\operatorname{id}.
$$
In particular, $\mathfrak D\cap\mathfrak F(I)=\End_{\mathcal K}(\Omega_I)$.
Indeed, any $d$ in the intersection satisfies $\mathcal P_I(d)=\mathcal P(d)=d$,
and the local range lies in both algebras.
This is why we use the induced local structure on the base,
$\mathfrak P(I)=\mathfrak P\cap\mathfrak F(I)$: once we prove
$\mathfrak D=\mathfrak P$, intersecting with $\mathfrak F(I)$
will give $\End_{\mathcal K}(\Omega_I)=\mathfrak P(I)$ for
each interval. Proposition~\ref{prop:rec:geometric-completion}\textup{(ii)}
ensures that this induced net is bounded-spread isomorphic to
the original net.

We first prove $\mathfrak P\subseteq\mathfrak D$.
For a represented local observable
$p\in\pi(\mathfrak P_{\mathrm{orig}}([a+1,b]))$ of the original net,
isotony and locality give $p\in M_a'\cap M_b$.
Since $p\in\pi(\mathfrak P_{\mathrm{orig}}(\mathbb Z_{>a}))$, the defining
commutation condition in \eqref{eq:rec:localized-half-line-module} gives
$p\xi=\xi p$ for every $\xi\in Y_x(a)$.
Criterion~\eqref{eq:rec:equivariance-localization} therefore
makes $p$ an equivariant cut endomorphism, so $\mathcal P(p)=p$.
Density gives $\mathfrak P\subseteq\mathfrak D$.
Uniqueness of the expectation for the irreducible finite-index
inclusion \cite[Section~3, following Definition~3.4]{EJ} gives
$E\mathcal P=E$.

We next verify finite locality for both intermediate inclusions.
Let $(q_i)\subset\mathfrak F(I)$ be a projective basis for
$\mathfrak F_E$.  For $d\in\mathfrak D$,
$$
 d=\sum_i\mathcal P(q_i)E(q_i^*d)
   =\sum_i\mathcal P(q_i)E(\mathcal P(q_i)^*d),
$$
so $(\mathcal P(q_i))$ is a projective basis for $E|_{\mathfrak D}$.
Since the $q_i$ are a basis, we have 
$$
 \sum_i f q_i\otimes_{\mathfrak P}q_i^*
  =\sum_iq_i\otimes_{\mathfrak P}q_i^*f
  \qquad(f\in\mathfrak F).
$$

On the Hilbert $\mathfrak D$-module $\mathfrak F_{\mathcal P}$,
we set $S(f)=\sum_iq_i\mathcal P(q_i^*f)$.
Applying $z\otimes w\mapsto z\mathcal P(w)$ to the last identity
gives $S(f)=fS(1)$. Since $\mathcal P$ is $\mathfrak D$-bimodular,
$S$ is right $\mathfrak D$-linear. Thus, for every $d\in\mathfrak D$,
$$
 dS(1)=S(d)=S(1)d,
$$
so
$$
 S(1)\in\mathfrak D'\cap\mathfrak F
       \subseteq\mathfrak P'\cap\mathfrak F=\mathbb C1.
$$
The last equality uses irreducibility of
$\mathfrak P\subseteq\mathfrak F$. Hence $S(1)=t1$ for some
scalar $t$, and $S(f)=fS(1)=tf$ for every $f\in\mathfrak F$.
In other words, $S=t\operatorname{id}$ on $\mathfrak F_{\mathcal P}$.
We write $\theta_{u,v}$ for the rank-one operator on
$\mathfrak F_{\mathcal P}$ defined by
$\theta_{u,v}(f)=u\mathcal P(v^*f)$.
Since $S=\sum_i\theta_{q_i,q_i}$ is positive and nonzero,
the scalar $t$ is strictly positive. Therefore
$(t^{-1/2}q_i)$ is a projective basis for $\mathcal P$.
Recall that an expectation with projective basis $(u_i)$ has
Watatani index $\sum_i u_i u_i^*$; we identify scalar index
elements with their scalar values. For $E|_{\mathfrak D}$,
the basis $(\mathcal P(q_i))$ gives
$$
 \sum_i\mathcal P(q_i)\mathcal P(q_i)^*
 =\mathcal P\!\left(\sum_iq_i\mathcal P(q_i^*)\right)
 =\mathcal P(S(1))=t1.
$$
Here the first equality uses $\mathfrak D$-bimodularity of
$\mathcal P$. For $\mathcal P$, the rescaled basis gives
$$
 \sum_i(t^{-1/2}q_i)(t^{-1/2}q_i)^*
 =t^{-1}\sum_iq_iq_i^*
 =\frac{\delta}{t}1,
$$
since $(q_i)$ is a projective basis for $E$, whose index is
$\delta$. Thus
$$
 \operatorname{Ind}(E|_{\mathfrak D})=t,
 \qquad \operatorname{Ind}(\mathcal P)=\delta/t.
$$
The lower bound on $\mathcal P$ makes its module norm equivalent
to the $C^*$-norm, so this module is complete.  All bases remain
localized, since $\mathcal P$ has spread zero.  Both expectations
are locally normal, and $E|_{\mathfrak D}$ has bounded spread.
If $d\in\mathfrak D\cap\mathfrak D(I^c)'$, relative duality for
$\mathfrak P\subseteq\mathfrak F$ puts it in one fixed enlargement
of $\mathfrak F(I)$, hence in the same enlargement of
$\mathfrak D(I)$.  This proves weak algebraic Haag duality for
$\mathfrak D$.  The same argument proves relative duality for
$\mathfrak D\subseteq\mathfrak F$; both inclusions are irreducible.

The intermediate inclusion retains every original soliton.
A $\mathfrak D$-localized basis is automatically
$\mathfrak P$-localized.  Conversely, we fix an original simple
soliton $Y_x$ and a global projective basis
$(c_j)\subset Y_x(a)$, localized in the prescribed fixed
interval before $a$. For $d\in\mathfrak D([a+1,b])$, equivariance
and \eqref{eq:rec:equivariance-localization} give directly
$$
 dc_j=c_jd.
$$
Thus this basis centralizes $\mathfrak D$ to the right of $a$.
It already centralizes $\mathfrak F$, hence $\mathfrak D$, to
the left of its localization interval.  In any sufficiently long
target interval we choose $a$ at its right endpoint and the basis
inside it.  This proves the required two-sided
$\mathfrak D$-localization while retaining the one-sided
$\mathfrak F$-localization. These are the defining solitonic
conditions in \eqref{eq:solitonic-symmetry-localization}, with
the orientation specified in \eqref{eq:rec:soliton-localization}
and base algebra $\mathfrak D$. The realized dualizable soliton
categories for the two inclusions therefore coincide, including
all global $\mathfrak F$--$\mathfrak F$ intertwiners.

It remains to determine $t$. The localized bases and locality
just established identify the intermediate inclusion with a
connected commutative Q-system \cite[Theorem~3.12]{EJ}:
$H={}_{\mathfrak P}\mathfrak D_{E|_{\mathfrak D}}{}_{\mathfrak P}$
is a connected commutative Q-system in $\mathcal U$, of dimension
$t$.  One can also see its membership in $\mathcal U$ from the
adjointable projection $\mathcal P$ on $\mathfrak F_E$, since
$E(\mathcal P(f)^*g)=E(f^*\mathcal P(g))$ for $f,g\in\mathfrak F$.
Both intermediate inclusions contain the local copies of
$B(\ell^2(\mathbb N))$ from $\mathfrak P$, so the normality argument
in Proposition~\ref{prop:symmetry-reconstruction} applies to both.
For $\mathfrak P\subseteq\mathfrak D$, \eqref{eq:local-modules-DHR} gives
$\DHR(\mathfrak D)\simeq\Hilb(\mathcal U_H^0)$.
Its dualizable subcategory is therefore
$\mathcal V\simeq\mathcal U_H^0$. The dimension formula
\cite[Corollary~3.32]{DMNO} gives
$$
 \operatorname{Dim}(\mathcal V)
   =\frac{\operatorname{Dim}(\mathcal U)}{t^2}
   =\frac{\delta^2}{t^2}.
$$
The inclusion Q-system for $\mathfrak D\subseteq\mathfrak F$
has dimension $\delta/t$.  Soliton reconstruction
\cite[Theorem~3.15]{EJ} and the module-dimension formula
\cite[Lemma~3.11]{DMNO} therefore give its soliton category dimension
$(\delta^2/t^2)/(\delta/t)=\delta/t$.
That category is the original $\mathcal K$, of dimension $\delta$,
so $t=1$.  A connected unitary Q-system of dimension one is the
tensor unit: its unit inclusion leaves no nonzero complementary
summand.  Hence $\mathfrak D=\mathfrak P$, and uniqueness gives
$\mathcal P=E$.  This proves both assertions of the theorem.
\end{proof}

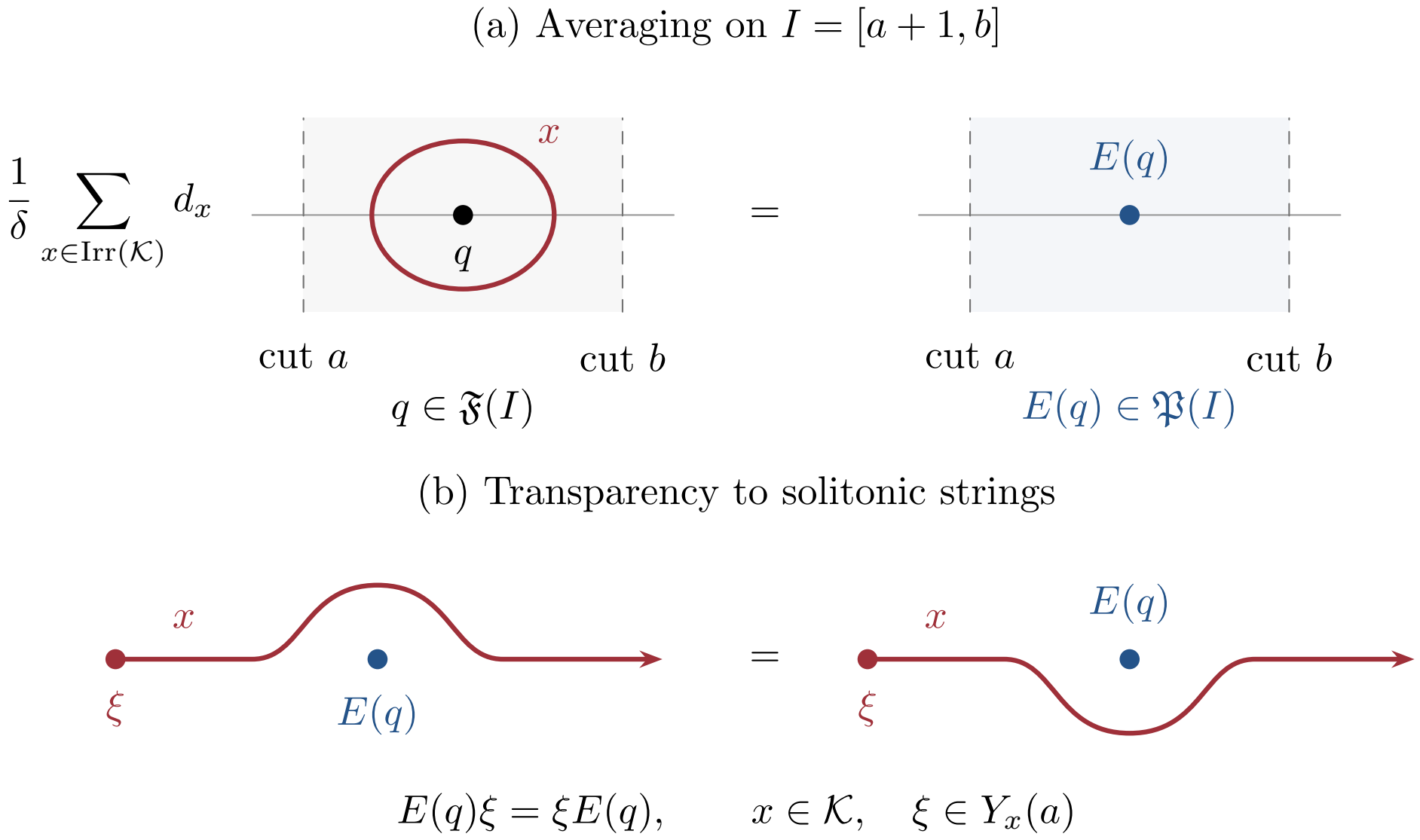
\begin{figure}[!htbp]
\centering
\begin{tikzpicture}[font=\small,line cap=round,line join=round]
 \node at (6.3,3.05) {(a) Averaging on $I=[a+1,b]$};
 \node[anchor=east] at (1.85,1.4)
   {$\displaystyle\frac1\delta\sum_{x\in\Irr(\mathcal K)}d_x$};

 \fill[black!3] (2.5,.55) rectangle (5.3,2.25);
 \draw[black!40] (2.05,1.4)--(5.75,1.4);
 \draw[black!55,dashed] (2.5,.55)--(2.5,2.25)
   (5.3,.55)--(5.3,2.25);
 \node[below=4pt] at (2.5,.55) {cut $a$};
 \node[below=4pt] at (5.3,.55) {cut $b$};
 \draw[netred,very thick] (3.9,1.4) ellipse (.8 and .65);
 \node[above right,netred] at (4.42,1.9) {$x$};
 \fill (3.9,1.4) circle (2.5pt);
 \node[below=4pt] at (3.9,1.4) {$q$};
 \node at (3.9,-.3) {$q\in\mathfrak F(I)$};

 \node at (6.55,1.4) {$=$};
 \fill[netblue!5] (8.35,.55) rectangle (11.15,2.25);
 \draw[black!40] (7.9,1.4)--(11.6,1.4);
 \draw[black!55,dashed] (8.35,.55)--(8.35,2.25)
   (11.15,.55)--(11.15,2.25);
 \node[below=4pt] at (8.35,.55) {cut $a$};
 \node[below=4pt] at (11.15,.55) {cut $b$};
 \fill[netblue] (9.75,1.4) circle (2.5pt);
 \node[above=5pt,netblue] at (9.75,1.4) {$E(q)$};
 \node[netblue] at (9.75,-.3) {$E(q)\in\mathfrak P(I)$};

 \node at (6.3,-1.05) {(b) Transparency to solitonic strings};
 \draw[netred,very thick,-{Stealth[length=2mm]}]
   (.85,-2.5)--(2.05,-2.5)
   .. controls (2.5,-2.5) and (2.5,-1.85) .. (3.15,-1.85)
   .. controls (3.8,-1.85) and (3.8,-2.5) .. (4.25,-2.5)
   --(5.65,-2.5);
 \fill[netred] (.85,-2.5) circle (2.5pt);
 \node[below=4pt,netred] at (.85,-2.5) {$\xi$};
 \node[above=4pt,netred] at (1.45,-2.5) {$x$};
 \fill[netblue] (3.15,-2.5) circle (2.5pt);
 \node[below=5pt,netblue] at (3.15,-2.5) {$E(q)$};

 \node at (6.55,-2.5) {$=$};
 \draw[netred,very thick,-{Stealth[length=2mm]}]
   (7.45,-2.5)--(8.65,-2.5)
   .. controls (9.1,-2.5) and (9.1,-3.15) .. (9.75,-3.15)
   .. controls (10.4,-3.15) and (10.4,-2.5) .. (10.85,-2.5)
   --(12.25,-2.5);
 \fill[netred] (7.45,-2.5) circle (2.5pt);
 \node[below=4pt,netred] at (7.45,-2.5) {$\xi$};
 \node[above=4pt,netred] at (8.05,-2.5) {$x$};
 \fill[netblue] (9.75,-2.5) circle (2.5pt);
 \node[above=5pt,netblue] at (9.75,-2.5) {$E(q)$};
 \node at (6.3,-3.85)
   {$E(q)\xi=\xi E(q),\qquad x\in\mathcal K,\quad\xi\in Y_x(a)$};
\end{tikzpicture}
\caption{The cut average recovers the symmetric observables.
In (a), the encircling loop abbreviates the closed-strand operation
of Figure~\ref{fig:rec:strand-average}, including its equivariance
maps but without the factor $1/d_x$. Its value is therefore
$d_x\lambda_{x,\Omega_{a,b}}(q)$, so the displayed sum is
$\delta^{-1}\sum_xd_x^2\lambda_{x,\Omega_{a,b}}(q)=E(q)$.
The cuts are unchanged. Panel (b) depicts the resulting
transparency: the symmetric observable passes through every
solitonic string localized before cut $a$. The equality compares
the left and right module actions, as in
\eqref{eq:rec:equivariance-localization}.}
\label{fig:rec:average-transparency}
\end{figure}

Figure~\ref{fig:rec:average-transparency} depicts the theorem:
averaging over symmetry strands produces an observable in the
same interval that is transparent to every solitonic string.

\begin{remark}\label{rem:rec:block-expectation}
Every sufficiently long interval $I$ contains a projective basis for
$\mathfrak F_E$. Since $E$ preserves the induced interval algebras by
\eqref{eq:rec:physical-average}, this basis also serves for the restriction
$E_I:\mathfrak F(I)\to\widehat{\mathfrak P}(I)$. Thus after one fixed
blocking, each block expectation has the global Watatani index $\delta1$.

Conversely, suppose a locally normal expectation $E$ preserves the induced
interval algebras and has finite Watatani index $\delta1$. If $E_I$ also
has Watatani index $\delta1$, any projective basis $(q_i)$ for $E_I$
reconstructs the entire extension. Indeed, let $e$ be the Jones projection
in the global basic construction. The local basis identity applied to each
$q_j$, together with $exe=E(x)e$, makes $p=\sum_i q_i e q_i^*$ a
projection. The faithful dual expectation sends $p$ to
$\delta^{-1}\sum_i q_iq_i^*=1$, so $p=1$ \cite{WatataniIndex}.
On $\mathfrak F_E$ this reads $x=\sum_i q_i E(q_i^*x)$ for every
$x\in\mathfrak F$. Equality of the local and global index elements on
every sufficiently long interval therefore gives the required localized bases.
\end{remark}
\FloatBarrier

\subsection{Saturation and factorization through the regular action}

We recall the notation of Lemma~\ref{lem:rec:induction}.
For fixed actions $F_R,F_S$ of $\Hilb(\mathcal K)$, we have the functors
$$
 \begin{aligned}
 U&:\Bim_{\mathcal K}(R,S)\longrightarrow\Bim(R,S),\\
 \Delta&:\Bim(R,S)\longrightarrow\Bim_{\mathcal K}(R,S),
 \end{aligned}
$$
where $U$ forgets equivariance, and $\Delta$ is the induction functor
of \eqref{eq:rec:induction-functor}. We also have
$\delta=\operatorname{Dim}(\mathcal K)$.
For $X\in\Bim_{\mathcal K}(R,S)$, Lemma~\ref{lem:rec:induction}\textup{(ii)} gives
the equivariant isometry and averaging expectation
$$
 \begin{aligned}
 v_X&:X\longrightarrow\Delta U(X),\\
 E_X&:\End(X)\longrightarrow\End_{\mathcal K}(X),
 \qquad q\longmapsto v_X^*\Delta(q)v_X,
 \end{aligned}
$$
with normalization and averaging formula given in
\eqref{eq:rec:induction-average}.
For $Z\in\Bim(R,S)$, Lemma~\ref{lem:rec:induction}\textup{(i)} defines
the unit-summand inclusion $\eta_Z:Z\to U\Delta(Z)$ and the
normal compression
$$
 \Psi_Z(T)=\eta_Z^*U(T)\eta_Z,\qquad
 T\in\End_{\mathcal K}(\Delta Z),
$$
which is faithful on positive elements.

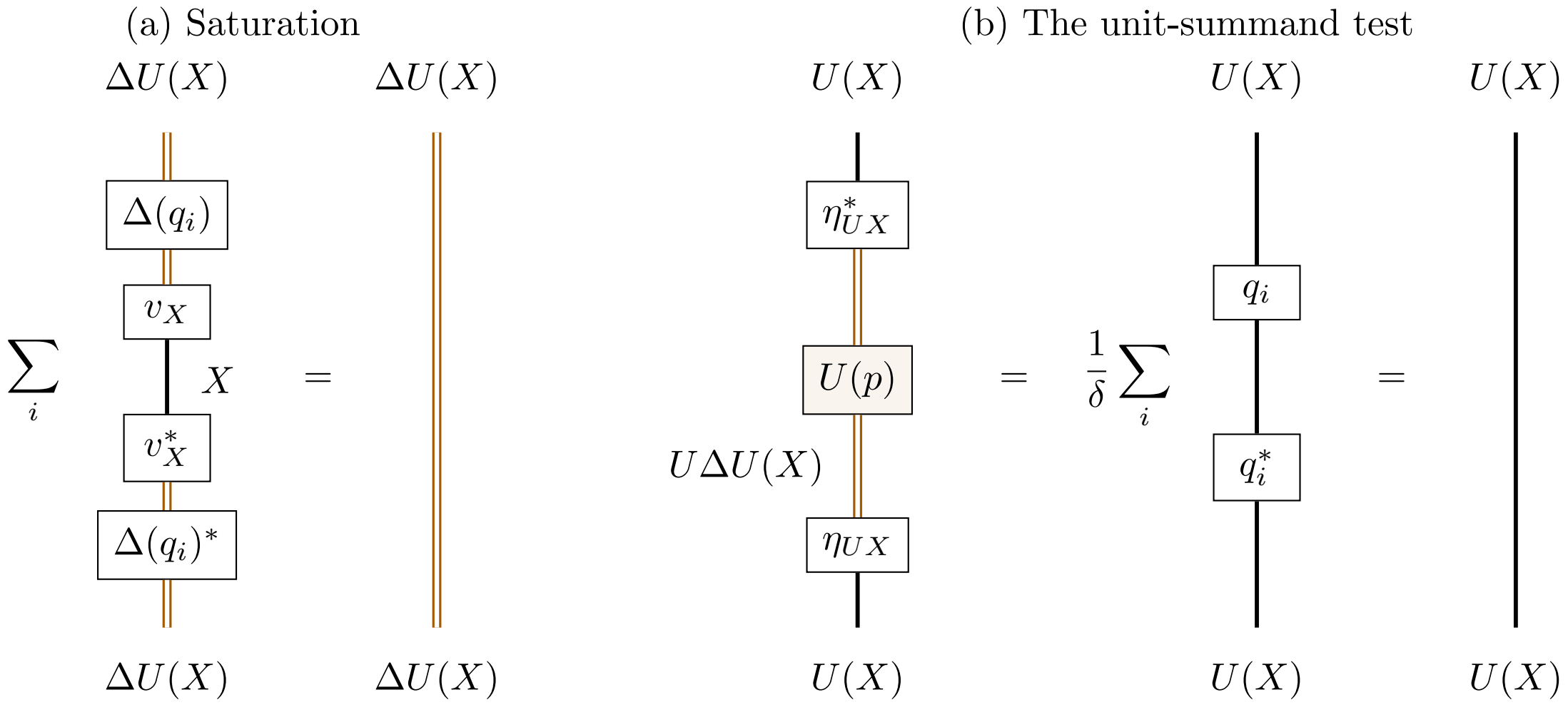
\begin{figure}[!htbp]
\centering
\begin{tikzpicture}[x=1cm,y=0.9cm,
  module/.style={draw,line width=1.1pt},
  induced/.style={draw=netorange,double=white,double distance=1.2pt,
    line width=0.6pt},
  coupon/.style={draw,fill=white,minimum height=0.5cm,
    minimum width=0.8cm,inner sep=4pt},
  every node/.style={font=\small}]
 \node at (0.7,6.2) {(a) Saturation};
 \node[anchor=east] at (-0.85,2.55) {$\displaystyle\sum_i$};
 \node[coupon] (satqlo) at (0,0.85) {$\Delta(q_i)^*$};
 \node[coupon] (satvlo) at (0,1.85) {$v_X^*$};
 \node[coupon] (satvhi) at (0,3.25) {$v_X$};
 \node[coupon] (satqhi) at (0,4.25) {$\Delta(q_i)$};
 \draw[induced] (0,0)--(satqlo.south);
 \draw[induced] (satqlo.north)--(satvlo.south);
 \draw[module] (satvlo.north)--(satvhi.south);
 \draw[induced] (satvhi.north)--(satqhi.south);
 \draw[induced] (satqhi.north)--(0,5.1);
 \node[right=5pt] at (0,2.55) {$X$};
 \node[below=5pt] at (0,0) {$\Delta U(X)$};
 \node[above=5pt] at (0,5.1) {$\Delta U(X)$};
 \node at (1.4,2.55) {$=$};
 \draw[induced] (2.5,0)--(2.5,5.1);
 \node[below=5pt] at (2.5,0) {$\Delta U(X)$};
 \node[above=5pt] at (2.5,5.1) {$\Delta U(X)$};

 \node at (9.45,6.2) {(b) The unit-summand test};
 \node[coupon] (sateta) at (6.4,0.85) {$\eta_{UX}$};
 \node[coupon,fill=netorange!7] (satp) at (6.4,2.55) {$U(p)$};
 \node[coupon] (satetastar) at (6.4,4.25) {$\eta_{UX}^*$};
 \draw[module] (6.4,0)--(sateta.south);
 \draw[induced] (sateta.north)--(satp.south);
 \draw[induced] (satp.north)--(satetastar.south);
 \draw[module] (satetastar.north)--(6.4,5.1);
 \node[left=5pt] at (6.4,1.65) {$U\Delta U(X)$};
 \node[below=5pt] at (6.4,0) {$U(X)$};
 \node[above=5pt] at (6.4,5.1) {$U(X)$};
 \node at (7.85,2.55) {$=$};
 \node at (8.9,2.55) {$\displaystyle\frac1\delta\sum_i$};
 \node[coupon] (satordinarylo) at (10.1,1.65) {$q_i^*$};
 \node[coupon] (satordinaryhi) at (10.1,3.45) {$q_i$};
 \draw[module] (10.1,0)--(satordinarylo.south);
 \draw[module] (satordinarylo.north)--(satordinaryhi.south);
 \draw[module] (satordinaryhi.north)--(10.1,5.1);
 \node[below=5pt] at (10.1,0) {$U(X)$};
 \node[above=5pt] at (10.1,5.1) {$U(X)$};
 \node at (11.35,2.55) {$=$};
 \draw[module] (12.5,0)--(12.5,5.1);
 \node[below=5pt] at (12.5,0) {$U(X)$};
 \node[above=5pt] at (12.5,5.1) {$U(X)$};
\end{tikzpicture}
\caption{Finite-index saturation in Lemma~\ref{lem:rec:saturation},
read from bottom to top. Orange double strands denote the induced
correspondence $\Delta U(X)$, and black strands denote $X$;
in (b), they denote the respective underlying correspondences.
In (a), all coupons are equivariant: the maps $\Delta(q_i)v_X$
together give a coisometry from $X^{\oplus m}$ onto $\Delta U(X)$.
The individual summands need not be orthogonal projections.
In (b), we forget equivariance and compress the sum $p$ from (a)
to the unit summand. Naturality of $\eta$ and
$\eta_{UX}^*U(v_X)=\delta^{-1/2}1$ reduce this to
$\delta^{-1}\sum_iq_iq_i^*=1$.
The projective-basis identity first makes $p$ a projection;
faithfulness of $\Psi_{UX}$ then detects $1-p=0$, proving (a).}
\label{fig:rec:saturation}
\end{figure}

\begin{lem}[Finite-index saturation]\label{lem:rec:saturation}
Let $X$ be equivariant, and suppose the expectation $E_X$
has a finite projective basis
$(q_i)_{i=1}^m$ with $\sum_iq_iq_i^*=\delta1$.  Then
\begin{equation}\label{eq:rec:saturation}
 \sum_i\Delta(q_i)v_Xv_X^*\Delta(q_i)^*=1_{\Delta U(X)}.
\end{equation}
If $\End_{\mathcal K}(X)$ is properly infinite, then
$X\cong\Delta U(X)$ equivariantly.
\end{lem}
\begin{proof}
We set $e=v_Xv_X^*$ and $p=\sum_i\Delta(q_i)e\Delta(q_i)^*$.
For $b\in\End_{\mathcal K}(X)$, naturality gives
$\Delta(b)v_X=v_Xb$. Using the compression formula for $E_X$,
we can expand
$$
 \begin{aligned}
 p^2
 &=\sum_{i,j}\Delta(q_i)e\Delta(q_i^*q_j)e\Delta(q_j)^*\\
 &=\sum_{i,j}\Delta(q_i)v_X
       \bigl(v_X^*\Delta(q_i^*q_j)v_X\bigr)v_X^*\Delta(q_j)^*\\
 &=\sum_{i,j}\Delta(q_i)v_X E_X(q_i^*q_j)v_X^*\Delta(q_j)^*\\
 &=\sum_{i,j}\Delta\!\bigl(q_iE_X(q_i^*q_j)\bigr)e\Delta(q_j)^*\\
 &=\sum_j\Delta\!\left(\sum_iq_iE_X(q_i^*q_j)\right)
                         e\Delta(q_j)^*\\
 &=\sum_j\Delta(q_j)e\Delta(q_j)^*=p.
 \end{aligned}
$$
The fourth line uses naturality with the equivariant endomorphism
$E_X(q_i^*q_j)$. The passage to the last line uses the
projective-basis identity $\sum_iq_iE_X(q_i^*q_j)=q_j$.
The unit-summand compression is
$\Psi_{UX}(p)=\delta^{-1}\sum_iq_iq_i^*=1$.
Figure~\ref{fig:rec:saturation} depicts this compression and the
resulting saturation identity.
Because $\Psi_{UX}$ is faithful on positive elements, we obtain $p=1$.
Each $\Delta(q_i)$ and $v_X$ is equivariant, so the row
$(\Delta(q_i)v_X)_i$ is an equivariant coisometry
$X^{\oplus m}\to\Delta U(X)$, while $v_X$ embeds $X$ in
$\Delta U(X)$. Proper infiniteness of $\End_{\mathcal K}(X)$
identifies $X^{\oplus m}$ with $X$ equivariantly.
Comparison of the two projections in the equivariant linking
von Neumann algebra gives
the asserted equivariant unitary.
\end{proof}

\begin{prop}[Induced coarse cut correspondences]
\label{prop:rec:induced-coarse}
After one fixed blocking, with consecutive cuts denoted $k,k+1$,
$$
 \Omega_{k,k+1}\cong\Delta\bigl(
 {}_{M_k}L^2(M_k)\otimes\ell^2(\mathbb N)\otimes L^2(M_{k+1})_{M_{k+1}}
 \bigr).
$$
\end{prop}
\begin{proof}
We choose a uniform blocking with blocks large enough to witness
the split property, the soliton localizations, a localized projective
basis for $E$, and a local copy of $B(\ell^2(\mathbb N))$ in
$\mathfrak P$. The last is supplied by
Lemma~\ref{lem:rec:local-infinite-multiplicity}; the other requirements
have uniform bounds by the preceding constructions. We reindex
the cuts by $\mathbb Z$.  A type I factor between $M_k$ and $M_{k+1}$ makes
the joint action on the standard inclusion correspondence a
faithful normal representation of
$M_k\overline\otimes M_{k+1}^{\op}$: decomposing over that type I
factor makes the two faithful restrictions act on separate tensor
factors.  The local $B(\ell^2(\mathbb N))$ lies in
$\End_{\mathcal K}(\Omega_{k,k+1})$ by
\eqref{eq:rec:fixed-algebra}.  This algebra and the ordinary
endomorphism algebra are therefore properly infinite.
We set $T=M_k\overline\otimes M_{k+1}^{\op}$ and regard
$\Omega_{k,k+1}$ as a left $T$-module via this joint action.
The normal amplification theorem gives a $T$-linear unitary
$$
 \Omega_{k,k+1}\cong p\mathcal H_0,
 \qquad \mathcal H_0=L^2(T)\otimes\ell^2(\mathbb N).
$$
Writing $\lambda_T$ for the standard left action of $T$ on
$L^2(T)$, the projection $p$ commutes with $\lambda_T(T)\otimes1$.
Thus
$$
 p\in(\lambda_T(T)\otimes1)'
 \cong T^{\op}\overline\otimes B(\ell^2(\mathbb N)).
$$
The opposite algebra here comes from the standard right action
on the ambient $L^2(T)$; this action need not preserve
$p\mathcal H_0$. We only use its left $T$-module structure, whose
endomorphism algebra is
$$
 \End_T(\Omega_{k,k+1})
 \cong p\bigl(T^{\op}\overline\otimes
                  B(\ell^2(\mathbb N))\bigr)p.
$$
If $z$ is the central support of $p$ in the ambient commutant,
then $z$ also belongs to $\lambda_T(T)\otimes1$, since a von
Neumann algebra and its commutant have the same center.
As $(1-z)p=0$, faithfulness of the $T$-action on $p\mathcal H_0$
forces $z=1$. Proper infiniteness of the displayed corner makes
$p$ properly infinite. Central comparison in the $\sigma$-finite
ambient commutant therefore gives $p\sim1$. The resulting
$T$-linear unitary identifies $\Omega_{k,k+1}$, as an
$M_k$--$M_{k+1}$ correspondence, with
$L^2(M_k)\otimes\ell^2(\mathbb N)\otimes L^2(M_{k+1})$
\cite[Chapter~IV, Section~5, and Chapter~V, Section~1]{TakesakiI}.
By Theorem~\ref{thm:rec:cut-average} and
Remark~\ref{rem:rec:block-expectation}, the categorical averaging
expectation on $\End(\Omega_{k,k+1})$ has a finite projective
basis $(q_i)$ with $\sum_iq_iq_i^*=\delta1$.
Since its equivariant endomorphism algebra is properly infinite,
Lemma~\ref{lem:rec:saturation} gives an equivariant unitary isomorphism
$$
 \Omega_{k,k+1}\cong\Delta U(\Omega_{k,k+1})\cong
 \Delta\bigl(L^2(M_k)\otimes\ell^2(\mathbb N)\otimes L^2(M_{k+1})\bigr).
$$
\end{proof}

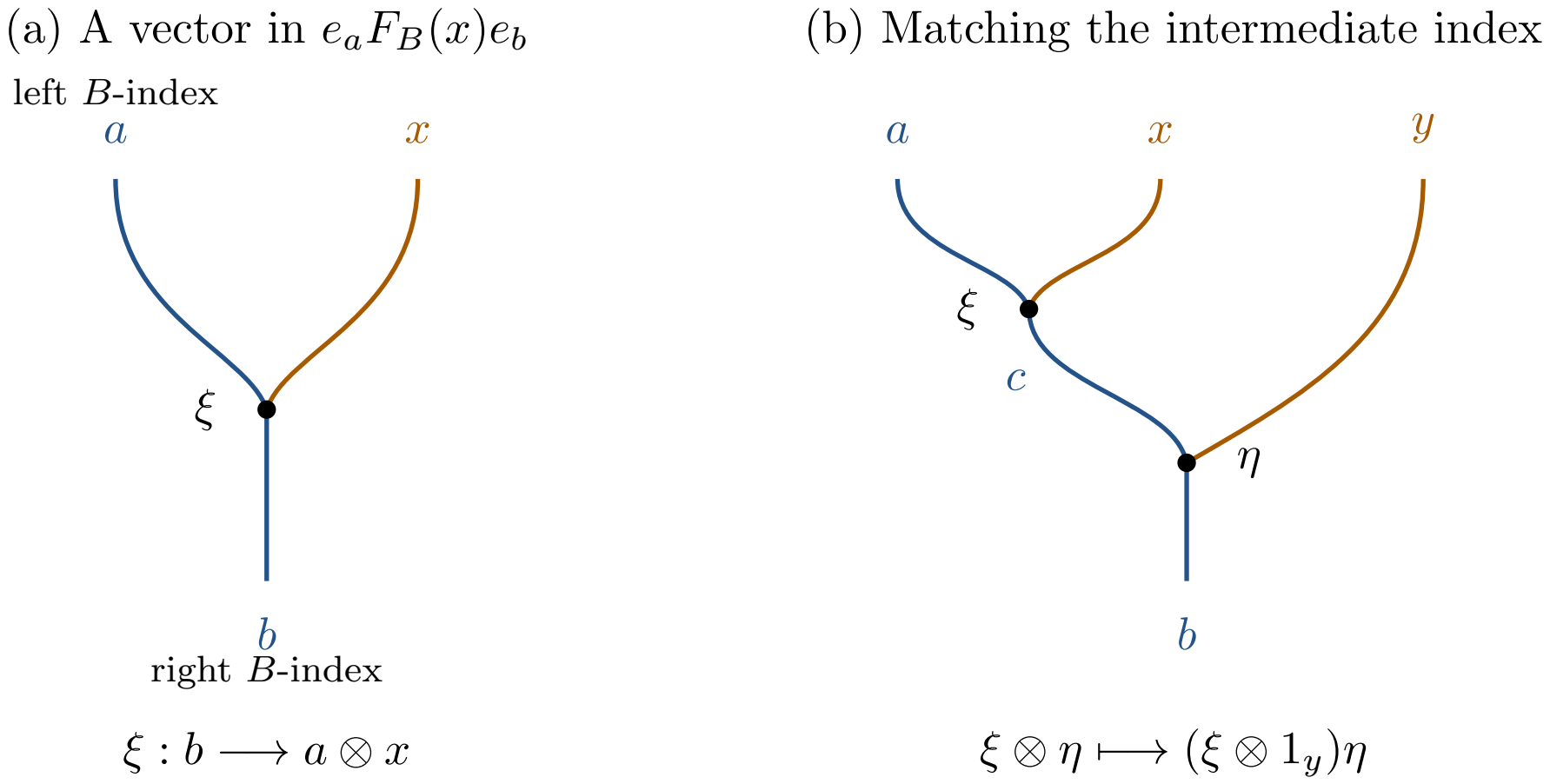
\begin{figure}[htbp]
\centering
\begin{tikzpicture}[x=1cm,y=0.9cm,
  sector/.style={draw=netblue,line width=1pt},
  action/.style={draw=netorange,line width=1pt},
  every node/.style={font=\small}]
 \node at (1.4,4.85) {(a) A vector in $e_aF_B(x)e_b$};
 \draw[sector] (1.4,0.2)--(1.4,1.65);
 \draw[sector] (1.4,1.65)
   .. controls (1.25,2.15) and (0.25,2.45) .. (0.25,3.6);
 \draw[action] (1.4,1.65)
   .. controls (1.55,2.15) and (2.55,2.45) .. (2.55,3.6);
 \fill (1.4,1.65) circle (2pt);
 \node[left=7pt] at (1.4,1.65) {$\xi$};
 \node[above=4pt,netblue] at (0.25,3.6) {$a$};
 \node[above=4pt,netorange] at (2.55,3.6) {$x$};
 \node[font=\scriptsize,above] at (0.25,4.08) {left $B$-index};
 \node[below=4pt,netblue] at (1.4,0.2) {$b$};
 \node[font=\scriptsize,below] at (1.4,-0.28) {right $B$-index};
 \node at (1.4,-1.25) {$\xi:b\longrightarrow a\otimes x$};

 \begin{scope}[xshift=7.2cm]
  \node at (1.1,4.85) {(b) Matching the intermediate index};
  \draw[sector] (1.2,0.2)--(1.2,1.2);
  \draw[sector] (1.2,1.2)
    .. controls (1.1,1.75) and (0,1.85) .. (0,2.5);
  \draw[action] (1.2,1.2)
    .. controls (2.05,1.75) and (3,2.3) .. (3,3.6);
  \draw[sector] (0,2.5)
    .. controls (-0.12,2.9) and (-1,2.95) .. (-1,3.6);
  \draw[action] (0,2.5)
    .. controls (0.12,2.9) and (1,2.95) .. (1,3.6);
  \fill (0,2.5) circle (2pt);
  \fill (1.2,1.2) circle (2pt);
  \node[left=7pt] at (0,2.5) {$\xi$};
  \node[right=7pt] at (1.2,1.2) {$\eta$};
  \node[left=6pt,netblue] at (0.32,1.9) {$c$};
  \node[above=4pt,netblue] at (-1,3.6) {$a$};
  \node[above=4pt,netorange] at (1,3.6) {$x$};
  \node[above=4pt,netorange] at (3,3.6) {$y$};
  \node[below=4pt,netblue] at (1.2,0.2) {$b$};
  \node at (1.1,-1.25)
    {$\xi\otimes\eta\longmapsto(\xi\otimes1_y)\eta$};
 \end{scope}
\end{tikzpicture}
\caption{Graphical calculus in $\mathcal K$, read from bottom to
top. In (a), a vector $\xi\in e_aF_B(x)e_b$ is a morphism
$b\to a\otimes x$; the left and right $B$-indices are $a$ and
$b$, respectively. In (b),
$\xi\in\Hom(c,a\otimes x)$ and
$\eta\in\Hom(b,c\otimes y)$ compose along the $c$-strand.
Connes fusion sums over this matching intermediate simple label:
$\bigoplus_c e_aF_B(x)e_c\otimes e_cF_B(y)e_b
\cong e_aF_B(x\otimes y)e_b$.
The map is $\xi\otimes\eta\mapsto(\xi\otimes1_y)\eta$,
with associators suppressed.}
\label{fig:rec:regular-action}
\end{figure}

To obtain the bounded-spread isomorphism with a stabilized fusion
spin chain, we factor the cut correspondences through one fixed
von Neumann algebra carrying the regular $\mathcal K$-action.
We set
$$
 B=\bigoplus_{a\in\Irr(\mathcal K)}\mathbb C e_a,
$$
where the $e_a$ are the minimal projections. The regular action
$F_B:\mathcal K\to\Bim(B)$ is defined by
\begin{equation}\label{eq:rec:regular-action}
 e_aF_B(x)e_b=\Hom_{\mathcal K}(b,a\otimes x).
\end{equation}
Each Hom-space has its Hilbert-space inner product
$s^*t=\langle s,t\rangle1_b$. A morphism $f:x\to y$ acts by
$s\mapsto(1_a\otimes f)s$. Composition and associativity in
$\mathcal K$ give the unitary tensor identifications
$F_B(x)\boxt_B F_B(y)\cong F_B(x\otimes y)$.
Separable direct sums extend this action normally to
$\Hilb(\mathcal K)$.
Figure~\ref{fig:rec:regular-action} illustrates the components in
\eqref{eq:rec:regular-action} and their tensor identification.

We write $\Bim_{\mathcal K}(B)=\Bim_{\mathcal K}(B,B)$ for
the equivariant $B$--$B$ correspondences for this action.
Their tensor category is identified by
\begin{equation}\label{eq:rec:regular-commutant}
 \begin{aligned}
 \Bim_{\mathcal K}(B)&\simeq\Hilb(\mathcal K)^{\mpo},\\
 X&\longmapsto
       \bigoplus_{b\in\Irr(\mathcal K)}(e_{\mathbf1}Xe_b)\otimes b.
 \end{aligned}
\end{equation}
Indeed, for $a\in\Irr(\mathcal K)$, restricting the equivariance
unitary $e_{X,a}$ to the left $e_{\mathbf1}$-component gives
$$
 (e_{\mathbf1}X)\boxt_B F_B(a)
 \cong(e_{\mathbf1}F_B(a))\boxt_B X
 \cong e_aX
$$
as \emph{right $B$-modules}. The last identification uses
$e_{\mathbf1}F_B(a)e_b=\Hom_{\mathcal K}(b,a)$: this space is
one-dimensional for $b=a$ and zero otherwise, so fusion with
$e_{\mathbf1}F_B(a)$ selects the left $e_a$-component of $X$.
Thus the component at the tensor unit determines $X$ and its
equivariant intertwiners. Conversely, an object
$v\in\Hilb(\mathcal K)$ gives the correspondence with components
$\Hom_{\Hilb(\mathcal K)}(b,v\otimes a)$ and equivariance supplied
by the associator. Fusing in spatial order the correspondences associated to
$v,w$ gives components $\Hom(b,w\otimes v\otimes a)$, which
explains the reversed tensor product in
\eqref{eq:rec:regular-commutant}. The equivalence is normal,
as is seen on these Hilbert-space components.

\begin{prop}[Factorization through the regular action]
\label{prop:rec:regular-factorization}
For the regular action on $B$ above, there are equivariant
correspondences
$$
 P_k\in\Bim_{\mathcal K}(M_k,B),
 \qquad Q_k\in\Bim_{\mathcal K}(B,M_k)
$$
and equivariant unitaries
\begin{equation}\label{eq:rec:regular-factorization}
 \Omega_{k,k+1}\cong P_k\boxt_B Q_{k+1},
 \qquad Q_k\boxt_{M_k}P_k\cong W_{\mathcal K}.
\end{equation}
Here $W_{\mathcal K}$ is the infinite-multiplicity object of
\eqref{eq:absorbing-object}, viewed as an equivariant $B$--$B$
correspondence through \eqref{eq:rec:regular-commutant}.
\end{prop}
\begin{proof}
We define both correspondences by induction:
$$
 \begin{aligned}
 P_k&=\Delta_{M_k,B}\bigl(L^2(M_k)\otimes\ell^2(\mathbb N)
                                      \otimes L^2(B)\bigr),\\
 Q_k&=\Delta_{B,M_k}\bigl(L^2(B)\otimes\ell^2(\mathbb N)
                                      \otimes L^2(M_k)\bigr).
 \end{aligned}
$$
Inside each induction, the two algebras act on the left and
right outer tensor factors, respectively; the middle Hilbert
space supplies infinite multiplicity.

For the first factorization,
Lemma~\ref{lem:rec:induction}\textup{(iv)} gives
$$
 \begin{aligned}
 P_k\boxt_B Q_{k+1}
 &\cong\Delta_{M_k,M_{k+1}}
       \bigl(L^2(M_k)\otimes\ell^2(\mathbb N)\otimes
             (L^2(B)\boxt_B U(Q_{k+1}))\bigr)\\
 &\cong\Delta_{M_k,M_{k+1}}
       \bigl(L^2(M_k)\otimes\ell^2(\mathbb N)
                         \otimes L^2(M_{k+1})\bigr)\\
 &\cong\Omega_{k,k+1}.
 \end{aligned}
$$
For the second line, we note that, as right $M_{k+1}$-modules,
$$
 \begin{aligned}
 \ell^2(\mathbb N)\otimes
       \bigl(L^2(B)\boxt_B U(Q_{k+1})\bigr)
 &\cong\ell^2(\mathbb N)\otimes U(Q_{k+1})\\
 &\cong\ell^2(\mathbb N)\otimes L^2(B)
       \otimes\ell^2(\mathbb N)\otimes L^2(M_{k+1})\\
 &\cong\ell^2(\mathbb N)\otimes L^2(M_{k+1}).
 \end{aligned}
$$
The first step is the standard fusion-unit identification,
with the left $B$-action forgotten. The middle step uses the
normal amplification theorem: the unit summand of $U(Q_{k+1})$
provides an infinitely amplified standard right $M_{k+1}$-module,
which absorbs the separable normal complementary summand
\cite[Chapter~IV, Section~5]{TakesakiI}. The final step uses
the uniqueness of separable infinite-dimensional Hilbert space.
The identification with $\Omega_{k,k+1}$ follows from
Proposition~\ref{prop:rec:induced-coarse}.

For the second factorization, the same induction identity and
right-module argument, now over $B$, give
$$
 \begin{aligned}
 Q_k\boxt_{M_k}P_k
 &\cong\Delta_{B,B}\bigl(L^2(B)\otimes\ell^2(\mathbb N)
       \otimes(L^2(M_k)\boxt_{M_k}U(P_k))\bigr)\\
 &\cong\Delta_{B,B}\bigl(L^2(B)\otimes\ell^2(\mathbb N)
                                      \otimes L^2(B)\bigr)\\
 &\cong W_{\mathcal K}.
 \end{aligned}
$$
For the last step, the unit summand of the induced correspondence
has an $e_{\mathbf1}(\,\cdot\,)e_b$ component of infinite dimension for every
$b\in\Irr(\mathcal K)$. All these components are separable,
so \eqref{eq:rec:regular-commutant} identifies the induced
correspondence with
$\bigoplus_b\ell^2(\mathbb N)\otimes b=W_{\mathcal K}$.

Finally, the unit summands of $P_k$ and $Q_k$ have faithful
left and right actions. Connes fusion with these
correspondences therefore induces faithful normal maps on
endomorphism algebras.
\end{proof}

\subsection{Local Morita equivalence}

We use the preceding factorizations to construct the bounded-spread
isomorphism. The local refactorization argument is the one in
\cite[proof of Theorem~4.1]{BJ}, with the objects and
$1$-morphisms allowed to vary from site to site. The construction
of quasi-local algebras from composable $1$-morphisms in a $2$-category appears
in \cite[Section~6, equation~(6.1)]{HJJY}.

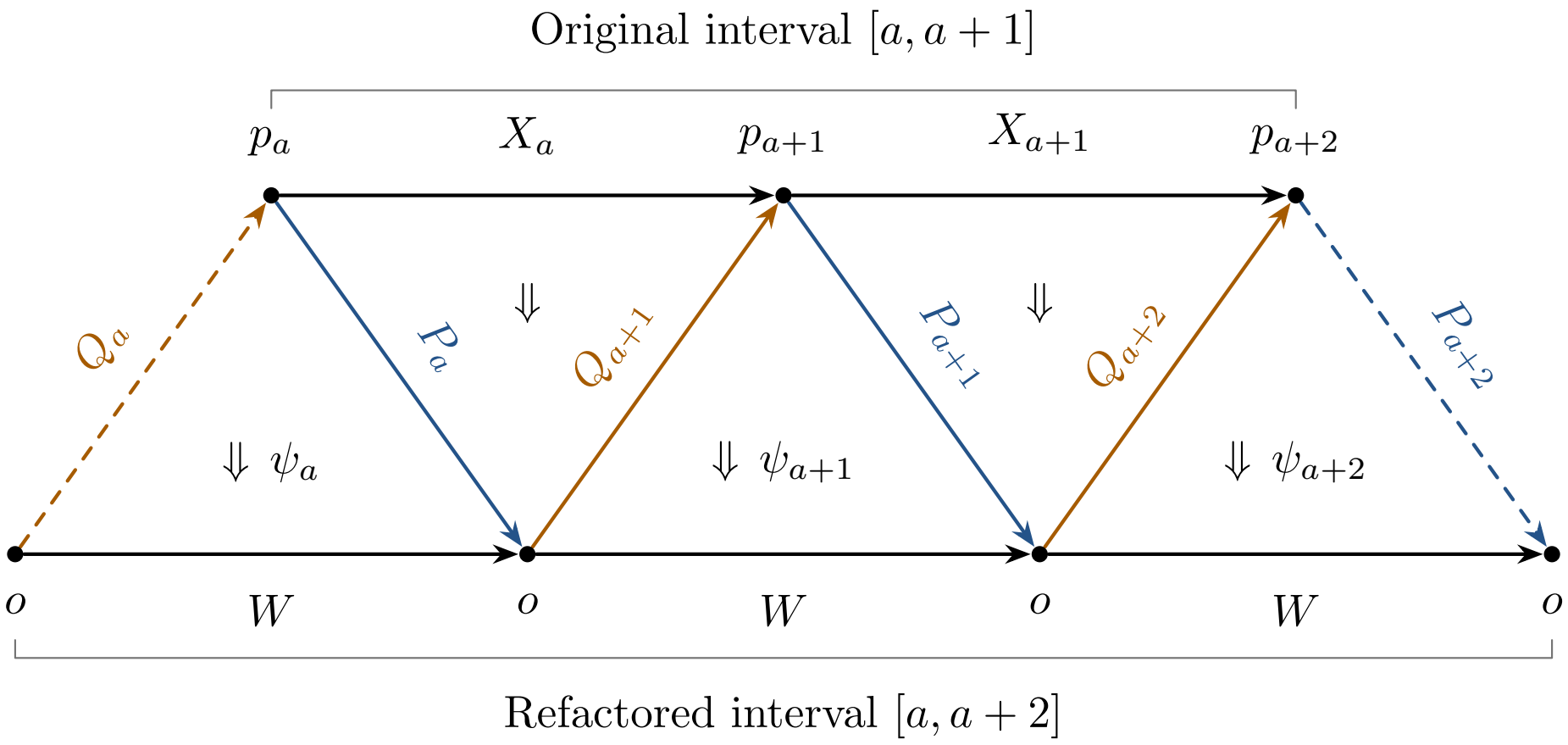
\begin{figure}[htbp]
\centering
\begin{tikzpicture}[font=\small,line cap=round,line join=round,
  arr/.style={thick,-{Stealth[length=2mm]},shorten <=2pt,shorten >=2pt}]
 \coordinate (oa) at (0,0);
 \coordinate (pa) at (2,2.8);
 \coordinate (ob) at (4,0);
 \coordinate (pb) at (6,2.8);
 \coordinate (oc) at (8,0);
 \coordinate (pc) at (10,2.8);
 \coordinate (od) at (12,0);

 \draw[arr] (pa)--node[above=5pt] {$X_a$} (pb);
 \draw[arr] (pb)--node[above=5pt] {$X_{a+1}$} (pc);
 \draw[arr] (oa)--node[below=5pt] {$W$} (ob);
 \draw[arr] (ob)--node[below=5pt] {$W$} (oc);
 \draw[arr] (oc)--node[below=5pt] {$W$} (od);

 \draw[arr,netorange,dashed]
   (oa)--node[midway,sloped,above=3pt] {$Q_a$} (pa);
 \draw[arr,netblue]
   (pa)--node[midway,sloped,above=3pt] {$P_a$} (ob);
 \draw[arr,netorange]
   (ob)--node[midway,sloped,above=3pt] {$Q_{a+1}$} (pb);
 \draw[arr,netblue]
   (pb)--node[midway,sloped,above=3pt] {$P_{a+1}$} (oc);
 \draw[arr,netorange]
   (oc)--node[midway,sloped,above=3pt] {$Q_{a+2}$} (pc);
 \draw[arr,netblue,dashed]
   (pc)--node[midway,sloped,above=3pt] {$P_{a+2}$} (od);

 \foreach \v in {oa,pa,ob,pb,oc,pc,od}
   \fill (\v) circle (1.8pt);
 \node[above=5pt] at (pa) {$p_a$};
 \node[above=5pt] at (pb) {$p_{a+1}$};
 \node[above=5pt] at (pc) {$p_{a+2}$};
 \foreach \v in {oa,ob,oc,od}
   \node[below=5pt] at (\v) {$o$};

 \node at (4,1.96) {$\Downarrow$};
 \node at (8,1.96) {$\Downarrow$};
 \node at (2,.72) {$\Downarrow\,\psi_a$};
 \node at (6,.72) {$\Downarrow\,\psi_{a+1}$};
 \node at (10,.72) {$\Downarrow\,\psi_{a+2}$};

 \draw[black!55] (2,3.48)--(2,3.62)--(10,3.62)--(10,3.48);
 \node[above=4pt] at (6,3.62) {Original interval $[a,a+1]$};
 \draw[black!55] (0,-.67)--(0,-.81)--(12,-.81)--(12,-.67);
 \node[below=4pt] at (6,-.81) {Refactored interval $[a,a+2]$};
\end{tikzpicture}
\caption{Local refactorization in the W$^*$-$2$-category $\mathcal W$;
arrows compose from left to right. Each upper triangle expresses
the definition $X_n=P_n\boxt Q_{n+1}$. After adjoining the
two dashed end arrows, the lower triangles regroup the same
zigzag into $Q_n\boxt P_n\cong W$ using $\psi_n$.
All lower vertices are the same object $o$. On endomorphism
algebras, the dashed arrows mean tensoring with identities;
conjugating by the displayed unitary then gives an observable
in $\mathfrak B([a,a+2])$. Two original sites become three $W$-sites,
illustrating the forward support bound $[a,b]\mapsto[a,b+1]$.}
\label{fig:rec:morita-refactorization}
\end{figure}

\begin{lem}[Inhomogeneous local Morita equivalence]
\label{lem:rec:local-morita}
Let $\mathcal W$ be a W$^*$-$2$-category, let $(p_n)_{n\in\mathbb Z}$
be a sequence of objects, and let $o$ be a distinguished object.
Suppose there are $1$-morphisms
$$
 P_n:p_n\longrightarrow o,\qquad
 Q_n:o\longrightarrow p_n,
$$
and unitary identifications $Q_n\boxt P_n\cong W$ for a fixed
nonzero $1$-endomorphism $W$ of $o$. We set
$X_n=P_n\boxt Q_{n+1}:p_n\to p_{n+1}$.
Assume that tensoring with each $P_n$ and $Q_n$ is faithful on
$2$-morphisms, and that the interval endomorphism algebras below
have separable preduals. Let $\mathfrak A$ and $\mathfrak B$ be
the quasi-local algebras with interval algebras
$$
 \begin{aligned}
 \mathfrak A([a,b])&=\End_{\mathcal W}(X_a\boxt\cdots\boxt X_b),\\
 \mathfrak B([a,b])&=\End_{\mathcal W}(W^{\boxt(b-a+1)}),
 \end{aligned}
$$
whose inclusions are given by tensoring with identities.
Thus $\mathfrak B=\mathfrak A(\End_{\mathcal W}(o),W)$
in the notation of Example~\ref{Tensor categorical nets}. Then there is a bounded-spread isomorphism
$\alpha:\mathfrak A\to\mathfrak B$.
\end{lem}
\begin{proof}
We fix unitaries $\psi_n:Q_n\boxt P_n\to W$. Regrouping the
composable $1$-morphisms gives a unitary
$$
 \begin{aligned}
 U_{a,b}:Q_a\boxt X_a\boxt\cdots\boxt X_b\boxt P_{b+1}
 &\cong(Q_a\boxt P_a)\boxt\cdots\boxt(Q_{b+1}\boxt P_{b+1})\\
 &\xrightarrow{\ \psi_a\boxt\cdots\boxt\psi_{b+1}\ }
 W^{\boxt(b-a+2)}.
 \end{aligned}
$$
We define $\alpha_{a,b}:\mathfrak A([a,b])\to\mathfrak B([a,b+1])$ by
$$
 \alpha_{a,b}(f)=U_{a,b}
       (1_{Q_a}\boxt f\boxt1_{P_{b+1}})U_{a,b}^*.
$$
Conversely, $\beta_{a,b}:\mathfrak B([a,b])\to\mathfrak A([a-1,b])$
is obtained by tensoring with $1_{P_{a-1}}$ and $1_{Q_{b+1}}$,
applying $\psi_a^{-1},\ldots,\psi_b^{-1}$, and regrouping into
$X_{a-1}\boxt\cdots\boxt X_b$.
These maps are normal injective $*$-homomorphisms and are
compatible with interval inclusions. Cancelling each $\psi_n$
with its inverse gives
$$
 \begin{aligned}
 \beta_{a,b+1}(\alpha_{a,b}(f))
   &=1_{X_{a-1}}\boxt f\boxt1_{X_{b+1}},\\
 \alpha_{a-1,b}(\beta_{a,b}(g))
   &=1_W\boxt g\boxt1_W.
 \end{aligned}
$$
These are the inductive-limit structure maps, so $\alpha$ and
$\beta$ induce inverse isomorphisms on the norm completions
with spread at most one. The construction is illustrated
in Figure~\ref{fig:rec:morita-refactorization}.
\end{proof}

\begin{cor}[Recognition from a condensation representation]
\label{cor:rec:forward}
Let $\mathfrak P$ be a simple rational quasi-local algebra over
$\mathbb Z$ admitting a condensation representation $\pi$.
Let $\mathcal U$ be its finite modular sector category, let
$L=L_\pi\in\mathcal U$ be its condensation algebra, and put
$\E=\mathcal U_L$. Then
\begin{equation}\label{eq:rec:recognition}
 \mathfrak P\cong_{\bs}\mathfrak A(\Hilb(\E),W_\E).
\end{equation}
In particular, $\mathfrak P$ is bounded-spread isomorphic to
a stabilized fusion spin chain.
\end{cor}
\begin{proof}
Proposition~\ref{prop:rec:completion-symmetry} shows that the
extension is a symmetry inclusion and gives
$$
 \mathfrak F\cong_{\bs}\Mat(\mathbb Z),\qquad
 \mathcal U\simeq\mathcal Z(\E),\qquad
 \operatorname{Ind}(E)=\operatorname{Dim}(\E).
$$
Lemma~\ref{lem:rec:normal-cut} and
Proposition~\ref{prop:rec:cut-correspondences} construct the
normal cut actions and equivariant inclusion correspondences
from the solitons of this inclusion. By
Theorem~\ref{thm:rec:cut-average}, their equivariant interval
endomorphism algebras identify with those of the induced
$\mathfrak P$-net, compatibly with inclusions of local algebras.
After the single uniform blocking in
Proposition~\ref{prop:rec:induced-coarse}, we apply
Proposition~\ref{prop:rec:regular-factorization} and
Lemma~\ref{lem:rec:local-morita}. Under the equivalences
$$
 \Bim_{\mathcal K}(B)
       \simeq\Hilb(\mathcal K)^{\mpo}\simeq\Hilb(\E),
$$
the target is the quasi-local algebra $\mathfrak A(\Hilb(\E),W_\E)$. All local maps are normal, and their
support changes are uniformly bounded. If each block contains
$\ell$ original sites, we choose a unitary
$W_\E^{\otimes\ell}\cong W_\E$ on each block. These unitaries
identify the quasi-local algebra on the blocked lattice with the
one built from $W_\E$ at the original lattice spacing, with a
uniform spread bound. Returning to the original interval
convention then proves \eqref{eq:rec:recognition}.
\end{proof}

\subsection{The converse and recognition}
\label{subsec:rec:converse}

For the converse of Corollary~\ref{cor:rec:forward}, let $\C$ be a unitary fusion category.
We construct a condensation
representation of the stabilized quasi-local algebra
$\mathfrak S_\C=\mathfrak A(\C,X)\otimes\Mat(\mathbb Z)$,
where $X=\bigoplus_{a\in\Irr(\C)}a$.
The representation before stabilization is the GNS representation
associated to the tensor unit in \cite[Example~5.19 and Construction~6.13]{JNPWLocal}.
By \cite[Theorem~6.14]{JNPWLocal}, it generates the $\mathcal Z(\C)$-module
category $\C$.

\begin{prop}[A condensation representation of a stabilized fusion spin chain]
\label{prop:rec:fusion-chain-representation}
Let $\iota:\mathbf1\to X$ be the isometric inclusion of the
tensor-unit summand. We define
\begin{equation}\label{eq:rec:fusion-unit-state}
 \varphi_0(f)=\iota_I^*f\iota_I,
 \qquad \iota_I=\iota^{\otimes |I|},\quad
 f\in\End_\C(X^{\otimes |I|}).
\end{equation}
Let $\omega_{\mathrm{anc}}$ be a pure product vector state on
$\Mat(\mathbb Z)$. The GNS representation $\pi$ of
$\varphi_0\otimes\omega_{\mathrm{anc}}$ is a condensation
representation of $\mathfrak S_\C$. 
\end{prop}
\begin{proof}
We verify the three conditions of
Definition~\ref{def:rec:representation}, with duality bound $u=0$
and split bound $s=1$.
Since $\iota^*\iota=1$, the local states are compatible with
inclusions. Their restrictions to finite intervals are pure
vector states in the tensor-unit matrix block. Hence $\varphi_0$
is pure, and its GNS space is
$$
 H_0=\varinjlim_I\Hom_\C(\mathbf1,X^{\otimes |I|}),
$$
with connecting maps given by tensoring with $\iota$;
local operators act by postcomposition.
For $S\subseteq\mathbb Z$, let $\Mat(S)$ denote the ancillary
algebra on the sites in $S$, and let
$$
 K_S=L^2\left(\Mat(S),
          \omega_{\mathrm{anc}}|_{\Mat(S)}\right)
$$
be the GNS Hilbert space of the restricted product state.
The product state gives $K_{S\sqcup T}\cong K_S\otimes K_T$
for disjoint sets and $K_{\{j\}}\cong\ell^2(\mathbb N)$ at each site.
Thus $H=H_0\otimes K_{\mathbb Z}$. The ancillary representation
on each $K_S$ is irreducible, so $\pi$ is irreducible as well.
All local restrictions of the state are normal. The same holds
for the vector functionals obtained by applying local operators
to its cyclic vector, so $\pi$ is locally normal.
Rationality of $\mathfrak S_\C$ was recalled in Section~\ref{subsec:anyon-chains}.
To see simplicity, suppose an ideal meets a local algebra nontrivially.
It then contains a rank-one projection in some block labelled by a simple
$a$. After adjoining one site, its image has infinite rank in every
block $b$, since $\Hom_\C(b,a\otimes X)\ne0$ and the new ancillary
space is infinite-dimensional. Hence this projection is full in the
enlarged local algebra and the ideal contains the unit. Every quotient
by a proper ideal is therefore isometric on the dense local union,
proving simplicity and hence faithfulness of $\pi$.

\smallskip\noindent\emph{(i) Half-line duality.}
For $a\in\Irr(\C)$, let $H_a^-(k)$ and $H_a^+(k)$ be the
inductive limits of $\Hom_\C(a,X^{\otimes m})$ over the
intervals $[k-m+1,k]$ and $[k+1,k+m]$, respectively, with
connecting maps given by tensoring with $\iota$ at the exterior end. We use the inner product
$f^*g=\langle f,g\rangle1_a$.
These one-sided representations are irreducible and pairwise
inequivalent. To see this for the left half-line, we denote its
representation on $H_a^-(k)$ by $\pi_a^-$ and write
$H_{a,m}^-=\Hom_\C(a,X^{\otimes m})$ for the finite stage
supported on $[k-m+1,k]$. Let $p_j$ be the local copy of
$\iota\iota^*\in\End_\C(X)$ at site $j$. For $n>m$, we set
$$
 q_{m,n}=\prod_{j=k-n+1}^{k-m}p_j.
$$
These are commuting projections imposing the tensor-unit
summand at the exterior sites between stages $m$ and $n$.
The projections $\pi_a^-(q_{m,n})$ decrease as $n$ increases.
On a finite stage $H_{a,r}^-$ with $r\ge m$, their action for
$n\ge r$ is exactly the projection onto
$\iota^{\otimes(r-m)}\otimes H_{a,m}^-$: the sites beyond
stage $r$ already carry $\iota$ by the inductive-limit embedding.
Since the finite stages have dense union, we obtain
$$
 \operatorname*{s-lim}_{n\to\infty}\pi_a^-(q_{m,n})
 =E_{a,m},
$$
where $E_{a,m}$ is the orthogonal projection of $H_a^-(k)$
onto $H_{a,m}^-$.

If $T:H_a^-(k)\to H_b^-(k)$ intertwines the half-line
representations, then
$T\pi_a^-(q_{m,n})=\pi_b^-(q_{m,n})T$. Taking strong limits gives
$$
 TE_{a,m}=E_{b,m}T,
$$
so $T$ maps each finite stage $H_{a,m}^-$ into $H_{b,m}^-$.
Its restriction intertwines the corresponding representations
of $\End_\C(X^{\otimes m})$. These are the defining
representations of distinct full matrix blocks when $a\ne b$,
so the restriction is zero; when $a=b$, it is scalar.
Compatibility with the connecting maps makes this scalar
independent of $m$. Density proves the assertions on the
inductive limits. The right half-line argument is identical,
with the projections placed to the right of $[k+1,k+m]$.

Tensoring with the irreducible ancillary half-line representations
preserves irreducibility and inequivalence. We set
$\mathsf L_{a,k}=H_a^-(k)\otimes K_{\mathbb Z_{\le k}}$
and $\mathsf R_{a,k}=H_a^+(k)\otimes K_{\mathbb Z_{>k}}$.
Semisimplicity gives
\begin{equation}\label{eq:rec:fusion-unit-cut}
 \begin{split}
 H&\cong\bigoplus_{a\in\Irr(\C)}
             \mathsf L_{a,k}\otimes\mathsf R_{\bar a,k},\\
 N_k&=\bigoplus_a B(\mathsf L_{a,k})\otimes1,\\
 M_k'&=\bigoplus_a1\otimes B(\mathsf R_{\bar a,k}).
 \end{split}
\end{equation}
At finite stages the Hilbert-space unitary sends $f\otimes g$
to $(f\otimes g)d_a^{-1/2}\overline{\operatorname{coev}}_a$, where
$\overline{\operatorname{coev}}_a:\mathbf1\to a\otimes\bar a$ is a standard
coevaluation. These unitaries commute with the connecting maps. The algebra
identities follow from the one-sided irreducibility and
inequivalence just proved. Taking commutants gives $N_k=M_k$.

\smallskip\noindent\emph{(ii) Half-line split property.}
We set $V_{ab}=\Hom_\C(b,a\otimes X)$.
Every $V_{ab}$ is nonzero: by rigidity, a simple summand of
$\bar a\otimes b$, all of which occur in $X$, supplies such a morphism.
Adding one site gives an $N_k$-module decomposition
$$
 \mathsf L_{b,k+1}\cong
 \bigoplus_a\mathsf L_{a,k}\otimes(V_{ab}\otimes\ell^2(\mathbb N)).
$$
We choose unitaries $V_{ab}\otimes\ell^2(\mathbb N)\cong\ell^2(\mathbb N)$ and put
$\mathsf L_k=\bigoplus_a\mathsf L_{a,k}$. These identify each
$\mathsf L_{b,k+1}$ with $\mathsf L_k\otimes\ell^2(\mathbb N)$, so that
$(x_a)_a\in N_k$ acts as $(\bigoplus_a x_a)\otimes1$.
The diagonal copy of $B(\mathsf L_k)$ acting by $x\otimes1$
on every $\mathsf L_{b,k+1}$, and trivially on the right factors
in \eqref{eq:rec:fusion-unit-cut}, is therefore a type I factor
$T_k$ with
$$
 N_k\subseteq T_k\subseteq N_{k+1}.
$$
This is where stabilization is used: the added ancilla makes
all the nonzero multiplicity spaces equally infinite-dimensional.

\smallskip\noindent\emph{(iii) Completeness of condensation.}
We identify the local dual completion with the full quasi-local algebra of the stabilized
regular anyon model of Section~\ref{subsec:anyon-chains}.
For $I=[p+1,q]$,
we write $n=q-p$ and $V_{ab}^{(n)}=\Hom_\C(b,a\otimes X^{\otimes n})$.
Cutting on both sides gives
$$
 H\cong\bigoplus_{a,b}\mathsf L_{a,p}
       \otimes(V_{ab}^{(n)}\otimes K_I)
       \otimes\mathsf R_{\bar b,q}.
$$
The exterior algebras act as full operator algebras on the first
and last factors. Their central projections distinguish each pair
$(a,b)$, so their commutant acts arbitrarily on the middle factor
of each summand. Since
$M_k=N_k$, their commutant is
\begin{equation}\label{eq:rec:fusion-unit-dual}
 \pi(\mathfrak S_\C(I^c))'=\mathfrak F(I)
 \cong\bigoplus_{a,b}B(V_{ab}^{(n)}\otimes K_I).
\end{equation}
The base action is $f\mapsto(1_a\otimes f)\circ(-)$, tensored
with the ancillary action. These identifications respect interval
enlargement: the multiplicity spaces compose by the associative
unitaries
$$
 \bigoplus_b V_{ab}^{(m)}\otimes V_{bc}^{(n)}
 \longrightarrow V_{ac}^{(m+n)},\qquad
 f\otimes g\longmapsto(f\otimes1_{X^{\otimes n}})g.
$$
To match the left-action convention of
\eqref{eq:anyon-path-algebra}, we move the two endpoint labels
across the morphism using normalized Frobenius reciprocity
\cite[Section~2.5]{HP}. This gives unitaries
$$
 V_{ab}^{(n)}\cong
 \Hom_\C(\bar a,X^{\otimes n}\otimes\bar b).
$$
These unitaries intertwine the base action and the displayed
composition maps. Relabeling the endpoints by $\bar a,\bar b$
therefore identifies the entire inclusion
$\pi(\mathfrak S_\C)\subseteq\mathfrak F$ with
\eqref{eq:stabilized-anyon-inclusion} for the regular right
$\C$-module category $\mathcal M=\C$.
As established in Section~\ref{subsec:anyon-chains}, this is a
finite local extension; its expectation and localized projective
bases are the stabilizations of those in
\cite[Examples~3.6 and~3.18]{EJ}.
The induced-base comparison in the proof of
Proposition~\ref{prop:rec:geometric-completion}\textup{(ii)}
uses only half-line duality, so it applies before completeness
has been established. It transfers the same finite local extension
to $\widehat{\mathfrak S_\C}\subseteq\mathfrak F$.
Proposition~\ref{prop:rec:finite-extension} now gives
$\varepsilon_\pi(|L_\pi|)=\mathfrak F$, proving \textup{(iii)}.
\end{proof}

The construction also applies to a strong tensor generator after
blocking so that one tensor power contains every simple object.
We can choose a unit isometry into that power and repeat the proof.
The resulting duality and split bounds are uniform in the original
lattice metric.

\begin{remark}[Transport of condensation representations]
\label{rem:rec:representation-transport}
Let $\alpha:\mathfrak P_1\to\mathfrak P_2$ be a bounded-spread
isomorphism of simple rational quasi-local algebras with integer
spread bound $r$.
If $\pi_2$ is a condensation representation with duality and split
bounds $u,s$, then $\pi_1=\pi_2\circ\alpha$ is a condensation
representation with bounds at most $u+2r,s+2r$.
Their local dual completions agree as represented C$^*$-algebras,
and DHR transport identifies their condensation algebras and
canonical evaluations. These assertions follow directly from the
spread bounds and the functoriality argument for internal Ends in
\cite[Theorem~5.21]{EJ}, applied to an isomorphism between the two algebras.
\end{remark}

\begin{thm}[Recognition of stabilized fusion spin chains]
\label{thm:rec:recognition}
A simple rational quasi-local algebra $\mathfrak P$ over $\mathbb Z$
admits a condensation representation if and only if it is
bounded-spread isomorphic to a stabilized fusion spin chain.
For each such representation $\pi$, the induced inclusion
$\widehat{\mathfrak P}\subseteq\mathfrak F_\pi$ is a symmetry inclusion.
If $\E$ is its symmetry category, this inclusion is bounded-spread
isomorphic to the symmetry inclusion
$\mathfrak A(\Hilb(\E),W_\E)\subseteq\Mat(\mathbb Z)$
of the stabilized anyon model associated with the regular right
$\E$-module category.
\end{thm}

\begin{proof}
The forward implication is Corollary~\ref{cor:rec:forward}.
Proposition~\ref{prop:rec:completion-symmetry} identifies
$\widehat{\mathfrak P}\subseteq\mathfrak F_\pi$ as a symmetry inclusion,
and its induced base is bounded-spread isomorphic to $\mathfrak P$
by Proposition~\ref{prop:rec:geometric-completion}\textup{(ii)}.
Applying Proposition~\ref{prop:stable-extension-reconstruction}\textup{(ii)}
to this inclusion gives the asserted isomorphism with the symmetry inclusion of the stabilized
regular anyon model.
For the converse,
Proposition~\ref{prop:rec:fusion-chain-representation} constructs
a condensation representation of each stabilized fusion spin chain,
and Remark~\ref{rem:rec:representation-transport} pulls it back
along the bounded-spread isomorphism.
\end{proof}

To finish the proof of Theorem~\ref{thm:intro-lattice}, we return
to the original symmetry inclusion $\mathfrak B\subseteq\mathfrak A$.
Theorem~\ref{thm:rec:recognition} applies to $\mathfrak B$, even
though the condensation algebra of the representation used to
recognize it may differ from the Q-system of this inclusion. We
can therefore apply
Proposition~\ref{prop:stable-extension-reconstruction}\textup{(ii)}
to $\mathfrak B\subseteq\mathfrak A$ itself. The resulting
bounded-spread isomorphism of inclusions intertwines the expectations
by uniqueness, as explained after
Definition~\ref{def:coarse-symmetry-equivalence}.

\section{The generalized Landau paradigm}
\label{sec:condensation-classification}

Suppose that two states of the symmetric observables absorb precisely
the same charges, with the same multiplication on their spaces of
absorption operators. We will show that if their GNS representations
are condensation representations, we can pass from one state to
the other by an automorphism which, up to an inner
automorphism, acts independently to the left and right of any
prescribed finite interval.

We impose no uniform approximation requirement on the images of
local observables. This choice matters even in the absence of
symmetry (Remark~\ref{rem:class:correlations}). Throughout this section
$\mathfrak B$ is a simple rational quasi-local algebra with modular
category $\mathcal U=\DHR(\mathfrak B)_0$. We abbreviate
$\mathfrak B(\mathbb Z_{\le k})$ and $\mathfrak B(\mathbb Z_{>k})$
by $\mathfrak B_{\le k}$ and $\mathfrak B_{>k}$, respectively.

\begin{defn}\label{def:class:factorization}
An automorphism $\alpha$ of $\mathfrak B$ is \emph{factorizable}
if for every finite interval $[a,b]$
there are a unitary $v\in\mathfrak B$ and automorphisms $\lambda,\rho$
of $\mathfrak B$ such that
\begin{equation}\label{eq:class:factorization}
 \alpha=\operatorname{Ad}(v)\circ\lambda\circ\rho,\qquad
 \lambda|_{\mathfrak B_{>a-1}}=\mathrm{id},\qquad
 \rho|_{\mathfrak B_{\le b}}=\mathrm{id}.
\end{equation}
We say that two representations are equivalent up to factorization
if $\pi_0\simeq\pi_1\circ\alpha$ for such an $\alpha$.
We say that $\pi_0$ and $\pi_1$ belong to the same \emph{universality
class} if $\pi_0\otimes\sigma_0$ and $\pi_1\otimes\sigma_1$ are
equivalent up to factorization on $\mathfrak B\otimes\Mat(\mathbb Z)$,
where $\sigma_0,\sigma_1$ are GNS representations of pure product
vector states on $\Mat(\mathbb Z)$.
\end{defn}

We will first prove the classification without stabilization.
Proposition~\ref{prop:class:stabilization} will then show that the
two equivalence relations agree on condensation representations,
independently of the product vectors.

\begin{thm}[Classification]\label{thm:class:classification}
Suppose $\mathfrak B$ admits a condensation representation.
Factorizable automorphisms preserve condensation representations,
and the assignment $\pi\mapsto L_\pi$ induces a bijection
$$
 \frac{\{\text{condensation representations of }\mathfrak B\}}
      {\text{equivalence up to factorization}}
 \ \longrightarrow\
 \frac{\{\text{Lagrangian Q-systems in }\mathcal U\}}
      {\text{unitary algebra isomorphism}}.
$$
\end{thm}

In particular, for a fixed symmetry inclusion
$\mathfrak B\subseteq\mathfrak A$ with symmetry category $\E$, we
compare the two algebras in the \emph{same} copy of $\mathcal Z(\E)$
via Proposition~\ref{prop:symmetry-reconstruction}. We do not take
a further quotient by braided autoequivalences. The existence
hypothesis is essential to the argument. By
Theorem~\ref{thm:rec:recognition} it says exactly that $\mathfrak B$
is bounded-spread isomorphic to a stabilized fusion spin chain.

\subsection{What factorization preserves}

In this subsection we assume that $\mathfrak B$ admits a condensation
representation and record two consequences of recognition. First,
there is a constant $h$ such that
\begin{equation}\label{eq:class:half-duality}
 \mathfrak B\cap\mathfrak B_{>k}'\subseteq\mathfrak B_{\le k+h},
 \qquad
 \mathfrak B\cap\mathfrak B_{\le k}'\subseteq\mathfrak B_{>k-h}.
\end{equation}
Also, $\mathfrak B$ is generated as a C$^*$-algebra by its interval
algebras of some uniformly bounded length. Both assertions are
preserved by bounded-spread isomorphisms, with the bounds increased
by at most twice the spread, so we can work with the object
$W=W_\C$ of \eqref{eq:absorbing-object}.

Indeed, we choose an isometry $w:\mathbf1\to W$. Compressing each
site strictly to the left of $-m$ by $w$ defines a conditional
expectation onto the algebra of sites $\geq-m$, since these
compressions are compatible with tensoring with identities. The
expectations converge pointwise in norm to the identity. If $x$
commutes with the algebra of sites $>k$, then for $-m\le k$ so
does its compression, by bimodularity. The compression also commutes
with the algebra of sites $<-m$, so \eqref{eq:WHD} places it in
the $D$-enlargement of $[-m,k]$. Taking the limit gives the first
inclusion of \eqref{eq:class:half-duality}, and the other follows
by compressing on the right. For the generation assertion, a unitary
$u:W\otimes W\to W$ identifies an endomorphism $x$ on $n$ sites
with an endomorphism $y$ on $n-1$ sites by combining the last two
sites. With $s=(1_W\otimes w)u$ on these two sites we have
$x=(1\otimes s^*)(y\otimes1_W)(1\otimes s)$, where the first
identity acts on the first $n-2$ sites. Thus two-site algebras suffice.

It follows that the automorphisms in
Definition~\ref{def:class:factorization} form a group. Indeed, a
left factor and a right factor for the same sufficiently long
$[a,b]$ commute, even if taken from different factorizations.
Every generating interval lies either to the left
of cut $b-h$ or to the right of cut $a-1+h$. In the first case
$\rho$ fixes the interval algebra and its image under $\lambda$ by
\eqref{eq:class:half-duality}, and in the second case the roles are
reversed. We can therefore factor products and inverses by first
choosing a sufficiently large interval containing the prescribed one
and moving all inner automorphisms to the left.

\begin{prop}\label{prop:class:invariance}
If $\pi$ is a condensation representation and $\alpha$ is
factorizable, then $\pi\circ\alpha$ is a condensation representation
with $L_{\pi\circ\alpha}\cong L_\pi$ as Q-systems in $\mathcal U$.
\end{prop}

\begin{proof}
On each finite interval $\alpha$ agrees with an inner automorphism,
so $\pi\circ\alpha$ is locally normal. For any finite list of cuts
$k$, we choose a single factorization \eqref{eq:class:factorization}
with $a-1+h\le k\le b-h$ for all of them. Writing
$\beta=\lambda\circ\rho$, we have
$$
 \mathfrak B_{\le k-h}\subseteq\beta(\mathfrak B_{\le k})
       \subseteq\mathfrak B_{\le k+h},\qquad
 \mathfrak B_{>k+h}\subseteq\beta(\mathfrak B_{>k})
       \subseteq\mathfrak B_{>k-h}.
$$
For instance, $\rho$ fixes $\mathfrak B_{\le k}$ and
$\lambda^{\pm1}$ fixes $\mathfrak B_{>k-h}$, so the first pair
follows from \eqref{eq:class:half-duality} applied to $\lambda$
and $\lambda^{-1}$. The second follows in the same way.

Thus, after conjugating by $\pi(v)^*$, the new $N_k$ lies between
$N_{k-h}$ and $N_{k+h}$, and likewise for $M_k$ in \eqref{eq:rec:cuts}.
Using the same conjugation at both ends of each inclusion gives
duality and split bounds $u+2h$ and $s+2h$, respectively. For example,
the old split factor $T_{k+h}$ works between the conjugated new
algebras at $k$ and $k+s+2h$. By \eqref{eq:rec:dual-completion},
$$
 \mathfrak F_{\pi\circ\alpha}(I)
 \subseteq\pi(v)\mathfrak F_\pi(I^{+h})\pi(v)^*
 \subseteq\mathfrak F_\pi.
$$
Here $\pi(\mathfrak B)\subseteq\mathfrak F_\pi$ by
\eqref{eq:rec:dual-comparison}. Applying the same argument to
$\alpha^{-1}$ gives equality of the two global completions.

To compare the absorption operators, we use that a charge can be
localized arbitrarily far into the half-line fixed by either factor.
For $X\in\mathcal U$ we choose a projective basis $(b_i)$ localized
in an interval whose $D$-enlargement lies in $\mathbb Z_{\ge a}$,
where $D$ is a duality constant for $\mathfrak B$. We set
$$
 T_\lambda^X\Big(\sum_i b_i c_i\Big)=\sum_i b_i\lambda(c_i).
$$
The Gram and cross-Gram matrices for any two such bases are fixed
by $\lambda$, by \eqref{eq:WHD} applied to the interval spanning
their localizations. Thus this map is well defined, independent of
the basis, invertible and carries inner products to their images
under $\lambda$. For local $x$, both $x$ and $\lambda(x)$ belong
to some $\mathfrak B_{\le k}$ by \eqref{eq:class:half-duality}.
Choosing the basis to the right of $k$ gives
$T_\lambda^X(x\xi)=\lambda(x)T_\lambda^X(\xi)$, hence left covariance
by continuity. The same cross-Gram argument with a bimodule map
inserted gives naturality, and tensor products of localized bases
give compatibility with tensor products.

We use bases on the left for $\rho$ and the map $\xi\mapsto v\xi v^*$
for $\operatorname{Ad}(v)$. Composing gives maps $T_\alpha^X$.
Consequently the unitary identifications
$$
 \mathcal H_\pi(X)\longrightarrow\mathcal H_{\pi\circ\alpha}(X),
 \qquad f\longmapsto f^\alpha,\qquad
 f^\alpha(\xi\boxt\eta)=f(T_\alpha^X\xi\boxt\eta)
$$
respect the unit, successive absorption and conjugates in
\eqref{eq:rec:internal-end-coefficients}. They identify the two
internal Ends as Q-systems. Since each $T_\alpha^X$ is onto,
\eqref{eq:rec:evaluation} gives the same operators in both
evaluations. Equality of the completions now proves completeness.
\end{proof}

\subsection{Comparing two representations of the same extension}

For the converse we use a version of the alternating construction
in the proofs of the homogeneity theorems of Futamura--Kataoka--Kishimoto
\cite[Theorem~2.5]{FKKHomogeneity} and Kishimoto--Ozawa--Sakai
\cite[Theorem~2.1]{KOSHomogeneity}. Ogata adapted this argument to
classify pure split states with on-site finite group symmetries
\cite[Section~4, Proposition~4.2]{OgataSplitClassification}.
As in Ogata's proof, the difficulty is to compare representations
of the \emph{full} algebra using unitaries belonging to the
\emph{symmetric} observables.

In our setting, weak half-line Haag duality gives us a particularly
simple way to do this. On either side of a cut, the weak closure of
the symmetric observables contains all observables sufficiently far
from the cut on that side. Moreover, since we are comparing
representations, we can allow ourselves to make summably small
changes to the representing vectors. This lets us maintain exact
agreement of the corresponding states on successively larger
intervals throughout the construction.

\begin{lem}\label{lem:class:comparison}
Suppose $\mathfrak B\subseteq\mathfrak T=\Mat(\mathbb Z)$ with
$\mathfrak B(I)\subseteq\mathfrak T(I^{+r})$ for some fixed $r$.
Let $\sigma_0,\sigma_1$ be locally normal representations of
$\mathfrak T$ whose restrictions $\pi_i$ to $\mathfrak B$ are
condensation representations. Then
$\pi_0\simeq\pi_1\circ\alpha$ for a factorizable automorphism
$\alpha$ of $\mathfrak B$.
\end{lem}

\begin{proof}
We first explain how the two representations split at cut $0$.
For either representation $\sigma$, we write
$$
 A_k=\sigma(\mathfrak T_{\le k})'',\qquad
 C_k=\sigma(\mathfrak T_{>k})'',
$$
using the same half-line notation for $\mathfrak T$ as for
$\mathfrak B$. With $N_k,M_k$ defined for the restriction, we have
\begin{equation}\label{eq:class:tensor-split}
 A_k\subseteq M_{k+r}\subseteq N_{k+r+u}
 \subseteq T_{k+r+u}\subseteq N_{k+r+u+s}
 \subseteq A_{k+2r+u+s}.
\end{equation}
The first inclusion follows from locality. We take common bounds
$u,s$ for both representations, increasing $s$ to at least one.

For $d=2r+u+s$, the split inclusion \eqref{eq:class:tensor-split}
identifies $A_0\vee C_d$ with $A_0\overline\otimes C_d$.
On the other hand, these two algebras together with the full
matrix algebra of $[1,d]$ generate $B(H)$, since $\pi$ is
irreducible and $\sigma$ is normal on every finite interval.
Thus $A_0\vee C_d$ is the commutant of the middle type~I factor,
hence itself a type~I factor. The type classification of spatial
tensor products gives that $A_0$ is a type~I factor as well
\cite[Chapters~IV and~V]{TakesakiI}. Since $A_0\vee C_0=B(H)$,
we obtain
$$
 H=H_-\otimes H_+,\qquad
 A_0=B(H_-)\otimes1,\qquad C_0=1\otimes B(H_+).
$$
Here and below, local normality allows us to pass from elementary
tensors to the whole von Neumann algebra of an interval crossing
the cut.

We compare the two right half-lines first. We denote the resulting
irreducible representations of $\mathfrak T_{>0}$ on $H_{i,+}$
by $\sigma_{i,+}$. For $k\ge r$, we have
\begin{equation}\label{eq:class:tail}
 \mathfrak B_{>k}\subseteq\mathfrak T_{>k-r},\qquad
 \sigma_{i,+}(\mathfrak T_{>k+u+r})''
 \subseteq\sigma_{i,+}(\mathfrak B_{>k})''.
\end{equation}
Indeed, on the original Hilbert space the second inclusion reads
$C_{k+u+r}\subseteq N_{k+u}'\subseteq M_k'$.
The first inclusion ensures that unitaries in $\mathfrak B_{>k}$
leave the first $k-r$ sites alone. The second tells us which
changes of a vector we can approximate by such unitaries.

More precisely, suppose two unit vectors $\xi,\eta$ in $H_{i,+}$
give the same state on $\mathfrak T([1,m])$, with $m\ge k+u+r$.
For every $\epsilon>0$ there is a unitary $t$ in a finite interval
of $\mathfrak B_{>k}$ such that
\begin{equation}\label{eq:class:vector-move}
 \|\sigma_{i,+}(t)^*\xi-\eta\|<\epsilon.
\end{equation}
To see this, we decompose $H_{i,+}$ into the Hilbert space of the
first $m$ sites and its multiplicity space. The weak closure of
$\mathfrak T_{>m}$ acts as all bounded operators on the latter,
by irreducibility. Using an eigenbasis for the common density
matrix on the first $m$ sites, we can write
$$
 \xi=\sum_{p_j>0}\sqrt{p_j}\,e_j\otimes f_j,\qquad
 \eta=\sum_{p_j>0}\sqrt{p_j}\,e_j\otimes g_j
$$
with $(f_j)$ and $(g_j)$ orthonormal. A unitary on the multiplicity
space can send $f_j$ to $g_j$ for any finite initial segment, giving
arbitrarily small error. By \eqref{eq:class:tail} this unitary
belongs to $\sigma_{i,+}(\mathfrak B_{>k})''$. Applying Kaplansky
density to a bounded self-adjoint logarithm and exponentiating
gives \eqref{eq:class:vector-move}, since we can approximate the
self-adjoint elements of $\mathfrak B_{>k}$ in norm by local ones.

We now alternate between the two representations. At each step we
have unit vectors $\zeta_i\in H_{i,+}$ and local unitaries
$U_i\in\mathfrak B_{>r}$ such that the vectors
$$
 \xi_i=\sigma_{i,+}(U_i)^*\zeta_i
$$
give the same state on the first $m$ sites. We keep a cut $k$
with $m\ge k+u+r$. At step $n$, if we are about to change side
$i$, we require $k-r\ge n$ and $U_i\in\mathfrak T([1,k-r])$.
We start with $U_0=U_1=1$. We can match the vectors on any given
initial interval since both representations of its full matrix
algebra have countably infinite multiplicity. Indeed, the next
site acts normally on the multiplicity space.

Suppose we change side $i$ and keep side $j=1-i$ fixed. We choose
$k'>k$ with $k'-r\ge n+1$ so large that
$U_j\in\mathfrak T([1,k'-r])$, and then $m'>m$ with
$m'\ge k'+u+r$. Unitary equivalence on the first $m'$ sites
gives a unit vector $\eta\in H_{i,+}$ agreeing there with $\xi_j$.
In particular, $\eta$ agrees with $\xi_i$ on the first $m$ sites.
We use \eqref{eq:class:vector-move} with $\epsilon=2^{-n}$ and set
$$
 U_i'=U_i t,\qquad
 \zeta_i'=\sigma_{i,+}(U_i')\eta.
$$
Then $\|\zeta_i'-\zeta_i\|<2^{-n}$, while the new vector
$\sigma_{i,+}(U_i')^*\zeta_i'=\eta$ gives \emph{exact} agreement
on the larger interval. We can now change side $j$.

The vectors $\zeta_i$ converge to unit vectors $\zeta_{i,\infty}$.
Both $\operatorname{Ad}(U_i)$ and its inverse are eventually
constant on each local algebra of $\mathfrak T$. Indeed, at
step $n$ the new factor $t$ commutes with $\mathfrak T([1-n,n])$
and also with $U_i^*\mathfrak T([1-n,n])U_i$, by our choice of $k$.
The pointwise norm limits are therefore mutually inverse
automorphisms of $\mathfrak T$, preserving $\mathfrak B$ since
all the unitaries belong to $\mathfrak B$. Writing $\gamma_{i,+}$
for the forward limits, we have obtained equality of the vector
states of $\sigma_{i,+}\circ\gamma_{i,+}$ at $\zeta_{i,\infty}$
on the entire right half-line. These representations are irreducible,
so equality of the states gives unitary equivalence.

On the left we use
$A_{-k-u-r}\subseteq M_{-k-u}\subseteq N_{-k}$ in place of the
second inclusion in \eqref{eq:class:tail}. The same construction
gives $\gamma_{i,-}$ implemented from the left. Tensoring the two
intertwiners gives $\sigma_0\circ\gamma_0\simeq\sigma_1\circ\gamma_1$
for $\gamma_i=\gamma_{i,-}\circ\gamma_{i,+}$. For any prescribed
$[a,b]$, all but finitely many of the successive unitary factors
on each side belong to $\mathfrak B_{\le a-1}$ or
$\mathfrak B_{>b}$, respectively. Removing the two finite initial
products leaves automorphisms fixing the opposite half-lines
pointwise. Thus $\gamma_i|_{\mathfrak B}$ is factorizable, and
$\alpha=(\gamma_1\circ\gamma_0^{-1})|_{\mathfrak B}$ proves the
claim.
\end{proof}

\begin{proof}[Proof of Theorem~\ref{thm:class:classification}]
By Propositions~\ref{prop:rec:completion-symmetry}
and~\ref{prop:class:invariance} the assignment is well defined.
If $L_{\pi_0}\cong L_{\pi_1}\cong L$, we use these isomorphisms to
identify both realizations with $\mathfrak B\subseteq |L|$ over
the identity of $\mathfrak B$. By completeness, evaluation gives
two representations of this same extension onto the respective
local dual completions. We identify the first completion with
$\mathfrak T=\Mat(\mathbb Z)$ by
Proposition~\ref{prop:rec:geometric-completion}. In these coordinates
the inclusion of $\mathfrak B$ has bounded spread and both
representations of $\mathfrak T$ are locally normal. Indeed,
the canonical interval algebras $|L|\cap\mathfrak B(I^c)'$ are
common to both realizations, and
Proposition~\ref{prop:rec:evaluation-control} compares each local
dual completion with these algebras. Lemma~\ref{lem:class:comparison}
now gives injectivity.

Conversely, for any Lagrangian $L\in\mathcal U$ we realize the
symmetry inclusion $\mathfrak B\subseteq |L|$ and apply
Proposition~\ref{prop:stable-extension-reconstruction}\textup{(ii)}
to identify it with the stabilized regular anyon model for
$\C=\mathcal U_L$. In the proof of
Proposition~\ref{prop:rec:fusion-chain-representation}, the
tensor-unit state \eqref{eq:rec:fusion-unit-state} with product
ancillas gives precisely this regular inclusion as its local dual
completion. Pulling the state back along the base isomorphism gives
a condensation representation by
Remark~\ref{rem:rec:representation-transport}. Since we transported
the whole inclusion, its Q-system over the original $\mathfrak B$
is $L$, proving surjectivity.
\end{proof}

\subsection{Stabilization}

We can also ask for equivalence only after adjoining an independent
pure product state. For the algebras considered here this gives the
same classification. The point is to keep track of the charges under
stabilization, since an arbitrary choice of isomorphism
$\mathfrak B\otimes\Mat(\mathbb Z)\cong_{\bs}\mathfrak B$ could
permute them.

\begin{prop}\label{prop:class:stabilization}
Let $\sigma$ be the product representation of $\Mat(\mathbb Z)$
associated to a choice of unit vector at each site. A unital locally
normal representation $\pi$ of $\mathfrak B$ on a nonzero separable
Hilbert space is a condensation representation if and only if
$\widetilde\pi=\pi\otimes\sigma$ is one. Two condensation
representations are equivalent up to factorization if and only if
their stabilizations are, even for different choices of product
vectors.
\end{prop}

\begin{proof}
Writing $K_S$ for the incomplete tensor product over $S$ with the
chosen reference vectors, and suppressing identity factors, we have
$$
 \widetilde N_k=N_k\overline\otimes B(K_{\le k}),\qquad
 \widetilde M_k=M_k\overline\otimes B(K_{\le k}),\qquad
 \mathfrak F_{\widetilde\pi}(I)
       =\mathfrak F_\pi(I)\overline\otimes B(K_I).
$$
These follow from the product decomposition at each cut.
Weak duality thus passes in both directions, and a split factor
$T_k$ amplifies to $T_k\overline\otimes B(K_{\le k})$.
Conversely, compressing a stabilized split inclusion by a rank-one
projection on $K_{\le k}$ gives a type~I factor between
$N_k\otimes1$ and $N_{k+s}\overline\otimes B(K_{[k+1,k+s]})$.
By Lemma~\ref{lem:rec:local-infinite-multiplicity} we can represent
this last matrix factor normally and unitally in the next fixed
number of sites of $\mathfrak B$. Since it is type~I and commutes
with $N_{k+s}$, multiplication realizes this spatial tensor product
inside $N_{k+s+\ell}$ for a fixed $\ell$, fixing $N_k$.

There is a canonical braided equivalence
$$
 S:\mathcal U\longrightarrow
 \DHR(\mathfrak B\otimes\Mat(\mathbb Z))_0,\qquad
 \rho_b\longmapsto\rho_b\overline\otimes\mathrm{id}
$$
in the localized amplimorphism coordinates of
Remark~\ref{rem:categorical-conventions}. The formula applies on
each local spatial tensor product. Changes of basis and arrows
are tensored with $1$, and the localized basis formulas for tensor
products and the braiding are unchanged. This functor is full since
the entries of any intertwiner commute with the ancillary algebra
and hence belong to $\mathfrak B\otimes1$. Indeed, in a faithful
locally normal representation tensored with $\sigma$, this follows
by irreducibility of $\sigma$ and slicing by its product vector.
The functor is faithful, and stability and
Proposition~\ref{prop:R-DHR-braiding} give the same finite number
of simples on the two sides, proving essential surjectivity.

Assuming the first two conditions of
Definition~\ref{def:rec:representation}, both representations are
irreducible. In the same coordinates we have a natural unitary
$$
 SX\boxt_{\mathfrak B\otimes\Mat(\mathbb Z)}
       (H\otimes K_{\mathbb Z})
 \ \cong\ (X\boxt_{\mathfrak B}H)\otimes K_{\mathbb Z}.
$$
Thus the absorption operators for $SX$ are exactly $f\otimes1$
for $f\in\mathcal H_\pi(X)$, again by irreducibility of $\sigma$.
This identification respects successive absorption and conjugates,
giving $L_{\widetilde\pi}\cong S(L_\pi)$.

Finally, writing $D_\pi=\varepsilon_\pi(|L_\pi|)$, we have
$D_\pi\otimes1\subseteq D_{\widetilde\pi}$, and the product vector
slice maps $D_{\widetilde\pi}$ onto $D_\pi$. Indeed, expanding in
the amplified projective bases expresses the evaluated coefficients
as sums of $(d\otimes1)\widetilde\pi(c)$ with $d\in D_\pi$ and
$c\in\mathfrak B\otimes\Mat(\mathbb Z)$. The same slice maps
$\mathfrak F_{\widetilde\pi}$ onto $\mathfrak F_\pi$, so completeness
descends. If $D_\pi=\mathfrak F_\pi$, the coefficient interval algebra
of $D_{\widetilde\pi}$ defined by exterior commutation contains
$\mathfrak F_\pi(I)\otimes1$ and $1\otimes B(K_I)$. By
Lemma~\ref{lem:rec:coefficient-filtration} it contains their von
Neumann join. This gives completeness by
Proposition~\ref{prop:rec:evaluation-control}. The assertion about
equivalence now follows from Theorem~\ref{thm:class:classification}
and the same functor $S$ for both product states.
\end{proof}

Together, Theorem~\ref{thm:class:classification} and
Proposition~\ref{prop:class:stabilization} prove
Theorem~\ref{thm:intro-landau}\textup{(i)}. We now construct the
gapped representative in part~\textup{(ii)}.

\subsection{Gapped representatives}

By a time evolution on $\mathfrak B$ we mean a one-parameter group
$(\tau_t)_{t\in\mathbb R}$ of $*$-automorphisms. We say that it
satisfies an \emph{exponential Lieb--Robinson bound} if there are
constants $C,\mu>0$ and $v\geq0$ such that
\begin{equation}\label{eq:vacuum-lr}
 \|[\tau_t(A),B]\|
 \leq C|I|\,|J|\,\|A\|\,\|B\|\,
       e^{-\mu(d(I,J)-v|t|)}
\end{equation}
for all finite intervals $I,J\subseteq\mathbb Z$, all
$A\in\mathfrak B(I)$, $B\in\mathfrak B(J)$ and all $t\in\mathbb R$.
We allow $I$ and $J$ to overlap, in which case $C\geq2$ suffices.

For example, if $\tau_t$ has spread at most $v|t|+c$, the commutator
vanishes for $d(I,J)>v|t|+c$, so \eqref{eq:vacuum-lr} holds for any
$\mu>0$ with $C=2e^{\mu c}$. This includes relativistic dynamics
with finite propagation speed after discretization. On the lattice,
the Lieb--Robinson bound allows the time evolution of a local
observable to develop tails. Standard examples include quantum spin
systems with uniformly bounded finite-range interactions and, more
generally, interactions with finite exponentially weighted interaction
norm \cite{LiebRobinson}\cite[Sections~2 and~3]{NSSurvey}.

We impose continuity in the ground-state representation. An
invariant state $\omega$ is a ground state if the canonical
implementers on its GNS Hilbert space $H_\omega$ form a strongly
continuous group $e^{itK_\omega}$ with $K_\omega\geq0$. We say
that the ground state is gapped if
$$
 \operatorname{Spec}(K_\omega)\subseteq\{0\}\cup[\gamma,\infty)
 \qquad\text{for some }\gamma>0.
$$

\begin{cor}[Gapped representatives]\label{cor:class:gapped}
A representation of $\mathfrak B$ is a condensation representation
if and only if, up to factorization, it is the GNS representation
of a state obtained by pulling back the tensor-unit state with
product ancillas along a bounded-spread isomorphism
$\mathfrak B\cong_{\bs}\mathfrak S_\C$ for some unitary fusion
category $\C$. Each such pulled-back state is the unique ground
state of a uniformly bounded finite-range commuting interaction on
$\mathfrak B$, with a spectral gap of one.
\end{cor}

\begin{proof}
The first assertion follows from the surjectivity construction in
Theorem~\ref{thm:class:classification}, injectivity and
Proposition~\ref{prop:class:invariance}. We construct the interaction
on $\mathfrak S_\C$ and transport its terms along the isomorphism.
At site $j$ we write $p_j$ for the projection onto the chosen copy
of the tensor unit with its ancillary vector, and set
$$
 q_j=1-p_j,\qquad h_j=w_jq_j,\qquad
 w_j=1+\frac{1}{1+|j|}.
$$
The commuting terms define a time evolution by
$\operatorname{Ad}(e^{itH_J})$ on each interval $J$, where
$H_J=\sum_{j\in J}h_j$. In the GNS representation $(\pi,H,\Omega)$
of the tensor-unit state with product ancillas, every $\pi(h_j)$
annihilates $\Omega$. Thus the state is invariant and on
$\overline{\pi(\mathfrak S_\C(J))\Omega}$ the canonical implementers
are $e^{it\pi(H_J)}$. These invariant subspaces have dense union,
so the implementers are strongly continuous and the spectrum of
their generator lies in $\{0\}\cup[1,\infty)$. Changing only the
ancillary vector at site $j$ to an orthogonal one gives an eigenvector
of energy $w_j$, and these energies approach one.

We use the variation in the weights to prove uniqueness. Although
a single nontrivial charge need not be removable by a local
observable, we can always move it to a site of lower energy.
Given $j$, we choose $k$ with $w_k<w_j$ and take
$J$ to be the interval joining them. The projection
$$
 r_k=q_k\prod_{\ell\in J\setminus\{k\}}p_\ell
$$
has infinite rank in every simple summand of $\mathfrak S_\C(J)$,
since every simple occurs at site $k$ with infinite multiplicity,
even after removing the chosen tensor-unit vector. Thus there is
a partial isometry $V\in\mathfrak S_\C(J)$ with $V^*V=q_j$ and
$VV^*\le r_k$. For any ground state $\omega$, positivity of the
GNS Hamiltonian gives
$$
 0\le\omega(V^*[H_J,V])
   =w_k\omega(q_j)-\omega(q_jH_J)
   \le(w_k-w_j)\omega(q_j).
$$
Hence $\omega(p_j)=1$ at every site. On each finite interval
the product of these projections is minimal, so this determines
$\omega$ uniquely. Bounded spread preserves a uniform bound on the
interaction range, and the transported terms still commute.
\end{proof}

For pure states $\omega_0,\omega_1$ of $\mathfrak B$ whose GNS
representations are condensation representations, we therefore have
$$
 L_{\pi_{\omega_0}}\cong L_{\pi_{\omega_1}}
 \quad\Longleftrightarrow\quad
 \omega_0=\omega_1\circ\alpha
 \quad\text{for some factorizable }\alpha.
$$
Indeed, once the representations agree, Kadison transitivity
\cite[Theorem~1]{KadisonTransitivity} gives an inner automorphism
matching the two unit vectors, by realizing a self-adjoint logarithm
of a unitary on their span and exponentiating. For a symmetry
inclusion with expectation $E$, this compares the symmetric states
$\omega_i\circ E$ through their restrictions to $\mathfrak B$.
The Hamiltonian in Corollary~\ref{cor:class:gapped} acts on these
symmetric observables. For example, the folded vacuum of
Proposition~\ref{prop:folded-vacuum-gap} belongs to the same class
as a unique gapped ground state, although it cannot itself be such
a ground state for dynamics satisfying \eqref{eq:vacuum-lr}.

\begin{remark}[Correlations and the choice of equivalence]
\label{rem:class:correlations}
On $\Mat(\mathbb Z)$ we can turn a product vector into a Bell pair
at the endpoints of each of a sequence of disjoint finite intervals
of lengths tending to infinity, leaving the interiors unchanged.
We use two-dimensional subspaces at the endpoints. Conjugation by
these gates defines an automorphism since only finitely many gates
meet any finite interval. It is factorizable, since we can absorb
those finitely many gates into the inner automorphism in
\eqref{eq:class:factorization}. Both representations therefore
condense the tensor unit.

This example also shows why we allow factorization without a
uniform approximation requirement. Suppose we required in addition
that for every $\epsilon>0$ there be an $r$ such that for every
finite interval $I$, the image of the unit ball of $\mathfrak B(I)$
under the automorphism and its inverse lies within $\epsilon$ of
the unit ball of $\mathfrak B(I^{+r})$.
In a product representation, connected correlations of unit-ball
observables tend to zero uniformly as the distance between their
intervals tends to infinity, for every vector state. Indeed, a
vector can be approximated by one differing from the product vector
only on a fixed finite interval. For the approximant, correlations
vanish once the separation exceeds the diameter of that interval.
Uniform approximation of both observables within a fixed enlargement
preserves this decay. But the two endpoint spin observables of each
Bell pair have connected correlation one at arbitrarily large
separation. Thus this additional condition would distinguish
two states in the same universality class, even after adjoining
pure product ancillas.
\end{remark}

\section{Rational conformal field theories}
\label{sec:recognition}

\subsection{Rational conformal nets}

We now turn to chiral conformal nets. Let $\text{Int}(S^1)$ be the set of nonempty, nondense, open connected
intervals of $S^1$.  For $I\in\text{Int}(S^1)$, let $I'$ be the
interior of $S^1\setminus I$, and let
$$
 \operatorname{Diff}_+(I)
 =\{g\in\operatorname{Diff}_+(S^1):g|_{I'}=\operatorname{id}_{I'}\}.
$$

\noindent The subscript $+$ indicates that our diffeomorphisms are orientation preserving. Our definition of conformal net follows \cite[Section~2]{MTW}.

\begin{defn}
A \emph{conformal net} on $S^1$ consists of a separable Hilbert space
$\mathcal H_0$, an assignment
$$
 I\longmapsto\N(I)\subset B(\mathcal H_0),\qquad I\in\text{Int}(S^1),
$$
of von Neumann algebras, a strongly continuous projective unitary
representation $U_\N$ of $\operatorname{Diff}_+(S^1)$, equipped with
its $C^\infty$-topology, and a unit vector
$\Omega\in\mathcal H_0$, satisfying:
\begin{enumerate}[label=\textup{(\roman*)}]
\item (Isotony): $I_1\subset I_2$ implies
      $\N(I_1)\subset\N(I_2)$;
\item (Locality): $I_1\cap I_2=\varnothing$ implies
      $\N(I_1)\subset\N(I_2)'$;
\item (Diffeomorphism covariance):
      $\operatorname{Ad}U_\N(g)(\N(I))=\N(gI)$ for
      $g\in\operatorname{Diff}_+(S^1)$;
\item (Locality of the diffeomorphism action):
      $\operatorname{Ad}U_\N(g)(x)=x$ for
      $g\in\operatorname{Diff}_+(I)$ and $x\in\N(I')$;
\item (Vacuum): the restriction of $U_\N$ to
      $\Mob\cong\operatorname{PSL}(2,\mathbb R)$ admits a strongly
      continuous unitary lift, again denoted $U_\N$, whose invariant
      subspace is $\mathbb C\Omega$;
\item (Positive energy): the generator $L_0$ of the rotation
      subgroup in this lift has nonnegative spectrum;
\item (Cyclicity): $\Omega$ is cyclic for
      $\bigvee_{I\in\text{Int}(S^1)}\N(I)$.
\end{enumerate}
\end{defn}

We write $[M:N]$ for the minimal Jones index of a subfactor $N\subseteq M$
\cite[Section~2.1]{BKL}.
For $I_1,I_2\in\text{Int}(S^1)$ with disjoint closures, let $I_3,I_4$
be the components of the interior of their complement. The $\mu$-index of the net is the quantity
$$
 \mu_\N=
 \bigl[(\N(I_3)\vee\N(I_4))':
       \N(I_1)\vee\N(I_2)\bigr].
$$
An orientation-preserving diffeomorphism can carry any such pair
of intervals to any other, respecting their cyclic order. Covariance
therefore makes the index independent of the chosen pair.
We call $\N$ \emph{completely rational}, or simply \emph{rational},
if $\mu_\N<\infty$.

We assume throughout that our conformal nets are nontrivial. The axioms
above imply several structural properties that are sometimes included
as separate hypotheses. For example, M\"obius covariance implies the Reeh--Schlieder property,
Haag duality, the Bisognano--Wichmann property, irreducibility,
factoriality, and additivity; see \cite[Section~2]{MTW}.
Diffeomorphism covariance implies the \emph{split property}: the inclusion
$\N(I_1)\subset\N(I_2)$ has an intermediate type I factor whenever
$\overline{I_1}\subset I_2$, by \cite[Theorem~5.4]{MTW}.
If $\mu_\N<\infty$, \cite[Theorem~5.3]{LX} then gives
\emph{strong additivity}: $\N(I_1)\vee\N(I_2)=\N(I)$ whenever
$I_1,I_2$ are obtained by removing one interior point from $I$.
Thus finite $\mu$-index gives the usual three conditions for complete
rationality: split, strong additivity, and finite $\mu$-index.

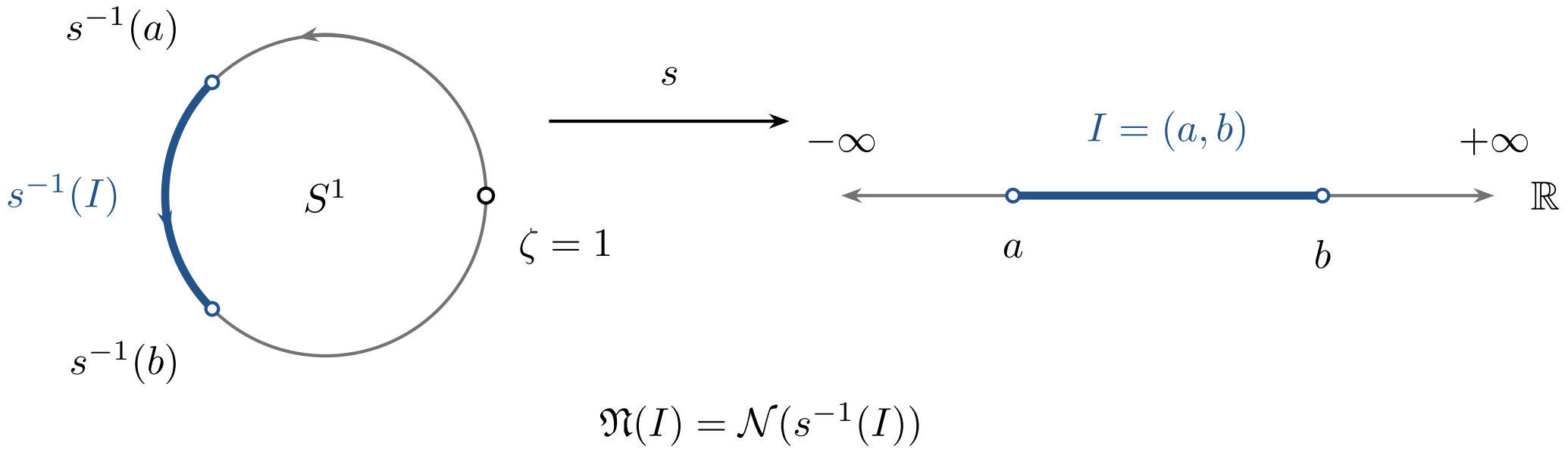
\begin{figure}[!htbp]
\centering
\begin{tikzpicture}[font=\small,line width=.8pt,
  >={Stealth[length=1.8mm,width=1.3mm]}]
  \draw[black!55] (0,0) circle (1.4);
  \node at (0,0) {$S^1$};
  \draw[->,black!55] (65:1.4)
    arc[start angle=65,end angle=100,radius=1.4];
  \draw[fill=white] (1.4,0) circle (.065);
  \node[below right=4pt] at (1.4,0) {$\zeta=1$};

  \draw[netblue,line width=2pt] (135:1.4)
    arc[start angle=135,end angle=225,radius=1.4];
  \draw[->,netblue,line width=1pt] (170:1.4)
    arc[start angle=170,end angle=193,radius=1.4];
  \foreach \ang in {135,225}
    \draw[netblue,fill=white] (\ang:1.4) circle (.055);
  \node[above left=4pt] at (135:1.4) {$s^{-1}(a)$};
  \node[below left=4pt] at (225:1.4) {$s^{-1}(b)$};
  \node[anchor=east,netblue] at (-1.65,0) {$s^{-1}(I)$};

  \draw[->] (1.95,.65)--(4.05,.65);
  \node[above=5pt] at (3,.65) {$s$};

  \draw[<->,black!55] (4.5,0)--(10.2,0);
  \node[above=6pt] at (4.5,0) {$-\infty$};
  \node[above=6pt] at (10.2,0) {$+\infty$};
  \node[right=5pt] at (10.2,0) {$\mathbb R$};
  \draw[netblue,line width=2pt] (6,0)--(8.7,0);
  \foreach \x in {6,8.7}
    \draw[netblue,fill=white] (\x,0) circle (.055);
  \node[below=7pt] at (6,0) {$a$};
  \node[below=7pt] at (8.7,0) {$b$};
  \node[above=7pt,netblue] at (7.35,0) {$I=(a,b)$};
  \node at (3.8,-2)
    {$\mathfrak N(I)=\N(s^{-1}(I))$};
\end{tikzpicture}
\caption{Passing from the circle net to the real-space net.
The coordinate $s$ sends the open arc $s^{-1}(I)$ to the bounded
open interval $I$, retaining its local algebra.  The two ends of
$\mathbb R$ correspond to approaching the removed point $\zeta$
from opposite sides of the circle.}
\label{fig:circle-real-space-net}
\end{figure}

We choose $\zeta\in S^1$, rotate the circle so that $\zeta=1$, and
choose an orientation-preserving conformal (M\"obius) coordinate
$s:S^1\setminus\{\zeta\}\to\mathbb R$.  The associated real-line net is
denoted $\mathfrak N$. Its quasi-local C$^*$-algebra is the norm closure of the
bounded-interval algebras, with geometric local structure
$$
 \mathfrak N(I):=\N(s^{-1}(I)).
$$
Figure~\ref{fig:circle-real-space-net} shows the two ends of the
line approaching the puncture from opposite sides. We apply the
lattice theory to $\Disc(\mathfrak N)$ using \eqref{eq:discretization}.
We retain the notation $\mathfrak N(I)$ for open real intervals
in the geometric arguments below.

\FloatBarrier

The choices of puncture and coordinate do not affect the real-line
net up to a bounded-spread isomorphism of spread zero.  Indeed, for two such coordinates $s_1,s_2$, the map
$g=s_2^{-1}s_1$ extends to a M\"obius transformation of $S^1$.
Writing $\mathfrak N_i(I)=\N(s_i^{-1}(I))$, covariance gives
$$
 \operatorname{Ad}U_\N(g)\bigl(\mathfrak N_1(I)\bigr)
 =\N(g s_1^{-1}(I))
 =\mathfrak N_2(I).
$$
Thus covariance compensates for the coordinate change while
preserving the real interval label $I$.

\begin{defn}
Let $\Rep(\N)$ be the category of locally normal representations of
the circle net on separable Hilbert spaces.  An object is a compatible
family of normal unital representations
$$
 \pi_I:\N(I)\longrightarrow B(\mathcal H_\pi),
 \qquad I\in\text{Int}(S^1),
 \qquad \pi_J|_{\N(I)}=\pi_I\quad(I\subset J).
$$
Morphisms $T:\pi\to\sigma$ are bounded operators satisfying
$T\pi_I(a)=\sigma_I(a)T$ for every $I$ and $a\in\N(I)$.
For rational $\N$, we write $\Rep_{\mathrm{fin}}(\N)$ for the full
subcategory of finite direct sums of irreducible representations.
\end{defn}

\medskip

To define fusion, we use the following realization of these
representations.  A locally normal endomorphism
$\rho:\mathfrak N\to\mathfrak N$ is \emph{localized} in a bounded
interval $I$ if $\rho(a)=a$ for $a\in\mathfrak N(I^c)$.  It is
\emph{transportable} if, for every bounded interval $J$, there is a
unitary $u\in\mathfrak N$ such that $\operatorname{Ad}(u)\circ\rho$
is localized in $J$.
Given a nonzero $\pi\in\Rep(\N)$, we can choose a unitary
$V:\mathcal H_\pi\to\mathcal H_0$ identifying its restriction to the
complementary circle interval $(s^{-1}(I))'$ with the vacuum representation.
Such a $V$ exists because the local algebras are type III factors
and the representation spaces are separable.  Writing $\pi$ also
for the induced representation of $\mathfrak N$, we set
$$
 \rho(a)=V\pi(a)V^*,\qquad a\in\mathfrak N.
$$
Haag duality implies that $\rho(\mathfrak N)\subseteq\mathfrak N$;
it is localized in $I$, and making this choice for other intervals
gives transportability.  Conversely, every such endomorphism extends
to a representation of the circle net.  Adjoining a zero object gives
an equivalence with $\Rep(\N)$; see \cite[Appendix~B, Proposition~50
and Corollary~51]{KLM}.
We write $\Sect(\mathfrak N)$ for this W$^*$-category of locally normal,
localized transportable endomorphisms, with the zero object adjoined.

In this realization, sector fusion is
$$
 \rho\otimes\sigma:=\rho\circ\sigma,
 \qquad \mathbf 1:=\operatorname{id}_{\mathfrak N}.
$$
Thus we compose endomorphisms of a common algebra, not the original
representations on different Hilbert spaces.  Intertwiners are
$t\in\mathfrak N$ satisfying $t\rho(a)=\rho'(a)t$, and their tensor
product is $t\otimes v=t\rho(v)=\rho'(v)t$ for
$t:\rho\to\rho'$ and $v:\sigma\to\sigma'$.
We fix the braiding convention as follows.
If $u:\sigma\to\sigma_R$ transports $\sigma$ to the right of
$\rho$ in an oriented punctured-circle coordinate, we set
\begin{equation}\label{eq:sector-braiding-convention}
 \varepsilon^R_{\rho,\sigma}=u^*\rho(u):
 \rho\sigma\longrightarrow\sigma\rho,
 \qquad
 c_{\rho,\sigma}=(\varepsilon^R_{\sigma,\rho})^{-1}.
\end{equation}
Transportability and locality give independence of the transporter
and the braiding identities; see
\cite[Sections~3--5 and Appendix~B]{KLM}.  In particular,
$\varepsilon^R_{\rho,\sigma}=1$ when $\sigma$ is already localized
to the right of $\rho$.

\noindent\textbf{Warning on braiding conventions.}
Our braiding $c$ is the reverse of the right-transport braiding
$\varepsilon^R$ commonly used in the conformal-net literature.
All sector categories below use $c$.  This choice makes the
comparison with our left-twisted DHR bimodules a braided equivalence,
as proved in Proposition~\ref{prop:ordinary-chain}.

By \cite[Theorem~33 and Corollaries~37 and~39]{KLM}, complete rationality
implies that
\begin{equation}\label{eq:C}
 \C:=\Rep_{\mathrm{fin}}(\N)
\end{equation}
is a unitary modular tensor category.  There are two versions of sector
theory in use here.  We write $\DHR$ for the quasi-local bimodule
category defined above and $\Rep(\N)$ for representations of the
conformal net.  Proposition~\ref{prop:ordinary-chain} identifies them as braided
categories with the convention above. For left-twisted bimodules,
fusion corresponds to composing endomorphisms in reverse order.
Appendix~\ref{app:chiral-chain} gives the tensorator for this comparison.

\subsection{Chiral quasi-local algebras from bimodules}

We fix the real-space algebra $\mathfrak N$ of a completely rational
conformal net and use its discretization \eqref{eq:discretization}.

\begin{prop}\label{prop:ordinary-chain}
There is a hyperfinite type $\mathrm{III}_1$ factor $R$ and an object
$H\in\Bim(R)$ such that
$$
 \Disc(\mathfrak N)\cong_{\bs}\mathfrak A(\Bim(R),H)
$$
with spread zero.  Moreover:
\begin{enumerate}[label=\textup{(\roman*)}]
     
\item $\Disc(\mathfrak N)$ is stable, i.e.
$$
 \Disc(\mathfrak N)
 \cong_{\bs}\Disc(\mathfrak N)\otimes\Mat(\mathbb Z),
$$
with spread zero.
\item There is a normal braided unitary equivalence
\begin{equation}\label{eq:DHR-equivalence}
 \DHR(\Disc(\mathfrak N))
 \simeq\Sect(\mathfrak N)
 \simeq\Rep(\N)
 \simeq\Hilb(\C).
\end{equation}
Under this equivalence the dualizable DHR bimodules correspond
to the objects of $\C$.
\end{enumerate}
\end{prop}

The proof is given in Appendix~\ref{app:chiral-chain}, where we also
establish algebraic Haag duality. The conformal split property gives
local splitness after discretization: lattice intervals at distance
greater than one correspond to real intervals with disjoint closures.
Thus $\Disc(\mathfrak N)$ is rational with modular category $\C$.
In fact it is completely rational in the sense of
Definition~\ref{def:completely-rational-quasi-local}. Adjacent lattice
intervals correspond to open intervals with a common endpoint, so
strong additivity passes to the discretization, and $I\Subset J$
gives a pair of real intervals to which the conformal split property
applies. By circle Haag duality, the algebra of $J$ is the commutant
of the algebra of its complementary arc. Thus
\eqref{eq:vacuum-two-interval} is precisely the two-interval
inclusion for the arcs corresponding to $J_-$ and $J_+$, of index
$\mu_\N$.

\subsection{Rationally transparent CFT symmetries}\label{subsec:rationally-transparent}

We fix the completely rational chiral net $\N$ and write $\mathfrak N$
for its real-space quasi-local algebra.  Its left--right product is
$\mathfrak N_{\mathrm{ch}}=\mathfrak N\otimes\mathfrak N^{\op}$.

We can use reflection to realize the opposite chiral algebra geometrically.
Let $\mathfrak N^{\mathrm{ref}}(I)=\mathfrak N(-I)$, and let $J_{\mathrm R}$ be the
vacuum modular conjugation for the right half-line algebra.
In the vacuum representation, the PCT theorem shows that $J_{\mathrm R}$
implements the reflection $x\mapsto-x$ on local algebras
\cite[Proposition~1.1(b)]{GuidoLongoSpinStatistics}.
It gives a locally normal $*$-isomorphism
$$
 \kappa:(\mathfrak N)^{\op}\longrightarrow\mathfrak N^{\mathrm{ref}},
 \qquad \kappa(a^{\op})=J_{\mathrm R}a^*J_{\mathrm R},
 \qquad \kappa((\mathfrak N(I))^{\op})=\mathfrak N(-I);
$$
see \cite[Theorem~6.2.3 and Remark~6.2.4]{LongoNotes}.
Thus $\kappa$ has spread zero for the reflected indexing.
Reflection reverses the order of separated localizing bases, so its
DHR braiding is $b^{\mathrm{ref}}_{X,Y}=b_{Y,X}^{-1}$.  Hence
Proposition~\ref{prop:ordinary-chain} gives
\begin{equation}\label{eq:opposite-chiral-DHR}
 \DHR((\mathfrak N)^{\op})\simeq\Hilb(\C^{\mathrm{rev}}).
\end{equation}

To build a full CFT, we choose a Lagrangian Q-system
$Q\in\C\boxt\C^{\mathrm{rev}}$.  We first describe the extension on
Minkowski space and then restrict to a time slice. We use null coordinates $u=x+t$ and $v=x-t$ on Minkowski space, and
write
$$
 O(I_u,I_v)=\{(t,x):x+t\in I_u,\ x-t\in I_v\}
$$
for the double cone determined by $I_u,I_v\in\text{Int}(\mathbb R)$.
The chiral product net is
$$
 \mathcal N_{\mathrm{ch}}\bigl(O(I_u,I_v)\bigr)
 =\mathfrak N(I_u)\,\overline\otimes\,\mathfrak N(I_v)^{\op}.
$$
Under $1\otimes\kappa$, this algebra becomes
$\mathfrak N(I_u)\,\overline\otimes\,\mathfrak N(-I_v)$.
The coordinates $u=x+t$ and $-v=t-x$ are the two
future-oriented null coordinates, so this is the usual chiral
product construction of \cite[Section~6.3]{BKL}.
With the spacelike braiding compatible with our chiral convention,
its product sector category is $\C\boxt\C^{\mathrm{rev}}$.
Here we mean the finite-statistics DHR sectors localized in double
cones of the spacetime net.

The extension correspondence gives a local two-dimensional conformal
net, or \emph{full CFT}, in the sense of
\cite[Definition~6.3 and Section~6.3]{BKL}:
$$
 \mathcal N_{\mathrm{ch}}\subset\mathcal F_Q,\qquad
 [\mathcal F_Q(O):\mathcal N_{\mathrm{ch}}(O)]=d(Q)=\operatorname{Dim}(\C).
$$
These give all maximal local irreducible extensions of
$\mathcal N_{\mathrm{ch}}$, by \cite[Propositions~6.6 and~6.7]{BKL}.
We call them \emph{non-heterotic rational full CFTs based on $\N$}:
the specified left and right chiral theories are opposite copies of
the same net, but the full extension need not be diagonal (cf.
\cite[Section~5.1]{SFW}).  Here the common chiral subnet is part of the
presentation, but the extension may have larger chiral subnets. Thus
$\mathcal N_{\mathrm{ch}}$ need not be the maximal chiral--antichiral subtheory.

\begin{figure}[htbp]
\centering
\begin{tikzpicture}[font=\small,scale=.88]
 \begin{scope}
  \fill[netblue!7] (1,1) rectangle (4,4);
  \draw[->] (-.2,0)--(4.8,0) node[right] {$u$};
  \draw[->] (0,-.2)--(0,4.7) node[above] {$v$};
  \draw[dashed] (1,0)--(1,4) (4,0)--(4,4)
                (0,1)--(4,1) (0,4)--(4,4);
  \draw[thick] (1,1) rectangle (4,4);
  \draw[netblue,very thick] (1,1)--(4,4);
  \draw[netblue,very thick] (1,0)--(4,0);
  \draw[netblue,very thick] (0,1)--(0,4);
  \node[below] at (1,0) {$a$};
  \node[below] at (4,0) {$b$};
  \node[left] at (0,1) {$a$};
  \node[left] at (0,4) {$b$};
  \node at (2.7,1.55) {$I\times I$};
  \node[above,rotate=45] at (2.5,2.5) {$t=0$};
  \node[below] at (2.5,-.35) {$I_u=I$};
  \node[rotate=90] at (-.65,2.5) {$I_v=I$};
 \end{scope}
 \node at (5.5,2.3) {$\longleftrightarrow$};
 \begin{scope}[xshift=6.4cm,yshift=2.3cm]
  \fill[netblue!7] (.4,0)--(2.2,1.8)--(4,0)--(2.2,-1.8)--cycle;
  \draw[->] (-.15,0)--(4.8,0) node[right] {$x$};
  \draw[->] (0,-2.25)--(0,2.3) node[above] {$t$};
  \draw[thick] (.4,0)--(2.2,1.8)--(4,0)--(2.2,-1.8)--cycle;
  \draw[netblue,very thick] (.4,0)--(4,0);
  \foreach \x in {.4,4}
    \draw[fill=white] (\x,0) circle (.055);
  \node[below=5pt] at (.4,0) {$a$};
  \node[below=5pt] at (4,0) {$b$};
  \node[below,netblue] at (2.2,0) {$I\quad(t=0)$};
  \node at (2.2,.55) {$D(I)$};
  \node[above,rotate=45] at (1.25,.9) {$v=a$};
  \node[above,rotate=-45] at (3.15,.9) {$u=b$};
  \node[below,rotate=-45] at (1.25,-.9) {$u=a$};
  \node[below,rotate=45] at (3.15,-.9) {$v=b$};
 \end{scope}
\end{tikzpicture}
\caption{The same double cone in null coordinates (left) and Minkowski
coordinates (right), with $u=x+t$, $v=x-t$.  The highlighted
diagonal $u=v$ becomes the spatial interval $I=(a,b)$.  The two
null intervals label the chiral factors of $\mathfrak N_{\mathrm{ch}}(I)$;
their extension by $Q$ is $\mathfrak F_Q(I)$.}
\label{fig:time-slice}
\end{figure}
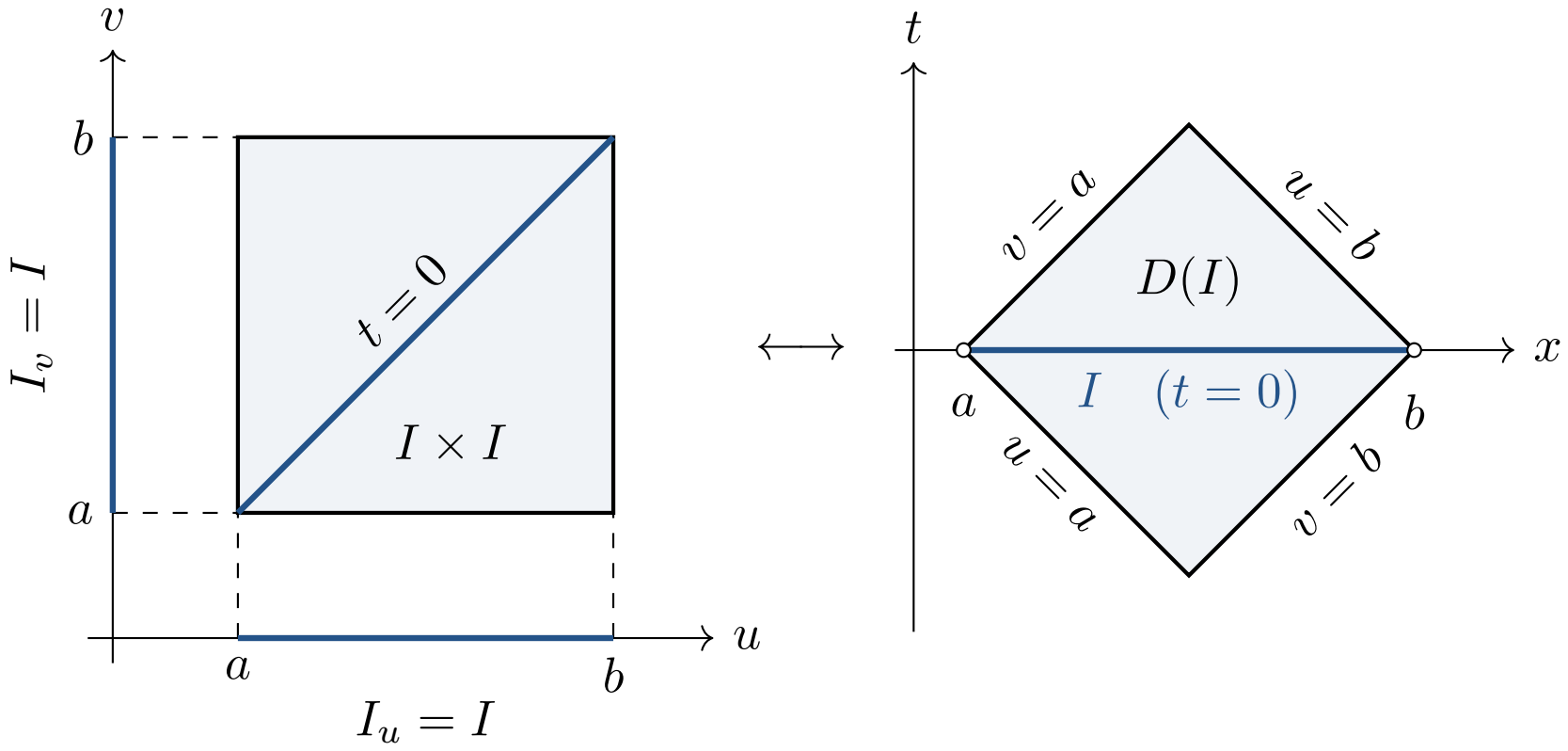

For $I=(a,b)$, its causal diamond is
$$
 D(I):=O(I,I)
 =\{(t,x):a+|t|<x<b-|t|\}.
$$
It meets the time slice $t=0$ in exactly $I$, and both of its null
coordinate intervals are $I$, as shown in
Figure~\ref{fig:time-slice}.  Thus the time-slice nets are defined as
\begin{equation}\label{eq:product-net}
 \mathfrak N_{\mathrm{ch}}(I)
 :=\mathcal N_{\mathrm{ch}}(D(I))
 =\mathfrak N(I)\,\overline\otimes\,\mathfrak N(I)^{\op},
\end{equation}
\begin{equation}\label{eq:general-full-time-slice}
 \mathfrak F_Q(I):=\mathcal F_Q(D(I)),\qquad
 \mathfrak N_{\mathrm{ch}}\subset\mathfrak F_Q
 =\mathfrak N_{\mathrm{ch}}\rtimes Q,
\end{equation}
where the quasi-local algebras are the norm closures of the respective
local unions, and $\rtimes Q$ denotes the Q-system extension.
Spacelike locality gives locality of these interval nets.  This is the
time-slice construction of \cite[Section~8]{JST}; our unnormalized null
coordinates avoid rescaling the spatial interval.  Here we use the vacuum representation of the full CFT.
In Section~\ref{subsec:folded-vacuum} we will also represent the
chiral product on the vacuum Hilbert space of the single chiral net $\N$.

The same time-slice construction applies to any connected commutative
Q-system.  The following translates standard Q-system reconstruction
\cite[Sections~5.2.1--5.2.2]{BKLRBook} into our time-slice definitions,
including the comparison with DHR bimodules.

\begin{lem}[Rationality of the chiral product]\label{lem:conformal-product-sectors}
The discretized chiral product $\Disc(\mathfrak N_{\mathrm{ch}})$
is simple and stable, has algebraic Haag duality, and admits a
normal braided unitary equivalence
\begin{equation}\label{eq:product-full-DHR}
 j:\Hilb(\C\boxt\C^{\mathrm{rev}})
       \xrightarrow{\simeq}\DHR(\Disc(\mathfrak N_{\mathrm{ch}}))
\end{equation}
extending the external product of chiral sectors. In particular,
it is completely rational in the sense of
Definition~\ref{def:completely-rational-quasi-local}, with modular category
$\C\boxt\C^{\mathrm{rev}}$.
\end{lem}

\begin{proof}
In the product vacuum representation the exterior algebra generates
the spatial product of the chiral complement algebras. Its
commutant is $\mathfrak N_{\mathrm{ch}}(I)$ by
\eqref{eq:continuum-algebraic-Haag}. For a lattice interval
$[m,n]$, we take $I=(m,n+1)$; cofinality in the complementary
half-lines gives the same exterior algebra. This proves algebraic
Haag duality. Tensoring the stabilization of
Proposition~\ref{prop:ordinary-chain} with the opposite factor
gives stability. The local spatial products are type III factors,
hence simple as C$^*$-algebras, and their norm inductive limit is simple.

The comparison with localized transportable endomorphisms in
Appendix~\ref{app:chiral-chain}, including its intertwiner comparison
and tensorator, applies to the product net: the algebraic Haag
duality and type III local algebras just established give the
one-element projective bases used there, and compactly supported
diffeomorphisms act by local unitaries on both factors, giving
transportability into every bounded real interval.

The real-line product net is completely rational with modular PCT
in the sense of \cite[Section~3]{KLM}: Haag duality, strong additivity,
splitness and modular PCT pass to the product and opposite nets,
and its two-interval index is $\mu_\N^2$. As explained after
Proposition~\ref{prop:ordinary-chain}, these properties give local
splitness, strong additivity and local type~I interpolation after
discretization, and \eqref{eq:vacuum-two-interval} has index
$\mu_\N^2$ in the product vacuum.
By \cite[Lemma~27 and Corollary~28]{KLM}, its irreducible
finite-dimensional sectors are precisely the external products.
Corollary~39 of \cite{KLM} says that every sector is a direct sum
of these, so on separable Hilbert spaces the full category is their
separable Hilbert-space completion. The product braiding is
$c_{X,X'}\boxt c_{Y',Y}^{-1}$, as in
\cite[Section~6.3]{BKL} and \eqref{eq:opposite-chiral-DHR}.
Passing to separable multiplicities gives the normal braided
unitary equivalence \eqref{eq:product-full-DHR}.
\end{proof}

For a connected commutative Q-system
$Q\in\C\boxt\C^{\mathrm{rev}}$, Q-system reconstruction
\cite[Theorem~4.9]{LR}
\cite[Theorem~3.11, Lemma~3.13, and Section~5.2.1]{BKLRBook}
gives the time-slice extension
$\mathfrak N_{\mathrm{ch}}\subseteq\mathfrak F_Q$, with inclusion
Q-system $j(Q)$, including its unit and multiplication
\cite[Section~6.1]{BKL}. Its canonical expectation $E_Q$ is locally
normal and preserves local algebras. The uniform bound
$E_Q\geq d(Q)^{-1}\operatorname{id}$ extends it faithfully to the
quasi-local algebra. We set $\lambda=d(Q)$. Reconstruction localized
in $I$ supplies an isometry $v_I\in\mathfrak F_Q(I)$ and
$q_I=\sqrt\lambda\,v_I^*$ such that
\begin{equation}\label{eq:cft-localized-basis}
 b=q_I E_Q(q_I^*b)\quad(b\in\mathfrak F_Q),
 \qquad q_Iq_I^*=\lambda1.
\end{equation}
Indeed, the same $v_I$ is used in every larger interval
\cite[Corollary~4.3, equations~(4.1)--(4.3)]{LR}, so the basis
identity extends from the local union by continuity. Thus $E_Q$
has Watatani index $d(Q)$ and a projective basis in every interval.

For $a\in\mathfrak F_Q\cap\mathfrak N_{\mathrm{ch}}(I^c)'$,
bimodularity and the base's algebraic Haag duality put
$E_Q(q_I^*a)$ in $\mathfrak N_{\mathrm{ch}}(I)$; the basis identity
then gives $a\in\mathfrak F_Q(I)$. Consequently
\begin{equation}\label{eq:cft-relative-duality}
 \mathfrak F_Q(I)=\mathfrak F_Q\cap\mathfrak N_{\mathrm{ch}}(I^c)',
 \qquad
 \mathfrak N_{\mathrm{ch}}\cap\mathfrak F_Q(I)
 =\mathfrak N_{\mathrm{ch}}(I).
\end{equation}
The second equality follows from preservation of local algebras by
$E_Q$. The first, together with local irreducibility, gives global
irreducibility. For $J=[m,n]$ and $I=(m,n+1)$, cofinality in the
complementary half-lines gives
$\Disc(\mathfrak N_{\mathrm{ch}})(J^c)=\mathfrak N_{\mathrm{ch}}(I^c)$.
Thus discretization gives a local extension in our sense, with
these same canonical interval algebras and inclusion Q-system $j(Q)$.

By Lemma~\ref{lem:conformal-product-sectors}, a Lagrangian $Q$
makes $\mathfrak N_{\mathrm{ch}}\subseteq\mathfrak F_Q$ a symmetry
inclusion in the sense of Definition~\ref{def:symmetry}, with
symmetry category $(\C\boxt\C^{\mathrm{rev}})_Q$.

For a fixed full CFT presentation, we abbreviate
$\mathfrak F=\mathfrak F_Q$.

\begin{defn}\label{def:rationally-transparent}
We call $\mathfrak N_{\mathrm{ch}}\subseteq\mathfrak F$ the
\emph{full chiral symmetry inclusion} associated with $(\N,Q)$.
A symmetry inclusion
$\mathfrak P\subseteq\mathfrak F$ is
\emph{rationally transparent} if there exists a completely rational
chiral net $\N$ for which $\mathfrak F$ has a full CFT
presentation as above and whose chiral product
$\mathfrak N_{\mathrm{ch}}=\mathfrak N\otimes(\mathfrak N)^{\op}$ satisfies
\begin{equation}\label{eq:intermediate-CFT-inclusion}
 \mathfrak N_{\mathrm{ch}}(I)
 \subseteq\mathfrak P(I)
 \subseteq\mathfrak F(I)
 \qquad(I\in\text{Int}(\mathbb R)),
\end{equation}
with the induced local algebras
$\mathfrak P(I)
=\mathfrak P\cap\mathfrak F(I)$.
\end{defn}

In the above definition, the chiral product need not be maximal.  Only the existence of such a
common chiral net is required; its choice, and hence the presentation
$(\N,Q)$, is not part of the data of the symmetry inclusion. The full chiral inclusion describes the largest symmetry in this
presentation: its symmetric observable algebra is minimal among
those containing $\mathfrak N_{\mathrm{ch}}$. 
This inclusion specializes the defect picture of
Section~\ref{subsec:symmetry-inclusions} and
Figure~\ref{fig:defect-soliton}: a symmetry defect is a topological
line separating two copies of the full CFT, transparent to the
chiral observables \cite[Sections~1 and~2.2]{FFRSDuality}.
Its time-slice realization is the solitonic correspondence defined
by \eqref{eq:solitonic-symmetry-localization}; the containment
$\mathfrak N_{\mathrm{ch}}\subseteq\mathfrak P$ gives chiral
transparency. In this type III setting, the relative duality
\eqref{eq:cft-relative-duality} and the one-element-basis argument
in Appendix~\ref{app:chiral-chain} also give solitonic endomorphism
representatives.

\FloatBarrier

\subsection{The folded vacuum representation}\label{subsec:folded-vacuum}

We apply the recognition theorem to the chiral product
$\mathfrak N_{\mathrm{ch}}=\mathfrak N\otimes\mathfrak N^{\op}$.
The folded vacuum representation of
\cite[proof of Theorem~8.4]{JST} turns its half-lines into single
circle intervals. We will show that this is a condensation representation.

We begin with the canonical Longo--Rehren Q-system
\begin{equation}\label{eq:LR-Q-system}
 L=\bigoplus_{X\in\Irr(\C)}X\boxt\overline X
 \quad\text{in }\C\boxt\C^{\mathrm{rev}}.
\end{equation}
With the multiplication of \cite[Definition~4.1]{BKL}, it is
commutative \cite[Proposition~4.3]{BKL}.  It is connected because the
tensor unit occurs with multiplicity one in
$\bigoplus_X X\boxt\overline X$, and it is Lagrangian since
$d(L)=\operatorname{Dim}(\C)$.
This gives the full diagonal CFT.  For the following construction,
we write $\mathcal F:=\mathcal F_L$ and denote its time-slice
algebra by $\mathfrak F$, so
\begin{equation}\label{eq:full-time-slice}
 \mathfrak N_{\mathrm{ch}}\subset\mathfrak F
 =\mathfrak N_{\mathrm{ch}}\rtimes L.
\end{equation}
We will represent this inclusion on the chiral vacuum Hilbert space,
using the discretization convention \eqref{eq:discretization}.
Let $I_+$ be the upper semicircle and let
$$
 \beta=\sqrt{\,\cdot\,}\circ s^{-1}:\mathbb R\longrightarrow I_+
$$
be the branch of the square root with range in $I_+$.
The construction in \cite[proof of Theorem~8.4]{JST} gives
compatible normal isomorphisms
$\gamma_I:\mathfrak N(I)\to\N(\beta(I))$, hence an isomorphism
\begin{equation}\label{eq:gamma-global}
 \gamma:\mathfrak N\xrightarrow{\cong}
 C^*\!\left(\bigcup_{K\Subset I_+}\N(K)\right)
 =:\N^{\mathrm{ql}}(I_+).
\end{equation}
It uses locally implemented diffeomorphisms on each bounded
interval; no single circle diffeomorphism realizes $\beta$ globally.

Let $r(z)=\overline z$, and let $\mathsf J_+$ be the modular
conjugation of $(\N(I_+),\Omega)$.  We distinguish this from
$J_{\mathrm R}$ above, since the interval is now $I_+$.
The Bisognano--Wichmann and PCT theorems for conformal nets
\cite[Theorem~6.2.3 and Remark~6.2.4]{LongoNotes} give
$$
 \mathsf J_+\N(K)\mathsf J_+=\N(rK),\qquad K\Subset I_+.
$$
For a bounded interval $I\Subset\mathbb R$, we define
\begin{equation}\label{eq:folded-representation}
 \pi_I(x\otimes y^{\op})
 =\gamma_I(x)\mathsf J_+\gamma_I(y)^*\mathsf J_+.
\end{equation}
As in the cited construction, splitness for the separated arcs
$\beta(I)$ and $r\beta(I)$ makes these maps faithful and normal.
They assemble into the \emph{folded vacuum representation}
\begin{equation}\label{eq:pi}
 \pi:\mathfrak N_{\mathrm{ch}}\longrightarrow B(\mathcal H_0).
\end{equation}

For $L_a=(-\infty,a)$, we set
$$
 \xi=\lim_{x\to-\infty}\beta(x)=1,
 \qquad \eta=\lim_{x\to+\infty}\beta(x)=-1,
 \qquad
 \Lambda_a=\beta(L_a)\cup\{\xi\}\cup r\beta(L_a).
$$
Thus $\Lambda_a$ is the open circle interval with endpoints
$\beta(a)$ and $r\beta(a)$ which contains $\xi$.  Strong additivity
at the common endpoint $\xi$ gives
\begin{equation}\label{eq:folded-halfline}
 M_a:=\pi\bigl(\mathfrak N_{\mathrm{ch}}(L_a)\bigr)''
 =\N(\beta(L_a))\vee\N(r\beta(L_a))
 =\N(\Lambda_a).
\end{equation}
Thus the folded representation takes the real half-line $L_a$ to
the vacuum algebra of the single circle interval $\Lambda_a$.
For $k\in\mathbb Z$, \eqref{eq:discretization} gives the cut convention
\begin{equation}\label{eq:folded-lattice-cut}
 M_{k+1}=\pi\bigl(\Disc(\mathfrak N_{\mathrm{ch}})
 (\mathbb Z_{\le k})\bigr)''.
\end{equation}
Each $M_a$ is a hyperfinite type $\mathrm{III}_1$ factor
\cite[Proposition~6.2.9 and Corollary~7.3.2]{LongoNotes}.

\begin{figure}[!htbp]
\centering
\begin{tikzpicture}[font=\small,line width=.8pt,
  >={Stealth[length=1.8mm,width=1.3mm]}]
 \node at (0,2.9) {(a) Real-line regions};
 \draw[->,black!45] (0,-1.9)--(0,1.9);
 \draw[netblue,line width=2pt] (0,-1.9)--(0,-.65);
 \draw[netorange,line width=2pt] (0,-.65)--(0,.65);
 \draw[->,netblue,line width=1pt] (0,-1.45)--(0,-1.05);
 \draw[->,netorange,line width=1pt] (0,-.2)--(0,.2);
 \draw[fill=white] (0,-.65) circle (.055);
 \draw[fill=white] (0,.65) circle (.055);
 \node[right=7pt] at (0,-.65) {$a$};
 \node[right=7pt] at (0,.65) {$b$};
 \node at (0,-2.15) {$-\infty$};
 \node at (0,2.15) {$+\infty$};
 \node[right=7pt] at (0,1.65) {$x$};
 \node[left=9pt,netblue] at (0,-1.25) {$L_a$};
 \node[left=9pt,netorange] at (0,0) {$(a,b)$};
 \node at (0,-2.75) {$\mathfrak N_{\mathrm{ch}}
   =\mathfrak N\otimes\mathfrak N^{\op}$};

 \draw[->] (1.65,.55)--(3.65,.55);
 \node[above=5pt] at (2.65,.55) {$\beta,\ r\beta$};

 \begin{scope}[xshift=5.6cm]
  \node at (0,2.9) {(b) The folded vacuum circle};
  \draw[black!45] (0,0) circle (1.65);
  \draw[netblue,line width=2pt] (-55:1.65)
    arc[start angle=-55,end angle=55,radius=1.65];
  \draw[->,netblue,line width=1pt] (20:1.65)
    arc[start angle=20,end angle=40,radius=1.65];
  \draw[->,netblue,line width=1pt] (-20:1.65)
    arc[start angle=-20,end angle=-40,radius=1.65];
  \draw[netorange,line width=2pt] (55:1.65)
    arc[start angle=55,end angle=125,radius=1.65];
  \draw[netorange,line width=2pt] (-55:1.65)
    arc[start angle=-55,end angle=-125,radius=1.65];
  \draw[->,netorange,line width=1pt] (78:1.65)
    arc[start angle=78,end angle=102,radius=1.65];
  \draw[->,netorange,line width=1pt] (-78:1.65)
    arc[start angle=-78,end angle=-102,radius=1.65];
  \foreach \ang in {55,125,-55,-125}
    \draw[fill=white] (\ang:1.65) circle (.055);
  \node[above right=3pt] at (55:1.65) {$\beta(a)$};
  \node[above left=3pt] at (125:1.65) {$\beta(b)$};
  \node[below right=3pt] at (-55:1.65) {$r\beta(a)$};
  \node[below left=3pt] at (-125:1.65) {$r\beta(b)$};
  \node[netorange] at (0,2.12) {$\beta((a,b))$};
  \node[netorange] at (0,-2.17) {$r\beta((a,b))$};
  \fill[netblue] (1.65,0) circle (.055);
  \node[right=6pt] at (1.65,0) {$\xi=1$};
  \fill[black!60] (-1.65,0) circle (.055);
  \node[left=6pt] at (-1.65,0) {$\eta=-1$};
  \node[netblue] at (1,.15) {$\Lambda_a$};
  \node[black!60] at (-1,.15) {$\Lambda_b'$};
  \draw[<->,densely dashed,black!45] (0,1.05)
    -- node[right,black] {$r$} (0,-1.05);
 \end{scope}
\end{tikzpicture}
\caption{Geometry of the folded vacuum representation.
Increasing $x$ runs upward on the line, counterclockwise on the
upper arc, and clockwise on the lower arc.
The two chiral factors on $(a,b)$ are represented on the orange
arcs $\beta((a,b))$ and $r\beta((a,b))$, whose union is
$\Gamma_{a,b}$.  The blue half-line images have closures meeting
at $\xi$; adjoining this point gives the single interval
$\Lambda_a$.  Strong additivity therefore gives
$\pi(\mathfrak N_{\mathrm{ch}}(L_a))''=\N(\Lambda_a)=M_a$.
The complementary grey arc is $\Lambda_b'$ and includes $\eta$.}
\label{fig:folded-vacuum-geometry}
\end{figure}
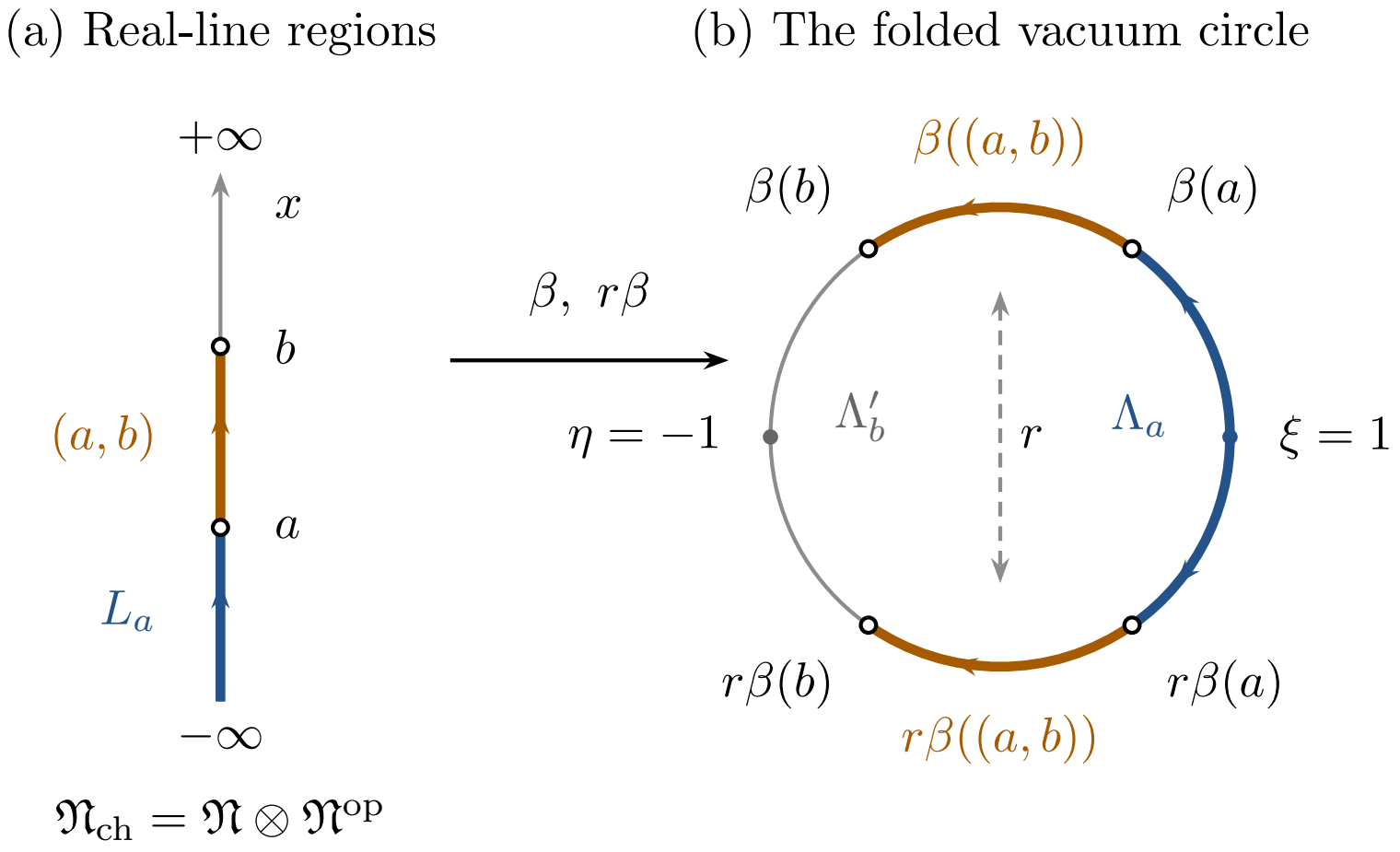

For $a<b$, we set
$$
 \Gamma_{a,b}=\beta((a,b))\cup r\beta((a,b)).
$$
Figure~\ref{fig:folded-vacuum-geometry} shows these regions.

\FloatBarrier

We write $\Gamma_{a,b}'$ for the interior of the complement in $S^1$:
$$
 \Gamma_{a,b}'=\operatorname{int}(S^1\setminus\Gamma_{a,b})
 =\Lambda_a\cup\Lambda_b'.
$$
Thus
$
 \N(\Gamma_{a,b}')=\N(\Lambda_a)\vee\N(\Lambda_b')
$.
For each fixed $a<b$, \cite[Theorem~33 and Appendix~A]{KLM}
identifies the corresponding two-interval subfactor abstractly with
the Longo--Rehren inclusion.  The proof of
\cite[Theorem~8.4]{JST} makes these identifications coherently as
$(a,b)$ varies and gives a faithful, locally normal representation of
the Longo--Rehren time-slice net satisfying
\begin{equation}\label{eq:folded-relative}
 \pi\bigl(\mathfrak F(a,b)\bigr)=\N(\Gamma_{a,b}')';
\end{equation}
from now on we identify $\mathfrak F$ with its image in
this representation.
Applying chiral Haag duality to the single circle interval
$\Lambda_b'$ gives
\begin{equation}\label{eq:commutant-intersection}
 \mathfrak F(a,b)
 =\N(\Lambda_a)'\cap\N(\Lambda_b')'
 =M_a'\cap M_b.
\end{equation}
Thus the local extension algebra is the relative commutant of the two
half-line algebras, as in the induced boundary CFT construction of
\cite[Section~2 and Theorem~4.1]{LongoRehrenBCFT}.  The Haag duality used here is for the single
circle interval $\Lambda_b'$, not the disconnected region
$\Gamma_{a,b}$.

On a lattice interval $J=[m,n]$, the discretized inclusion is
$$
 \pi(\Disc(\mathfrak N_{\mathrm{ch}})(J))
 =\N(\Gamma_{m,n+1})
 \subset\Disc(\mathfrak F)(J)
 =\mathfrak F(m,n+1)=M_m'\cap M_{n+1}.
$$
Its canonical expectation and Q-system are those of the
Longo--Rehren inclusion associated with $\C$
\cite[Theorem~33, Proposition~36, and Appendix~A]{KLM}.
We likewise identify the product subnet with its faithful image
under $\pi$, following the convention after \eqref{eq:folded-relative}.

The product subnet and its extension have the same half-line von
Neumann closures in this representation.  To see this, if
$(c,d)\subset L_a$, then
$$
 \pi\bigl(\mathfrak N_{\mathrm{ch}}(c,d)\bigr)
 \subset\mathfrak F(c,d)\subset M_a.
$$
The strong closure of the left-hand union is already $M_a$ by
\eqref{eq:folded-halfline}, so taking strong closures gives
\begin{equation}\label{eq:same-halfline-closure}
 \mathfrak F(L_a)''
 =\mathfrak N_{\mathrm{ch}}(L_a)''=M_a.
\end{equation}
Thus the extension has the same lattice-cut identification
\eqref{eq:folded-lattice-cut} as the product subnet.\footnote{For
comparison, the Longo--Xu soliton uses the two orientation-preserving
branches $z\mapsto\pm\sqrt z$ and represents
$\mathfrak N\otimes\mathfrak N$
\cite[Section~4, especially Propositions~4.2 and~4.4]{LX}.
Here the reflected branch $r\beta$ is implemented through the
opposite algebra and PCT; reflecting the second coordinate
identifies the bounded two-interval inclusions.}

We now apply the recognition theorem to the folded vacuum representation.

\begin{thm}\label{thm:main}
Let $\N$ be a nontrivial completely rational conformal net, let
$\mathfrak N$ be its real-space algebra, and put
$\mathfrak N_{\mathrm{ch}}=\mathfrak N\otimes\mathfrak N^{\op}$.
If $\C=\Rep_{\mathrm{fin}}(\N)$, then there is a bounded-spread
isomorphism
\begin{equation}\label{eq:main}
 \Disc(\mathfrak N_{\mathrm{ch}})
 \cong_{\bs}\mathfrak A(\Hilb(\C),W_\C).
\end{equation}
\end{thm}

\begin{proof}
We apply the lattice theory to
$\mathfrak P=\Disc(\mathfrak N_{\mathrm{ch}})$, which is simple,
stable and completely rational by Lemma~\ref{lem:conformal-product-sectors}.
We use the one-site shift \eqref{eq:folded-lattice-cut} to identify
the cut family with that of Section~\ref{sec:general-recognition}.
Equation~\eqref{eq:folded-halfline} and its right-half-line analogue
give exact half-line duality. In particular, the two half-line
algebras at a cut are a factor and its commutant, so the folded
representation is irreducible. Since
$\overline{\Lambda_a}\subset\Lambda_b$ for $a<b$, the chiral split
property puts a type I factor between $M_a$ and $M_b$. Taking
$b=a+1$ gives the uniform split distance $s=1$ after discretization.
Theorem~\ref{thm:vacuum-criterion} now shows that the folded
representation is a condensation representation.

To identify its condensation algebra, we observe that the local
dual completion is $\Disc(\mathfrak F)$, by
\eqref{eq:commutant-intersection}. The coherent two-interval
identification \eqref{eq:folded-relative} realizes the local
extension constructed in Section~\ref{subsec:rationally-transparent},
with inclusion Q-system $j(L)$, where $L$ is \eqref{eq:LR-Q-system}.
By Proposition~\ref{prop:rec:finite-extension} this is the
condensation algebra of the folded representation.
The symmetry category of the canonical Longo--Rehren algebra is
$\C$, with the negative-induction convention
\cite[Section~3.2]{EJ}\cite[Section~4.1]{BKL}.
Theorem~\ref{thm:rec:recognition} therefore gives the required
stabilized fusion spin chain. The equivalent continuum statement
follows from Lemma~\ref{lem:discretization-comparison}.
\end{proof}

\subsection{Local extensions and classification}

We now combine the chiral-product theorem with
Proposition~\ref{prop:stable-extension-reconstruction} to classify
rationally transparent CFT symmetry inclusions.

\begin{thm}\label{thm:CFT-anyon-classification}
Let $\mathfrak P\subseteq\mathfrak F$
be a rationally transparent symmetry inclusion of the CFT
algebra $\mathfrak F$, with symmetry category $\E$.
Then
\begin{equation}\label{eq:intermediate-stable-chain}
 \Disc(\mathfrak P)
 \cong_{\bs}\mathfrak A(\Hilb(\E),W_\E).
\end{equation}
Moreover, the inclusion $\mathfrak P\subseteq\mathfrak F$ is
coarsely equivalent to the symmetry inclusion of every stabilized
anyon model whose symmetry category is equivalent to $\E$.
Explicitly, for any such
$\mathfrak P_X^\infty\subseteq\mathfrak F_X^\infty$, there is a
bounded-spread isomorphism
\begin{equation}\label{eq:CFT-anyon-equivalence}
 \alpha:\Disc(\mathfrak F)
 \xrightarrow{\cong}\mathfrak F_X^\infty,
 \qquad
 \alpha(\mathfrak P)=\mathfrak P_X^\infty.
\end{equation}
\end{thm}

\begin{proof}
We choose a completely rational chiral net $\N$ witnessing rational
transparency, write $\mathfrak N$ for its real-space algebra, and put
$\mathfrak N_{\mathrm{ch}}=\mathfrak N\otimes\mathfrak N^{\op}$.
Using the chosen full CFT presentation, we identify
$\mathfrak F$ with $\mathfrak N_{\mathrm{ch}}\rtimes Q$.
Intermediate extensions are described by sub-Q-systems
\cite[Section~4.4, Proposition~4.11]{BKLRBook}.
We check the localization needed to apply this correspondence
in our quasi-local formulation.
Let
$E_Q:\mathfrak F\to\mathfrak N_{\mathrm{ch}}$
be the canonical expectation and let
$E_{\mathfrak P}:\mathfrak F\to\mathfrak P$
be the expectation of the symmetry inclusion. Since
$E_{\mathfrak P}$ is
$\mathfrak N_{\mathrm{ch}}$-bimodular, exact relative Haag duality
\eqref{eq:cft-relative-duality} gives
$E_{\mathfrak P}(\mathfrak F(I))\subseteq
\mathfrak P(I)$.
Uniqueness of the expectation onto $\mathfrak N_{\mathrm{ch}}$
\cite[Section~3, following Definition~3.4]{EJ} gives
$E_QE_{\mathfrak P}=E_Q$.
For the localized basis $q_I$ of \eqref{eq:cft-localized-basis}, we set
$p_I=E_{\mathfrak P}(q_I)$.  For
$p\in\mathfrak P$,
$$
 p=p_I E_Q(q_I^*p)=p_I E_Q(p_I^*p).
$$
Thus $E_Q|_{\mathfrak P}$ has a projective basis in every interval,
and exact relative Haag duality gives
$\mathfrak P\cap\mathfrak N_{\mathrm{ch}}(I^c)'=\mathfrak P(I)$.
Together with inherited locality and irreducibility, these are
the hypotheses of \cite[Theorem~3.12]{EJ}. Hence this is a local
extension in the sense of Definition~\ref{def:local-inclusion}.

Theorem~\ref{thm:main} and
Proposition~\ref{prop:stable-extension-reconstruction}\textup{(i)}
make $\mathfrak P$ a stabilized fusion spin chain up to bounded-spread
isomorphism. We apply part \textup{(ii)} to the symmetry inclusion
$\mathfrak P\subseteq\mathfrak F$, whose symmetry category is
$\E$. This gives both \eqref{eq:intermediate-stable-chain} and
\eqref{eq:CFT-anyon-equivalence}.
\end{proof}

\begin{cor}[Coarse classification of chiral products]
\label{cor:chiral-product-classification}
Let $\N_1,\N_2$ be nontrivial completely rational chiral conformal
nets, with real-space algebras $\mathfrak N_1,\mathfrak N_2$ and
sector categories $\C_i=\Rep_{\mathrm{fin}}(\N_i)$.  The following
are equivalent:
\begin{enumerate}
\item $\mathfrak N_1\otimes\mathfrak N_1^{\op}$ and
      $\mathfrak N_2\otimes\mathfrak N_2^{\op}$ are bounded-spread
      isomorphic;
\item $\C_1$ and $\C_2$ are Morita equivalent as unitary fusion
      categories;
\item $\mathcal Z(\C_1)$ and $\mathcal Z(\C_2)$ are equivalent
      as braided unitary fusion categories.
\end{enumerate}
\end{cor}

\begin{proof}
We set $V_i=\bigoplus_{x\in\Irr(\C_i)}x$.  Theorem~\ref{thm:main}
and the on-site identifications
$$
 \mathfrak A(\Hilb(\C_i),W_{\C_i})
 \cong\mathfrak A(\C_i,V_i)\otimes\Mat(\mathbb Z)
$$
reduce the assertion to \cite[Corollaries~5.5 and~5.8]{BJ}.
\end{proof}

\begin{remark}[Holomorphic stacking]
\label{rem:holomorphic-stacking}
A completely rational chiral net $\mathcal H$ is \emph{holomorphic}
if its only irreducible sector is the vacuum sector.  Replacing
$\N$ by $\N\otimes\mathcal H$ leaves the coarse isomorphism class
of its chiral-product algebra unchanged. By the tensor-product
sector formula used in Lemma~\ref{lem:conformal-product-sectors}
\cite[Lemma~27]{KLM},
$\Rep_{\mathrm{fin}}(\N\otimes\mathcal H)
\simeq\Rep_{\mathrm{fin}}(\N)$. The assertion follows from
Corollary~\ref{cor:chiral-product-classification}.  In particular,
for every nontrivial holomorphic net $\N$,
$$
 \Disc(\mathfrak N\otimes\mathfrak N^{\op})
 \cong_{\bs}\Mat(\mathbb Z),
$$
since the stabilized fusion spin chain of finite-dimensional Hilbert
spaces is $\Mat(\mathbb Z)$.
\end{remark}

\subsection{The folded vacuum and the spectral gap}

Theorem~\ref{thm:main} and its proof identify the folded vacuum
representation as a condensation representation with the canonical
Longo--Rehren algebra as its order parameter. Applying
Corollary~\ref{cor:class:gapped} gives the last assertion of
Theorem~\ref{thm:intro-folded}. Can we choose the folded vacuum
state itself as the gapped representative of its universality
class? Here the choice of folding coordinate matters.

\begin{prop}\label{prop:folded-vacuum-gap}
Let $\N$ be a nontrivial completely rational chiral conformal net and
let $\pi$ be the folded representation \eqref{eq:folded-representation}
of $\mathfrak P=\Disc(\mathfrak N\otimes\mathfrak N^{\op})$ obtained
using $\beta=\sqrt{\,\cdot\,}\circ s^{-1}$. If the state
$\omega(A)=\langle\Omega,\pi(A)\Omega\rangle$ defined by the chiral
vacuum vector is a gapped ground state for a time evolution $\tau$
on $\mathfrak P$ satisfying \eqref{eq:vacuum-lr}, then
$\tau_t=\operatorname{id}$ for all $t$.
\end{prop}

\begin{proof}
We identify $\mathfrak P$ with its faithful image under $\pi$.
Since $\pi$ is irreducible, $\Omega$ is cyclic, so we can work on
the chiral vacuum Hilbert space. There are two one-parameter groups
on this space. The first implements the proposed dynamics $\tau_t$
and has generator $K\geq0$ with a gap $\gamma>0$ above zero. The
second implements chiral translations and will enter only through
the geometry of the fold and positivity of its generator.

\smallskip
\noindent\emph{Clustering at imaginary time.}
We first give the version of the exponential clustering argument
of \cite{FredenhagenCluster,NSClustering} that we need. Working at
imaginary time allows us to use \eqref{eq:vacuum-lr} without any
norm continuity assumption on $\tau$. For $A\in\mathfrak P(I)$
and $a\in\mathbb R$ we put $X=\tau_a(A)-A$. If $P_0$ denotes the
projection onto $\ker K$, then
$$
 P_0X\Omega=P_0(e^{iaK}-1)A\Omega=0,\qquad P_0X^*\Omega=0.
$$
In particular, we do not need to assume uniqueness of the ground state.
For $B\in\mathfrak P(J)$ and $R=d(I,J)$ we claim that
\begin{equation}\label{eq:folded-imaginary-clustering}
 |\langle X^*\Omega,e^{-K}B\Omega\rangle|
 \leq C_{A,I,a}|J|\,\|B\|e^{-\kappa R}
\end{equation}
for some $\kappa>0$ independent of $B$ and $J$.

The functions
$$
 F_+(z)=\langle X^*\Omega,e^{izK}B\Omega\rangle,\qquad
 F_-(z)=\langle B^*\Omega,e^{-izK}X\Omega\rangle
$$
are holomorphic in the upper and lower half-planes, respectively,
and continuous up to the real axis. By the gap, each is bounded in
its half-plane by $\|X\|\|B\|e^{-\gamma|\operatorname{Im}z|}$.
On the real axis, invariance of $\omega$ gives
$$
 F_+(t)-F_-(t)=\omega([X,\tau_t(B)])
 =\omega([A,\tau_{t-a}(B)])-\omega([A,\tau_t(B)]).
$$
Thus even though $X$ need not be local, \eqref{eq:vacuum-lr} gives
$$
 |F_+(t)-F_-(t)|\leq C'_{A,I,a}|J|\,\|B\|e^{-\mu(R-v|t|)}.
$$

To recover $F_+(i)=\langle X^*\Omega,e^{-K}B\Omega\rangle$
from this difference, we use a Gaussian to suppress large real
times. For $R>2/\gamma$ we integrate $F_+$ and $F_-$ against
$$
 k_R(z)=\frac{e^{-(1+z^2)/(2R)}}{2\pi i(z-i)}
$$
along the real axis. Moving the two contours to
$\operatorname{Im}z=\gamma R$ and $-\gamma R$, respectively,
we pick up the pole at $i$ only in the first integral. On either
shifted line the Gaussian contributes at most
$e^{\gamma^2R/2}e^{-(\operatorname{Re}z)^2/(2R)}$, while the gap
contributes $e^{-\gamma^2R}$. Hence
$$
 F_+(i)=\int_{\mathbb R} k_R(t)\bigl(F_+(t)-F_-(t)\bigr)\,dt
 +O\bigl(\|X\|\|B\|R^{-1/2}e^{-\gamma^2R/2}\bigr).
$$
Choosing $\epsilon>0$ with $v\epsilon<1/2$, we use the commutator
bound for $|t|\leq\epsilon R$ and the Gaussian tail for
$|t|>\epsilon R$. Both contributions decay exponentially in $R$,
which proves \eqref{eq:folded-imaginary-clustering}.

\smallskip
\noindent\emph{Chiral translations.}
In the coordinate $q=\tan(\theta/2)$ on $S^1\setminus\{-1\}$,
the upper semicircle is $q>0$ and reflection sends $q$ to $-q$.
Since $\beta^{-1}(z)=s(z^2)$ on the upper semicircle, the folded
spatial coordinate on the two semicircles is, up to an increasing
affine change,
$$
 x(q)=\tfrac12\bigl(|q|-|q|^{-1}\bigr).
$$
Let $U(u)$ implement the translations $q\mapsto q+u$ and let $Y$
belong to the chiral algebra of a fixed interval compactly contained
in $q>0$. For large positive $u$, the translate $B_u=U(u)YU(u)^*$
lies in the first chiral factor of the folded representation, and
for large negative $u$ it lies in the second. In both cases $x(q+u)$
grows linearly in $|u|$ and its variation over the fixed interval
stays bounded. Thus $B_u$ is supported in a lattice interval $J_u$
of uniformly bounded length with $d(I,J_u)\geq c|u|-c'$ for some
$c>0$ and all sufficiently large $|u|$.

Since $U(u)\Omega=\Omega$, \eqref{eq:folded-imaginary-clustering}
implies that
$$
 f(u)=\langle e^{-K}X^*\Omega,U(u)Y\Omega\rangle
$$
decays exponentially as $u\to\pm\infty$. Its Fourier transform
therefore extends holomorphically to a strip about the real axis.
On the other hand, the generator of $U$ is positive
\cite[Proposition~1.4.1]{LongoNotesI}, so this Fourier transform
vanishes on an open half-line by the spectral theorem. The identity
theorem and uniqueness of the Fourier transform give $f=0$.
Taking $u=0$ and varying $Y$, Reeh--Schlieder gives
$e^{-K}X^*\Omega=0$. Since $e^{-K}$ is injective, we have
$e^{iaK}A^*\Omega=A^*\Omega$ for every local $A$ and every $a$.
These vectors are dense, so $K=0$ and faithfulness of $\pi$ gives
the assertion.
\end{proof}

\appendix

\section{Condensation and internal endomorphisms}
\label{app:condensation}

We prove the realization and completeness statements used in
Section~\ref{sec:general-recognition}, with its lattice and half-line
conventions, and again write $\mathfrak F=\mathfrak F_\pi$ for the
local dual completion of the representation under consideration.
In particular, completeness of condensation is equivalent
to the finite-local-extension formulation of the recognition criterion.

\begin{prop}[Internal End and faithful evaluation]
\label{prop:rec:internal-end}
Let $\mathfrak P$ be simple and rational, with finite modular
category $\mathcal U$, and let $\pi$ be an irreducible unital
locally normal representation on a nonzero separable Hilbert space $H$.
The internal End $\mathcal H_\pi$ of
\eqref{eq:rec:internal-end-coefficients}
is represented by a connected Q-system $L_\pi\in\mathcal U$.
Its realization $\mathfrak C_\pi=|L_\pi|$ is simple, and the
canonical evaluation \eqref{eq:rec:evaluation} is a faithful
representation extending $\pi$.
\end{prop}

\begin{proof}
The connected Q-system is the internal-End construction recalled
in Section~\ref{sec:general-recognition}, using
\cite[Proposition~2.8]{JPRealizations} and
\cite[Theorem~A]{JPCompact}. Evaluation is the construction in
\cite[proof of Theorem~5.6]{EJ}. To make its extension to the
C$^*$-completion explicit, we choose a finite projective basis
$(q_i)$ for the realization expectation $E_{L_\pi}$. Then
$$
 \varepsilon_\pi(d)
 =\sum_i\varepsilon_\pi(q_i)\pi(E_{L_\pi}(q_i^*d)),\qquad
 \|\varepsilon_\pi(d)\|
 \leq\Bigl(\sum_i\|\varepsilon_\pi(q_i)\|\|q_i\|_{E_{L_\pi}}\Bigr)
       \|d\|_{E_{L_\pi}}.
$$
Since $\|d\|_{E_{L_\pi}}\leq\|d\|$, the algebraic
$*$-homomorphism extends continuously.
The finite-index realization is simple by irreducibility and
\cite[Theorem~3.3(1)]{IzumiSimple}, so this unital representation
is faithful.
\end{proof}

For a DHR correspondence $X\in\mathcal U$, we take
$$
 f\in\mathcal H_\pi(X)
 =\Hom_{\mathfrak P}(X\boxt_{\mathfrak P}H,H),
$$
as in \eqref{eq:rec:internal-end-coefficients}. For $\xi\in X$, its coefficient operator
$T_{f,\xi}\in B(H)$ is defined by
$$
 T_{f,\xi}\eta=f(\xi\boxt_{\mathfrak P}\eta),
 \qquad \eta\in H.
$$
If $\xi$ is localized in $I$, this operator commutes with
$\pi(\mathfrak P(I^c))$: for $b\in\mathfrak P(I^c)$ and $\eta\in H$,
$$
 T_{f,\xi}\pi(b)\eta
 =f(\xi b\boxt\eta)
 =f(b\xi\boxt\eta)
 =\pi(b)T_{f,\xi}\eta.
$$
Every vector in $X$ is a finite sum $\sum_i\xi_i b_i$ in a localized
projective basis, and $T_{f,\xi_i b_i}=T_{f,\xi_i}\pi(b_i)$.
Approximating the $b_i$ by local elements shows that evaluation
lands in the norm closure of the exterior commutants.

We give $\mathfrak C_\pi$ its coefficient filtration
\begin{equation}\label{eq:rec:coefficient-filtration}
 \mathfrak C_\pi(I)=\mathfrak C_\pi\cap\mathfrak P(I^c)'.
\end{equation}
This filtration need not be local. We record the finite-coordinate
argument for its von Neumann structure in a form that also applies
to the extensions of Definition~\ref{def:local-inclusion}.

\begin{lem}[Coefficient interval algebras]
\label{lem:rec:coefficient-filtration}
Let $\mathfrak P\subseteq\mathfrak C$ have a faithful finite
Watatani-index expectation $E$, and suppose
${}_{\mathfrak P}\mathfrak C_E{}_{\mathfrak P}$ is a DHR
correspondence over a quasi-local algebra $\mathfrak P$ with weak
algebraic Haag duality. Put
$\mathfrak C(I)=\mathfrak C\cap\mathfrak P(I^c)'$.
Then $\mathfrak C(I)$ is a von Neumann algebra with separable
predual. Its ultraweak topology on bounded sets is coefficientwise
ultraweak convergence in any finite projective basis localized in
an interval containing $I$. Inclusions are normal, the local union
is norm dense, and, for a duality bound $h$,
$$
 E:\mathfrak C(I)\longrightarrow\mathfrak P(I^{+h})
$$
is normal. Any faithful representation of $\mathfrak C$ whose
restriction to $\mathfrak P$ is locally normal is normal on
$\mathfrak C(I)$, with von Neumann image. In particular, this
applies to $\mathfrak C_\pi$ and $\varepsilon_\pi$ above.
\end{lem}

\begin{proof}
We fix a projective basis $(q_i)_{i=1}^n$ localized in
$J\supseteq I$, and put $R=\mathfrak P(J^{+h})$.
Bimodularity and weak algebraic Haag duality give, for
$d\in\mathfrak C(I)$,
\begin{equation}\label{eq:rec:coefficient-coordinates}
 c_i(d):=E(q_i^*d)\in R,\qquad
 d=\sum_iq_ic_i(d).
\end{equation}
In the projective-basis coordinates of Remark~\ref{rem:categorical-conventions},
the left regular representation and its Gram projection are
$$
 \lambda(d)=[E(q_i^*d q_j)],\qquad p=[E(q_i^*q_j)].
$$
The representation is faithful, and
$\lambda(\mathfrak C(I))\subseteq pM_n(R)p$.
We write $\phi=\lambda|_{\mathfrak P}$ and
$\eta=(E(q_i^*))_i$. Since $\lambda(d)\eta=c(d)$,
the image consists exactly of the $X\in pM_n(R)p$ satisfying
$$
 X=\sum_i\lambda(q_i)\phi((X\eta)_i),\qquad
 [X,\phi(b)]=0\quad
 (b\in\mathfrak P(I^c)\text{ local}).
$$
Indeed, the first equation reconstructs $d=\sum_iq_i(X\eta)_i$;
the second places it in $\mathfrak C(I)$ by faithfulness.
These equations are weak*-closed in sufficiently large local
matrix algebras, since the DHR amplimorphism $\phi$ is locally
normal. Thus the image is a von Neumann subalgebra of $pM_n(R)p$
with separable predual.

The formulas $c(d)=\lambda(d)\eta$ and
$\lambda(d)=\sum_i\lambda(q_i)\phi(c_i(d))$ identify its
ultraweak topology on bounded sets with coefficient convergence.
Changing to another localized basis changes coordinates by a
local cross-Gram matrix. This proves basis independence and,
using a common basis, normality of interval inclusions.
The identity $E(d)=\eta^*\lambda(d)\eta$, together with
bimodularity, gives the asserted normal map into
$\mathfrak P(I^{+h})$. Approximating the right coefficients in
\eqref{eq:rec:coefficient-coordinates} by local elements proves
norm density of the local union.

Finally, if $\varepsilon$ is a faithful representation as in the
statement, then
$$
 \varepsilon(d)=\sum_i\varepsilon(q_i)\varepsilon(c_i(d)).
$$
Local normality on $R$ and the coefficient description prove
normality on $\mathfrak C(I)$. A faithful normal representation
of a von Neumann algebra has von Neumann image.
\end{proof}

\begin{prop}[Local control of evaluation]
\label{prop:rec:evaluation-control}
Under Proposition~\ref{prop:rec:internal-end}, assume uniform
half-line weak Haag duality with bound $u$. Then canonical
evaluation maps $\mathfrak C_\pi=|L_\pi|$ into $\mathfrak F$, with
$$
 \varepsilon_\pi(\mathfrak C_\pi([a+1,b]))
 \subseteq N_a'\cap M_b
 \subseteq\mathfrak F([a-u+1,b]).
$$
If evaluation is onto, it is a normal isomorphism from
$\mathfrak C_\pi(I)$ onto $\pi(\mathfrak P(I^c))'$, and
\begin{equation}\label{eq:rec:local-replacement}
 \begin{gathered}
 \mathfrak C_\pi^{\mathrm{loc}}([a+1,b])\subseteq \mathfrak C_\pi([a+1,b])
 \subseteq \mathfrak C_\pi^{\mathrm{loc}}([a-u+1,b]),\\
 \mathfrak C_\pi^{\mathrm{loc}}(I)=
 \varepsilon_\pi^{-1}(\mathfrak F(I)).
 \end{gathered}
\end{equation}
Thus $\mathfrak C_\pi^{\mathrm{loc}}$ is a local net with norm completion $\mathfrak C_\pi$,
bounded-spread isomorphic to $\mathfrak F$.
\end{prop}

\begin{proof}
The coefficient commutation calculation gives the first containment.
For the second, $M_{a-u}\subseteq N_a$ gives
$N_a'\cap M_b\subseteq M_{a-u}'\cap M_b$.
This also proves the global containment. Normality is
Lemma~\ref{lem:rec:coefficient-filtration}. If evaluation is onto,
faithfulness and its agreement with $\pi$ give
$$
 \varepsilon_\pi(\mathfrak C_\pi(I))
 =\mathfrak F\cap\pi(\mathfrak P(I^c))'
 =\pi(\mathfrak P(I^c))'.
$$
The final equality follows from the preceding containment in a
local algebra of $\mathfrak F$.
This is a faithful normal surjection of von Neumann algebras,
whose inverse is normal. We can therefore pull back the elementary inclusions
$M_a'\cap M_b\subseteq N_a'\cap M_b\subseteq M_{a-u}'\cap M_b$.
The two uniform containments and
density of the coefficient union prove density of the local
replacement; locality and normal inclusions are inherited from
$\mathfrak F$.
\end{proof}

\begin{prop}[Completeness of evaluation]
\label{prop:rec:finite-extension}
Let $\mathfrak P$ be simple and rational and let $\pi$ be an
irreducible unital locally normal representation on a nonzero
separable Hilbert space, with uniform half-line weak Haag duality
and splitness at infinity. Then
$\widehat{\mathfrak P}\subseteq\mathfrak F$ is a finite local
extension if and only if \eqref{eq:rec:field-completeness} holds.
In that case $L_\pi$ is its connected commutative inclusion
Q-system.
\end{prop}

\begin{proof}
Suppose evaluation is onto, and let $h$ be an algebraic duality
bound for $\mathfrak P$. The DHR correspondence underlying
$L_\pi$ has finite projective bases localized in every sufficiently
long interval. By Proposition~\ref{prop:rec:evaluation-control}, a
basis localized in $[a+1,b]$ evaluates into
$\mathfrak F([a-u+1,b])$. Choosing the original interval inside
any sufficiently large target interval therefore gives a basis
in that target. We can transport the realization expectation by
$$
 E_\pi=\pi\circ E_{L_\pi}\circ\varepsilon_\pi^{-1}.
$$
Since $\mathfrak F(I)\subseteq\pi(\mathfrak P(I^c))'$,
Lemma~\ref{lem:rec:coefficient-filtration} makes this restriction
normal, with image in $\pi(\mathfrak P(I^{+h}))$. The base
comparison in the proof of Proposition~\ref{prop:rec:geometric-completion}
makes the expectation bounded spread for the induced local net.
Strict locality and these localized bases make the inclusion
Q-system commutative \cite[Theorem~3.12]{EJ}. It is connected
because $\pi(\mathfrak P)'=\mathbb C$, and Q-system reconstruction
identifies it with $L_\pi$.
Equation~\eqref{eq:rec:local-replacement}, together with the base
comparison, identifies this realization with the canonical
localization up to bounded spread. Thus it is a finite local
extension in the sense of Definition~\ref{def:local-inclusion}.

Conversely let $E_\pi$ be the finite local expectation and let
$Q={}_{\mathfrak P}(\mathfrak F)_{\mathfrak P}$ have inner
product $\langle c,d\rangle=E_\pi(c^*d)$, identifying the base
with its faithful image. Its inclusion Q-system belongs to
$\mathcal U$ by rationality. The bounded-spread base comparison
transports its DHR localization to the original net.
Multiplication on $H$ defines a bounded intertwiner
$$
 f_Q:Q\boxt_{\mathfrak P}H\longrightarrow H,
 \qquad d\boxt\eta\longmapsto d\eta.
$$
For a finite projective basis $(q_j)$ its adjoint is
$$
 f_Q^*\eta=\sum_jq_j\boxt q_j^*\eta.
$$
This is a finite sum of bounded creation maps; pairing with
$d\boxt\xi$ and using the basis identity verifies the formula.
Thus $f_Q$ is an internal-End coefficient, and
$\varepsilon_\pi(f_Q\otimes d)=d$ for every
$d\in\mathfrak F$. Evaluation is onto, proving completeness.
It fixes $\mathfrak P$, so Q-system reconstruction identifies
$L_\pi$ with $Q$.
\end{proof}

\section{The bimodule construction for chiral quasi-local algebras}
\label{app:chiral-chain}

Let $\N$ be the completely rational conformal net of
Proposition~\ref{prop:ordinary-chain}, with real-space algebra
$\mathfrak N$. We use the braiding convention
\eqref{eq:sector-braiding-convention}.

\begin{proof}[Proof of Proposition~\ref{prop:ordinary-chain}]
For $t\in\mathbb R$, we set
$$
 R_t=\left(\bigvee_{I\Subset(-\infty,t)}\mathfrak N(I)\right)'',
 \qquad R=R_0,
$$
in the vacuum representation.  Half-line Haag duality and strong
additivity give, for $m\le n$,
\begin{equation}\label{eq:ordinary-relative}
 R_m'\cap R_{n+1}
 =\mathfrak N((m,n+1))=\Disc(\mathfrak N)([m,n]).
\end{equation}
The factors $R_m$ and the bounded local algebras are hyperfinite type
$\mathrm{III}_1$; see \cite[Proposition~6.2.9 and
Corollary~7.3.2]{LongoNotes}.

Let $\alpha_t$ be the automorphism induced by translation by $t$ in
the real-line coordinate and let
$\sigma=\alpha_{-1}|_R:R\to R_{-1}\subset R$.  We set
$$
 H={}_{\sigma}L^2(R)_R,
$$
where the right action is the standard action
$r^{\op}\mapsto J_Rr^*J_R$.  Connes fusion gives
\begin{equation}\label{eq:ordinary-powers}
 H^{\boxt_R\ell}\cong{}_{\sigma^\ell}L^2(R)_R,
 \qquad
 \End_{R-R}(H^{\boxt_R\ell})=\sigma^\ell(R)'\cap R.
\end{equation}
If $J=[m,n]$ and $\ell=|J|$, translation by $n+1$ takes
$R_{-\ell}\subset R_0$ to $R_m\subset R_{n+1}$.  Hence
\eqref{eq:ordinary-relative} and \eqref{eq:ordinary-powers} give normal
isomorphisms
$$
 \Xi_J:\End_{R-R}(H^{\boxt_R|J|})
 \xrightarrow{\cong}\Disc(\mathfrak N)(J),
 \qquad \Xi_J(T)=\alpha_{n+1}(T).
$$
Here $T\in\sigma^\ell(R)'\cap R$ represents a bimodule map by
left multiplication.  Under the fusion identifications in
\eqref{eq:ordinary-powers}, tensoring with $1_H$ acts by
$$
 1_H\boxt_R T\longmapsto T,
 \qquad
 T\boxt_R1_H\longmapsto\sigma(T).
$$
In the second formula, the operator $T$ acts through the left
$R$-action on the appended copy of $H$, which is twisted by
$\sigma$.  In the first formula, the operator on the right-hand
factor remains unchanged.  It follows that if $I=[m,n]\subset J=[p,q]$, then
$$
 1_{H^{\boxt_R(m-p)}}\boxt_R T
       \boxt_R1_{H^{\boxt_R(q-n)}}
 \longmapsto \sigma^{q-n}(T)=\alpha_{n-q}(T),
$$
and therefore
$$
 \Xi_J(\sigma^{q-n}(T))
 =\alpha_{q+1}\alpha_{n-q}(T)
 =\alpha_{n+1}(T)=\Xi_I(T).
$$
The maps $\Xi_J$ therefore agree with the local inclusions and give the
spread-zero isomorphism.

For a bounded interval $I=(a,b)$, strong additivity and half-line Haag
duality give
\begin{equation}\label{eq:continuum-algebraic-Haag}
 \mathfrak N(I^c)''=R_a\vee R_b'=(\mathfrak N(I))'.
\end{equation}
An element of $\mathfrak N$ commuting with $\mathfrak N(I^c)$ consequently
belongs to $\mathfrak N(I)$.  Locality gives the reverse
inclusion, proving algebraic Haag duality.
For $J=[m,n]\subseteq\mathbb Z$, cofinality of the local
intervals in each complementary half-line gives
$$
 \Disc(\mathfrak N)(J^c)
 =\mathfrak N((m,n+1)^c).
$$
Thus $\Disc(\mathfrak N)$ also has exact algebraic Haag duality.

To absorb the stabilizing Hilbert space, we will use proper infiniteness of
$\End_{R-R}(H)\cong\mathfrak N((0,1))$.  We choose
isometries $v_i\in\End_{R-R}(H)$ with orthogonal ranges summing strongly
to one.  The formula
$$
 U(e_i\otimes\xi)=v_i\xi
$$
defines a bimodule unitary
$U:\ell^2(\mathbb N)\otimes H\to H$.  Tensoring copies of $U$ over
each finite interval identifies
$\Mat(\mathbb Z)\otimes\mathfrak A(\Bim(R),H)$ with
$\mathfrak A(\Bim(R),H)$, compatibly with inclusions of local algebras.
This gives
the spread-zero stabilization.

We next compare the sector categories in \eqref{eq:DHR-equivalence}.  Let
$Y\ne0$ be a DHR bimodule over $\Disc(\mathfrak N)$ and choose a
projective basis $b=(b_1,\ldots,b_r)$ localized in a finite lattice
interval $J_0=[m,n]$. We set $I=(m,n+1)$. The preceding complement
identity says that this basis commutes with $\mathfrak N(I^c)$.
Its Gram
projection
$$
 p=(\langle b_i,b_j\rangle)_{i,j}
$$
commutes entrywise with $\mathfrak N(I^c)$, so algebraic Haag duality puts
$p$ in $M_r(\mathfrak N(I))$.  Since $\mathfrak N(I)$ is a type
$\mathrm{III}_1$ factor, there is
$$
 v\in M_{r,1}(\mathfrak N(I)),\qquad v^*v=1,\qquad vv^*=p.
$$
Writing $b:(\mathfrak N)^r\to Y$ for the synthesis map, $c=bv$ satisfies
$\langle c,c\rangle=1$ and $\theta_{c,c}=1_Y$.  Thus
$x\mapsto cx$ identifies $Y$ with $\mathfrak N$ as a right module.
We can now read the left action as a unital endomorphism
$\rho:\mathfrak N\to\mathfrak N$, determined by
\begin{equation}\label{eq:rho-from-bimodule}
 ac=c\rho(a).
\end{equation}
For $a\in\mathfrak N(I^c)$, local centrality gives $\rho(a)=a$.
If $a\in\mathfrak N(L)$ and the bounded interval $K$ contains $I\cup L$,
then $\rho(a)$ commutes with $\mathfrak N(K^c)$, so algebraic Haag duality
gives $\rho(a)\in\mathfrak N(K)$.  This shows that $\rho$ preserves the
local union.  Its restrictions to local algebras are normal by
\cite[Theorem~2.3]{BJ}, since those algebras are type
$\mathrm{III}_1$ factors.

To transport $\rho$ into any bounded interval $J$, we choose an
orientation-preserving circle diffeomorphism $g$ carrying $I$
into $J$, supported in a proper interval $L$ avoiding $\zeta$.
Such a $g$ is obtained by moving the ordered endpoints in the
real coordinate and extending by the identity near $\partial L$.
Local implementability and Haag duality give
$V=U_\N(g)\in\N(L)$. Then
$$
 \rho^g=\operatorname{Ad}(V)\rho\operatorname{Ad}(V^*),
 \qquad V\rho(V^*):\rho\longrightarrow\rho^g,
$$
with $\rho^g$ localized in $J$ and $V\rho(V^*)\in\mathfrak N$.
Thus $Y\cong{}_\rho\mathfrak N$ determines an object of
$\Sect(\mathfrak N)$.

Conversely, let $\rho\in\Sect(\mathfrak N)$.  The correspondence
${}_\rho\mathfrak N_{\mathfrak N}$ has the one-element projective basis $\{1\}$.
For a finite lattice interval $J=[p,q]$, we set $\widehat J=(p,q+1)$,
transport $\rho$ to an endomorphism $\rho_J$ localized in
$\widehat J$, and choose a unitary
intertwiner $w_J:\rho\to\rho_J$.  After localizing both endomorphisms in
one bounded interval, Haag duality places $w_J$ in $\mathfrak N$.  Then
$\{w_J^*\}$ is a projective basis and
$$
 \rho(a)w_J^*=w_J^*a,\qquad
 a\in\Disc(\mathfrak N)(J^c)=\mathfrak N(\widehat J^c).
$$
Hence ${}_\rho\mathfrak N$ is a DHR bimodule for
$\Disc(\mathfrak N)$. Moreover, every bimodule map
${}_\rho\mathfrak N\to{}_\sigma\mathfrak N$ is left multiplication by the unique
$t\in\mathfrak N$ satisfying
$t\rho(a)=\sigma(a)t$. Conversely, if $t\in B(\mathcal H_0)$ intertwines
two endomorphisms localized in one bounded interval $K$, then $t$ commutes
with $\mathfrak N(K^c)$. Taking commutants in the vacuum identity
\eqref{eq:continuum-algebraic-Haag} gives
$t\in\mathfrak N(K^c)'=\mathfrak N(K)$. Thus the quasi-local and conformal-net intertwiner
spaces agree.  The two constructions
are therefore mutually inverse normal $*$-equivalences.

The canonical fusion unitary is
$$
 {}_\rho\mathfrak N\boxt_{\mathfrak N}{}_\sigma\mathfrak N
 \longrightarrow{}_{\sigma\rho}\mathfrak N,
 \qquad x\boxt y\longmapsto\sigma(x)y.
$$
The comparison $T$ therefore reverses composition.  To make it monoidal,
we use the tensorator
$J_{\rho,\sigma}=c_{\rho,\sigma}:\rho\sigma\to\sigma\rho$;
the hexagon identities give its monoidal coherence.  To check the
braiding, we transport $\sigma$ to the right of $\rho$ by $u$.
The localizing bases $1,u^*$ are exchanged by the DHR bimodule
braiding.  Under the fusion unitaries above, its coefficient is
$$
 T(b_{\rho,\sigma})=\rho(u^*)u
 =(\varepsilon^R_{\rho,\sigma})^{-1}=c_{\sigma,\rho}.
$$
Consequently
$J_{\sigma,\rho}^{-1}T(b_{\rho,\sigma})J_{\rho,\sigma}
=c_{\rho,\sigma}$, the braided-functor identity.  Finally,
$\Sect(\mathfrak N)\simeq\Rep(\N)$ by
\cite[Proposition~50 and Corollary~51]{KLM}, and complete rationality gives
$\Rep(\N)\simeq\Hilb(\C)$ by
\cite[Theorem~33 and Corollaries~37 and~39]{KLM}.  The dualizable objects are precisely
the finite-index sectors, namely $\C$.
\end{proof}

\end{document}